                        \newif\ifboyscout\boyscouttrue          %% comments     %%
                        \newif\ifsubmission\submissionfalse     %% internal     %%
                        \newif\ifblog\blogfalse %% section shared with blogCats %%
   \boyscoutfalse                         % for webpages, arXiv; search for 'arXiv'
\documentclass[%
 aip,cha,
 reprint,%
nofootinbib, tightenlines,
nobibnotes, 
showpacs,
superscriptaddress
]{revtex4-2} % Outdated: {revtex4-1}

    \ifboyscout\date{\today}
	\else \def\Dated@name{}
\date
{
December 19, 2026 % arXiv version 1.3
}
	\fi

\usepackage{amsmath,amsfonts,amssymb,amsbsy,amscd,amsgen}
\usepackage{graphicx}
\graphicspath{{figs/}}    %% for arXiv submission

    \usepackage{xcolor} % dvips allows for colors
    \usepackage[colorlinks]{hyperref} %% hyperlinks
\newcommand{\pcell}{primitive cell}              % 2023-01-13 Standard name

\newcommand{\Bcell}[1]{\ensuremath{\mathbb{#1}}} % 2023-02-13 `Bravais' cell
\newcommand{\Blatt}{Bravais lattice}
\newcommand{\stabexp}{stability exponent}
\newcommand{\Stabexp}{Stability exponent}
\newcommand{\lattice}{\ensuremath{\mathcal{L}}}
\newcommand{\vol}{{N}}                          %  Many-body volume = no. sites

 \newcommand{\lst}{periodic state}
 
 \newcommand{\lsts}{periodic states}
 \newcommand{\Lsts}{Periodic states}
 \newcommand{\primeOrb}{prime orbit} % there is a LaTeX \prime command inside math mode
 
 \newcommand{\primeOrbs}{prime orbits}
 
 \newcommand{\fconf}{field configuration}
 \newcommand{\fconfs}{field configurations}
 \newcommand{\Fconf}{Field configuration}
 
\newcommand{\spt}{spa\-tio\-temp\-or\-al}
\newcommand{\Spt}{Spa\-tio\-temp\-or\-al}
\newcommand{\catlatt}{spa\-tio\-temp\-or\-al cat}     % Predrag, experimental
\newcommand{\Henon}{H\'enon}

\newcommand{\bcs}{boundary conditions}

\newcommand{\jMps}{\ensuremath{J}}   % jacobian matrix, phase space/state space
\newcommand{\jMorb}{{\ensuremath{\mathcal{\jMps}}}}
\newcommand{\Hops}{\ensuremath{{\cal K}}} 	 % 2026-10-22 Predrag: blogCats, Tigers
\newcommand{\Diag}{\ensuremath{{\cal D}}} 
\newcommand{\diag}{d}                  % 2024-11-22 Predrag: LC18, Tigers

\newcommand{\ssp}{\ensuremath{\phi}}             % kittens lattice site field
\newcommand{\Mm}{\ensuremath{\mathsf{M}}}
\newcommand{\Xx}{\ensuremath{\mathsf{\Phi}}}      % kittens lattice field
\newcommand{\A}{\ensuremath{\mathcal{A}}}       % alphabet
\newcommand{\reals}{\mathbb{R}}

\newcommand{\integers}{\ensuremath{\mathbb{Z}}}

\renewcommand{\det}{\mathrm{det}\,}
\newcommand{\Det}{\mathrm{Det}\,}
\newcommand{\tr}{\mathrm{tr}\,}
\newcommand{\Tr}{\mathrm{Tr}\,}

\newcommand{\pde}{\partial}
\newcommand{\mosaic}{mosaic}     % Predrag experimental 2023-08-16
\newcommand{\jacobianOrb}{orbit Jacobian matrix}

\newcommand{\jacobianOp}{orbit Jacobian operator}

\newcommand{\jacobianOps}{orbit Jacobian operators}

\newcommand{\Hilldet}{orbit Jacobian}

\newcommand{\HREF}[2]{{\href{#1}{#2}}}

\ifboyscout %%%%%%%% DISPLAY COMMENTS IN THE TEXT %%%%%%%%%%%%%%%%%%%%
  \newcommand{\PC}[2]{\begin{quote}{\color{red}[#1 Predrag] \small #2}\end{quote}}
  \newcommand{\PCedit}[1]{{\color{red}#1}}
  \newcommand{\DL}[2]%{$\footnotemark\footnotetext{Han: #1}$}
                     {\begin{quote}\DLedit{[#1 Domenico] \small #2}\end{quote}}
  \newcommand{\DLedit}[1]{{\color{blue}#1}}
  \newcommand{\SVW}[2]{\begin{quote}{\color{green}[#1 Sidney] \small #2}\end{quote}} %date, comment
  \newcommand{\SVWedit}[1]{{\color{green}#1}}
  \newcommand{\BC}[2]% {$\footnotemark\footnotetext{Brandon #1: #2}$}
                     {\begin{quote}\BCedit{[#1 Brandon] \small #2}\end{quote}}
  \newcommand{\BCedit}[1]{{\color{green}#1}}
  \newcommand{\Private}[1]{{\color{blue}#1}}
  \newcommand{\CBlibrary}[1]
             {\href{https://ChaosBook.org/library/#1.pdf} { (click here)}}
\else % drop comments
  \newcommand{\PC}[2]{}{}
  \newcommand{\PCedit}[1]{#1}
  \newcommand{\DL}[2]{}
  \newcommand{\DLedit}[1]{#1}
  \newcommand{\SVW}[2]{}
  \newcommand{\SVWedit}[1]{}
  \newcommand{\BC}[2]{}{}
  \newcommand{\BCedit}[1]{#1}
  \newcommand{\Private}[1]{}

  \newcommand{\CBlibrary}[1]{}
\fi  %%%%%%%%%%%% END OF ON/OFF COMMENTS SWITCH %%%%%%%%%%%%%%%%%%%%

\ifsubmission % keep homepage flexible:
    \newcommand{\wwwcb}[1]{{\tt ChaosBook.org#1}}
\else  %% hyperlinked pdf
    
    \newcommand{\wwwcb}[1]{
                  {\tt \href{https://ChaosBook.org#1}
            {ChaosBook.org#1}}}
\fi

\newsavebox{\bartName}

{\hspace*{\fill}\nolinebreak[1]\usebox{\bartName}\vspace*{1ex}\end{minipage}}

\newcommand{\beq}{\begin{equation}}
\newcommand{\continue}{\nonumber \\ }
\newcommand{\nnu}{\nonumber}
\newcommand{\eeq}{\end{equation}}
\newcommand{\ee}[1] {\label{#1} \end{equation}}
\newcommand{\bea}{\begin{eqnarray}}

\newcommand{\eea}{\end{eqnarray}}
\newcommand{\barr}{\begin{array}}
\newcommand{\earr}{\end{array}}

\newcommand{\rf}     [1] {~\cite{#1}}
\newcommand{\refref} [1] {Ref.~\onlinecite{#1}}
\newcommand{\refRef} [1] {Reference~\onlinecite{#1}}
\newcommand{\refrefs}[1] {Refs.~\onlinecite{#1}}
\newcommand{\refRefs}[1] {References~\onlinecite{#1}}
\newcommand{\refeq}  [1] {Eq.~(\ref{#1})}
\newcommand{\refeqs} [2]{Eqs.~(\ref{#1}--\ref{#2})}
\newcommand{\reffig} [1] {Fig.~\ref{#1}}
\newcommand{\reffigs} [2] {Figs.~\ref{#1} and~\ref{#2}}
\newcommand{\refFig} [1] {Figure~\ref{#1}}

\newcommand{\refsect}[1] {Sec.~\ref{#1}}

\newcommand{\refSect}[1] {Sec.~\ref{#1}}

\newcommand{\refappe}[1] {Appendix~\ref{#1}}
\newcommand{\refAppe}[1] {Appendix~\ref{#1}}
\newcommand{\period}[1]{{\ensuremath{T_{#1}}}}         %continuous cycle period
\newcommand{\speriod}[1]{{\ensuremath{L_{#1}}}}  %spatial period
\newcommand{\tilt}[1]{{\ensuremath{S_{#1}}}}  %relative shift
\newcommand{\LTS}[3]{{\ensuremath{[\speriod{#1}\!\times\!\period{#2}]_\tilt{#3}}}}
\newcommand{\BravCell}[3]{{\ensuremath{[#1\!\times\!#2]_{#3}}}}

\newcommand{\statesp}{state space}

\newcommand{\dzeta}{dyn\-am\-ic\-al zeta func\-tion}

\newcommand{\dft}{det\-er\-min\-is\-tic field theory}
\newcommand{\Dft}{Det\-er\-min\-is\-tic field theory}
\newcommand{\dfts}{det\-er\-min\-is\-tic field theories}

\newcommand{\detZeta}{det\-er\-min\-is\-tic zeta func\-tion}

\newcommand{\detSum}{det\-er\-min\-is\-tic part\-it\-ion sum}
\newcommand{\DetSum}{Det\-er\-min\-is\-tic part\-it\-ion sum}

\newcommand{\obser}{\ensuremath{a}}     % an observable from state space to R^n
\newcommand{\Obser}{\ensuremath{A}}     % Birkhoff sum of an observable

\newcommand{\ExpaEig}{\ensuremath{\Lambda}}
\newcommand{\Lyap}{\ensuremath{\lambda}}            %Lyapunov exponent
\newcommand{\diffClatt}{\ensuremath{a}} % lattice diffusion constant, Beck(?)
\newcommand{\diffCon}{\ensuremath{D}}
\newcommand{\Ssym}[1]{{\ensuremath{m_{#1}}}}    % Boris
\newcommand{\action}{S}               % Boris
\newcommand{\ELe}{defining equations}           % CL18 definition
\newcommand{\ELE}{Defining equations}           % CL18 definition
\newcommand{\shiftOp}{shift operator}  % was \stepOp

\newcommand{\po}{periodic orbit}

\newcommand{\steady}{steady state}
\newcommand{\Steady}{Steady state}

\newcommand{\pS}{\ensuremath{\mathcal{M}}}          % symbol for state space

\newcommand{\zeit}{\ensuremath{t}}  %time variable Ashley
\newcommand {\id}{{\ \hbox{{\rm 1}\kern-.62em\hbox{\rm 1}}}} % Roberto
\newcommand{\unit}{\mathsf{1}}

\newcommand{\shift}{\ensuremath{\mathsf{r}}}        % in LC21
\newcommand{\wavenum}{\ensuremath{\mathsf{k}}}        % in LC18

\newcommand{\KS}{Ku\-ra\-mo\-to-Siva\-shin\-sky}

\newcommand{\NS}{Navier-Stokes}
\newcommand{\NSe}{Navier-Stokes equation}

\newcommand{\dmn}{-dimensional}  %  experimental 220ct2009

\newcommand{\etal}{{\em et al.}}    % etal in italics, APS too
\newcommand{\ie}{{i.e.}}        % APS
\newcommand{\toLCpdf}[2]   % 2025-02-20 was {\toLC}
    {\HREF{https://arxiv.org/pdf/2201.11325v1\##1}{I\, #2}}



\begin{document}

\title[Spatiotemporally coupled map lattices]
    % If title too long, [...] is a running head at the top of each page
{A spatiotemporal theory of coupled map lattices}      % PC 2026-03-14

\author{Domenico Lippolis}
\email{domenico.lippolis@riken.jp}	
\affiliation{ 
           RIKEN Interdisciplinary Theoretical and Mathematical Sciences Program, Kobe 650-0047,  Japan
%\\This line break forced with \textbackslash\textbackslash
}
\author{Brandon Choi}%
% \email{bchoi73@gatech.edu.}
\affiliation{Department of Physics, Yale University, New Haven, CT 06520-8120}
\author{Predrag Cvitanovi{\'c}}
% \email{predrag.cvitanovic@physics.gatech.edu.}
\affiliation{ 
            % Center for Nonlinear Science, 
            School of Physics,
            Georgia Institute of Technology,
            Atlanta, GA 30332-0430
            %, USA
%\\This line break forced with \textbackslash\textbackslash
}%

    \begin{abstract}
% siminos/coupled/abstract.tex  % for LiChCv26
% $Author: predrag $ $Date: 2026-12-23 01:15:39 -0500 (Wed, 23 Dec 2026) $

% Predrag   LiChCv26  version 2.0      2026-12-21
% Predrag   Lippolis26 version 1.0      2026-02-24

We investigate a spatiotemporally chaotic lattice discretization of a reaction-diffusion PDE in the Euclidean spacetime field theory formulation, with  predictions given by weighted sums over system's unstable multi-periodic solutions. The focus of this study is on the evaluation of their spatiotemporal stability exponents, and their bifurcations, as function of system's diffusion coefficient.
Our analysis reveals rich bifurcation structures already at the level of the simplest spatiotemporally recurrent patterns, such as the synchronized states of time periods three or lower, temporally steady states of equally short spatial periods, and states of short periods in both space and time.
Results offer a glimpse into complex and at times counter-intuitive scenarios of orbit-orbit interactions and bifurcations occurring already at weak coupling between spatial neighbors.
    \end{abstract}


%\vspace{2pc}\emph{}

    \ifsubmission
Submitted to Chaos %\submitto{\NL}
    \else
To be submitted to Chaos %\submitto{\NL}
%Chaos \textbf{36} (2026), 
%\HREF{https://doi.org/10.1063/5.0273642} {DOI 10.1063/5.0273642}
    \fi

\maketitle

	\PC{2026-12-23}{. \\
Please remove PCedit\{ ...\}, move PC\{ ...\} to the blog, if you approve it :)
	}
	\begin{quotation}
{\Spt}ly chaotic / turbulent {\dfts} 
\PCedit{have support on a countably infinite number of} 
unstable deterministic  multi-periodic solutions of the system's {\ELe}. 
These {\spt}ly  recurrent patterns serve as a hierarchical skeleton of 
invariant states that partition {the} system's \statesp, 
much in {the same} way that fractions of an inch partitions a ruler.
And, just as a separation between ruler notches associates an interval to a fraction, 
the {\stabexp} of a {\spt} solution assigns a neighborhood to it, 
and serves as its weight in deterministic partition sums that yield predictions of the theory.                                                                       
{Therefore,} knowledge of bifurcations and stability changes of recurrent patterns 
with the theory's coupling strengths is essential to charting out {the} system's {\statesp}, 
as well to computing values of its observables to arbitrary deterministic accuracy, 
with no probabilistic assumptions.
Here we explore in detail how the {\dft} works for discretizations of a reaction-diffusion PDE, 
in preparation to extending the theory to {\spt} turbulence of flows such as the \KS\ and \NS.
	\end{quotation}

%%%%%%%%%%%%%%%%%%%%%%%%%%%%%%%%%%%%%%%%%%%%%
\section{Introduction}
\label{s:intro} 

\PCedit{Since the 1950s,\rf{MRRTT53}  computational
investigations of  statistical physics, condensed matter physics and quantum field theory
partition sums have typically been} based on 
(1) estimating the desired observable in 
a finite box discretization of the problem's coordinate space, evaluated on a probabilistic
sample of the states of the system, and 
(2) extrapolating such estimates to the infinite spacetime volume, `thermodynamic' limits.

The {\dft}\rf{LC21,CL18} of 
{\spt} chaos / turbulence studied here takes a different path.
It draws its inspiration from
Euler,\rf{Euler1783,Bell05,Patterson88} who, in 1780s, was the first to 
reduce partition sums (over natural numbers) to zeta functions (over primes).  
In the same spirit, {\dft} samples the \statesp\ of a given system systematically
and
hierarchically in terms of its `primes'.
In a \dft, all calculations are {\em ab initio} carried over infinite spacetime {\Blatt}s, 
all contributions are expressed in terms of `primes' invariant under all symmetries of
a given theory, with no  `thermodynamic' limits to take: 
the numerical issue now is how many of {\primeOrbs} have to be evaluated 
to attain a desired accuracy for a given observable.

One can visualize the distinction between the two approaches as evaluating 
an integral of a smooth function
over the unit interval by either 
(1) evaluating it on a probabilistic set of normal numbers, or 
(2) evaluating it on a hierarchically ordered set of rational numbers.
The `box' approach samples the states of the system ergodically, to a finite accuracy. 
The `primes' approach samples the \statesp\ systematically,
by organizing all its solutions hierarchically, 
by symmetries of its {\ELe}, and all their symmetry subgroups. 
Any invariant of a subgroup (a `fixed point') is 
an invariant of the full system, 
and if these symmetries include translations in space and time, 
it is an \emph{exact} infinite spacetime invariant number, 
with no `thermodynamic' limits to take. 

Whether a `box' computation suffices, or the intricate `primes' approach is to be preferred,
depends. The `primes' route offers insights that 
brute computation misses, with potentially significant rewards. 
For example, in chemistry or physics, evaluation of a thousand eigenvalues of a Hamiltonian is an
achievement. For its Euler analogue, the zeros of the Riemann zeta function,
$10^{36}$ eigenvalues were known by 2024. 
In nonlinear dynamics,
a `box' computation  of a ball bouncing between three disks yields 
its escape rate to two digits.\rf{GaspRice89a} 
In contrast, the  Euler-inspired Gutzwiller-Ruelle\rf{gutbook,ruelle}  {\dzeta}s
(turned into computational tools in, for example, \wwwcb{}),
and not much more numerical computation, yield 32 digits.\rf{ChaosBook}

It is in this spirit that this paper develops tools necessary to
application of the \dft\rf{LC21,CL18,WWLAFC22} 
to description of reaction-diffusion  {\spt} chaos and fluid turbulence.
The inspiration comes from 
Beck's\rf{Beck95,Beck02}  chaotic quantization of
discretized Euclidean field theory
and
Dettmann's\rf{Dettmann02}
calculation of its stable synchronized states (see \refappe{s:chaoticQFT}).
What is new thirty years latter, as explained in 
\HREF{https://arxiv.org/pdf/2503.22972v3\#section*.66}
{Sect.~XIII.1 {\em What is new?}} of \refref{CL18}, 
are the Euler-inspired {\spt} {\detZeta}s of the {\dft}.

Euclidean field theories \eqref{defEq} studied in
\refrefs{LC21,CL18,WWLAFC22} are Lagrangian, 
action-principle field theories whose \ELe\ 
are Euler-Lagrange, second order both in space and time.
This paper is about evaluation of {\stabexp}s for
dissipative field theories whose \ELe\ 
are first order in time, second order or higher in space, 
such as the Burgers\rf{Burgers40,hopf50}, \KS\rf{kuturb78,siv} and {\NSe}s.
While we have learned, in the past  quarter century, how to compute 
their numerically exact multi-periodic solutions 
(`exact coherent structures'),
both for
\KS\rf{Christiansen96,SCD07,DCTSCD14,GudorfThesis,orbithunter,WiGuOr25} 
and for
\NS\rf{GHCW07,Visw07b},
the  utility of the Euler-inspired {\spt} zeta functions in describing turbulence 
in deterministic system remains  largely unexplored.\rf{focusPOT}

%%%%%%%%%%%%%%%%%%%%%%%%%%%%%%%%%%%%%%%%
    \paragraph {Outline.}
		\label{p:outline}

\refSect{s:dft}  reviews basic notions of {\dft},
focusing on the {\stabexp} characterization \eqref{lstStabExp}
of the infinite spacetime {\spt}ly  periodic 
solutions of a discretization of 
reaction-diffusion coupled map lattice \eqref{rectDifflatt}.
\refSect{s:orbJacob} describes the reciprocal lattice approach
to evaluation of  {\jacobianOp} spectra and of {\stabexp}s.
Stability of $\BravCell{1}{1}{0}$ {\steady}s is reviewed in \refsect{s:1x1_0}.
In \refsect{s:1xT_0} we derive a closed-form expression for the {\stabexp} 
of  2{D} spacetime spatially steady synchronized states
$\BravCell{1}{\period{}}{0}$ of arbitrary temporal period,
and investigate the coupling $a$ dependence of the
stability and bifurcations of period $\period{}=2$ and $3$ {\lsts}. 
\refSect{s:Lx1_0} describes temporally steady, spatially {\lsts} 
$\BravCell{\speriod{}}{1}{0}$, with spatial periods $\speriod{}=2$ and $3$
examples (mostly) analytically tractable and worked out
in detail. 
In \refsect{s:Lx1_S} we address the simplest {\spt}ly relative time {\lsts} 
$\BravCell{\speriod{}}{1}{1}$, obtained by
shifting a {\steady} in spatial direction at each integer time increment. 
Their  {\stabexp}s are computed in the co-moving frame, with the method 
of \refsect{s:Lx1_0}.
Conclusions follow suit in \refsect{s:summary} 
where our results are summarized and open problems discussed.
%

%%%  Appendices %%%%
%
\refAppe{s:latDFT} 	provides a concise glossary of {\dft}
restricted to this application of it, as well as pointers to the sources and
further reading.
The chaotic quantization work that had inspired this application of the
\dft\ is reviewed in \refappe{s:chaoticQFT}, as are possible future applications, such as
to the lattice QED.
A derivation of \refeq{MandS} is given in \refAppe{s:app2x2}. 
%
%    \PC{2025-10-07} {
%		Add margin pointers to CL18, LC21, Lippolis25  sections.
%	}

%%%%%%%%%%%%%%%%%%%%%%%%%%%%%%%%
\section{\Dft} %{Chaotic {field theory}}
\label{s:dft} 

Let $\Xx_c=\{\ssp_{z}\}$ be a field $\ssp_{z}$ configuration that on every lattice  site $z$ satisfies
(for a glossary, see \refappe{s:latDFT})
\beq
F[\Xx_c]_z=0
\,,
\label{defEq}
\eeq
for example, the reaction-diffusion system \refeq{rectDifflatt} studied in this paper.
The {\dft} $\big(\pS_{det},F\big)$ is given by system's {\ELe} $F_z$, 
and its deterministic {\statesp} 
\beq
\pS_{det}=\{\Xx_c\}
\,,
\label{dft}
\eeq
the set of all solutions of {\ELe} $F$.
{\Dft}'s probability density is a Dirac `porcupine', %,
\beq
p[\Xx]\,=\, \frac{1}{Z}\,\delta(F[\Xx]) 
\,, 
\ee{DiracDeltaExp} 
non-vanishing only if a {\fconf} is a  solution $\Xx\in\pS_{det}$, 
where  $Z$ is the  {\detSum} \eqref{detSumAppe} normalization factor.
	\DL{2026-12-23}{
	I'm adding a `periodic' to  specify that the porcupine below is periodic. Is it not?
	} 
\PC{2026-12-24}{
	Do not add a `periodic'.
	The set of points in the \statesp\  of all field configurations 
	that forms the support for spikes of \emph{nonlinear} porcupine is \emph{never} periodic. 
	At best, it might be topologically self-similar fractal, but I have not seen any such pictures.
	Elaborated in \refsect{s:summary}~Summary.
}

The probability ${1}/{\left|\Det\jMorb_{c}\right|}$ \eqref{detWeight} of state $\Xx_c$ 
is given by the integral over the Dirac delta density \eqref{DiracDeltaExp},
where the {\Hilldet}
\( %beq 
\Det\jMorb_{c}
% \,, 
\) %was ee{Hilldet}
is the determinant of the {\jacobianOp}
\beq 
(\jMorb_c)_{z'z} = \frac{\delta F[\Xx_c]_{z}}{\delta \ssp_{z'}}
%\,.
\ee{jacOrb} 
(for the reaction-diffusion example, see \refeq{jacobOp}).

The key innovation of {\spt} field theory\rf{LC21,CL18} is the notion of the 
per-lattice site, {\spt} \emph{\stabexp} of the state $\Xx_c$,
%  \eqref{lnDetStabExpApp} 
\beq
{\Lyap}_c \,=\, \frac{1}{\PCedit{\vol_{c}}} \ln |\Det\jMorb_c|
\,,
\ee{lstStabExp} % {manipulando0} in blogCats
where $\PCedit{\vol_{c}}$ is the 
\PCedit{lattice volume  over which the solution $\Xx_c$ is computed.}
Predictions of a {\dft} are then encapsulated in its {\detSum}
\beq
Z \,=\, \sum_c \,t_c
\,,
\ee{detSumIntro}
\PCedit{as a sum over weights $t_c=t_c(\Xx_c)$  \eqref{lstWeight1},} 
\beq                                                                                         
t_c \,\propto\, {e}^{-\PCedit{\vol_{c}}{\Lyap}_{c}}
\,.
\ee{lstWeight}
of individual {\lsts}.
\PC{2026-12-24}{
I admit to sneaking in the above  \refeq{lattVolume}, however, above finite lattice volume
 $\vol_c$ needs not be a periodic {\pcell}. But. I would have to digress into 
 sequences of increasing volumes, etc, that explain that the usual song  is stupid. 
 The genius of Euler, or its 
 descendant Professore Gatto Nero is precisely that he does not use 
 such anywhere in our theory.
  }

The series of papers\rf{LC21,CL18,WWLAFC22} 
that develop the {\dft} of {\spt} chaos / turbulence, 
apply the theory to spacetime discretized systems whose {\ELe}  \eqref{defEqSep}
are separable into a local nonlinearity and non-local `lattice hops' parts,
with  {\jacobianOps}  \eqref{jacOrb} of form
\bea
\jMorb &=&  % was \jMorb[\Xx]
{\Diag}- {\Hops} 
								\label{jacOrbD-K}\\
 &~~& {\Diag}_{{z}{z}'} \,=\,  \diag(\ssp_c)_z\delta_{{z}{z}'}
\,,\;\;
{\Hops}_{{z}{z}'} = \Hops[\shift_1,\shift_2,\cdots]_{{z}{z}'}
\,,
\nnu
\eea
where $\shift_j$ {\shiftOp} \eqref{shiftOp2d}
translates the {\fconf}
by a lattice spacing in the $j$th direction, and 
$\diag_z$ is the local, field configuration $\Xx_c$ dependent 
stretching factor\rf{LC21,CL18} at lattice site $z$.

When the local `potential energy' lattice-site term  {\Diag} dominates, one can treat 
the `kinetic energy' coupling  to neighbors terms in {\Hops} as a  perturbation,
\beq
{{\jMorb}}%_{p} 
=  \Diag(\id -\Diag^{-1}\Hops{}) %_p)
\,.
\ee{BotherMe}
The $\ln\Det=\Tr\ln$ identity then expresses the {\stabexp}
%\refeq{lstStabExp}
as a loop expansion
\bea
{\Lyap}-{\Lyap}_{0} 
	&=&
\frac{1}{\vol_{\Bcell{A}}} \Big( \ln |\Det\jMorb| - \ln |\Det\Diag|\Big) 
	\continue
	&=&
- \sum_{\ell\geq1} \frac{1}{\ell}  \Tr \big( {\Diag}^{-1}\Hops{} \big)^\ell
\,.
\label{loopExpand}
\eea
	With the `hops' term $\Hops$ in \refeq{loopExpand} set to zero, 
	single lattice site stretching factors maximize the {\stabexp}.
	For example, in two spacetime dimensions
	\beq
	\Lyap_0 = \frac{1}{\vol_\Bcell{A}}\ln|\diag_{00}\,\diag_{01}\cdots\diag_{\speriod{}\period{}}|
	\,.
	\ee{antiIntStab}
	Coupling to neighbors
	makes the system less unstable, and leads to rich patterns of bifurcations 
	that are the focus of this paper.
	
In this paper, in a continuation of  the program initiated in \refref{Lippolis25},
we  show how one computes {\stabexp}s for a family of dissipative {\dfts},
field theories in which a scalar field $\varphi(x,t)$  %  $\varphi(\vec x,t)$ 
satisfies a one-spatial dimension reaction-diffusion PDE,
\beq
\frac{\partial}{\partial t}\varphi={\diffCon}\,\Delta\,\varphi + V'(\varphi)
\,,
\ee{rectDiffPDE}      % was {GroBec06:sto2}
where ${\diffCon}$ is a diffusion constant, 
$\Delta=\partial^2/\partial{x}^2$ is the spatial Laplacian,
and $V$ is a potential.
Ginzburg-Landau and nonlinear Schr\"odinger equations
are examples of such systems. 

In Kaneko's\rf{Kaneko83,Kaneko84} diffusive coupled map lattice 
discretization of \eqref{rectDiffPDE} one turns the discretized 
coordinates into an integer square lattice $z=n\zeit\in\integers^{2}$
by rescaling the 
lattice constants $\Delta{x}$, $\Delta{\zeit}$ to unit lattice spacings, and by 
rescaling $\varphi(x,t)\Rightarrow{\Phi}\,\ssp_{n\zeit}$ into a dimensionless 
discretized field 
$\ssp_z$, with $\Phi$ a constant of the dimension of the field. 
The resulting discretization of the {\ELe} \eqref{rectDiffPDE},
in form that Beck\rf{Beck02} and
Dettmann\rf{Dettmann02} refer to as `backward-in-time coupling, type $B$
discretization', is
\bea
\ssp_{n,\zeit+1} - \ssp_{n\zeit}
		-
     \diffClatt\,\frac{1}{2}
     \left(\ssp_{n+1,\zeit} - 2\ssp_{n\zeit} + \ssp_{n-1,\zeit}\right)   && 
\label{rectDifflatt}\\   % was {fieldeq}
  - (1-a)(\PCedit{f(\ssp)}_{n\zeit} - \ssp_{n\zeit})   &=& 0
\,,
\nnu
\eea
with $\diffClatt=2{\diffCon}\,\Delta\zeit/(\Delta{x})^2$ 
the dimensionless spacetime lattice diffusion constant.
The spatial Laplacian couples spatially neighboring  lattice site fields with 
coupling strength $\diffClatt$, 
	\PCedit{
and $f$ is related to the local nonlinear potential gradient $V'$ by\rf{GroBec06}
\beq 
f(\ssp)_z - \ssp_z =
\frac{\Delta\zeit}{(1-\diffClatt)\,{\Phi}}\,V'({\Phi}\,\ssp)_z
\,.
\ee{GroBec06:map}
     }
	\PC{2025-09-14}{
Just between us: 
I am not a fan of  this {\diffClatt} parameter. I would have preferred a
second dimensionful parameter $b(\ssp_{n,\zeit+1} - \ssp_{n\zeit})$, so one could have
some anti-integrable limits.
	For $\diffClatt=0$, $f$ in \eqref{GroBec06:map} 
	is a vestige of 1{D} lattice forward-in-time map, but that's 20th century thinking,
	in spacetime there is no site wise forward in time map, one has to forward in time 
	the entire {\pcell}, as is done in the block matrix formulation in \eqref{NonSynchBlock}
	and  \eqref{Lx1_1temp}.
	I do not think this way, as it's not that in the 2nd time derivative case, either.
	
	We might incorporate this discussion into the article itself.
	}
In the  `local nonlinearity' minus `lattice hops'  regrouping \eqref{jacOrbD-K}, 
the {\jacobianOp}  $\jMorb={\Diag}-{\Hops}$ has
the local nonlinear stretching factors
${\Diag}_{{z}'{z}} \,=\,  \diag_{z}\, \delta_{z'z}$ on the diagonal, 
and the non-local, off-diagonal hopping operator 
\beq
\diag_{n\zeit} = - (1-a)f{'}(\ssp_{n\zeit})
\,,\quad
\Hops{} = a\,\frac{1}{2} (\shift_{1} + \shift_{1}^{-1}) -  \shift_{2}
\,.
\label{jMorbMixOrd1}
\eeq
In the index notation,
\bea                  
	(\jMorb_c)_{z'z}  &=& \diag(\ssp_c)_{n\zeit}\, \delta_{nn'}\delta_{\zeit\zeit'} 
	\label{jacobOp}\\                                                               
	&-&  a\,\frac{1}{2}(\delta_{n+1,n'}+\delta_{n-1,n'})\,\delta_{\zeit\zeit'}     
        + \delta_{nn'}\delta_{\zeit+1,\zeit'}
\,.
\nnu
\eea

The  $\big( {\Diag}^{-1}\Hops{} \big)^\ell$ term in  
the {\stabexp} loop expansion \eqref{loopExpand}
is given by all lattice walks generated by sequences of 
$\shift_{1}$,
$\shift_{1}^{-1}$,
and 
$\shift_{2}$
of total number of hops $\ell$,
with a lattice site $z$ visited by a given walk contributing a weight $\diag_z^{-1}$.%
\rf{FieldThe}        % Predrag's 1983 {\em Field Theory} 
The trace restricts the contributions to closed walks, and its cyclic symmetry
contributes the per-unit-volume factor $\vol_c$ to \refeq{loopExpand}.

\DL{2026-12-24}{It is not crystal clear when we go from
	`exact solutions' to periodic solutions. In this section we are using the same notation
	$\Xx_c$ for both non-periodic and periodic states, is that right? However, in the appendix paragraph~\refsect{p:stabexp}, where we go from the
	porcupine~\refeq{DiracDeltaExp} to the `periodic state weight'~\refeq{detWeight}
	we add the  subindex $c$, and so perhaps the reader is brought to think that $c$ means periodic. 
	% I understand we want to be consistent with the notation of the previous papers, though.
	}   
\DL{2026-12-23}{
	Not clear whether the primitive cells or  
	the solutions of the defining equations are 
	periodic. I see no explicit mention of periodicity until after~\refeq{jacobOp}, 
	where we talk about `multi-periodic Bravais sublattice'.
}
\PC{2026-12-24}{
	If the next sentence satisfies your question, please move both comments to 
	LiChCv26blog.tex
}
\PCedit{   %}{2026-12-24}{
While every {\dft}, no matter how anisotropic and inhomogenous,
 has its Dirac `porcupine' \refeq{DiracDeltaExp}
 and its {\detSum} \refeq{detSumIntro},
from now on we will consider only translationally
invariant theories, theories where the {\ELe} are of
the same form for every lattice site.
}
The strategy of {\dft}  is to organize these walks over 
its \statesp\  hierarchically, 
by cyclic subgroups
of its space and time translation symmetries, each restricting a
subset of  deterministic solutions \eqref{dft} to 
a {\spt}ly infinite multi-periodic Bravais sublattice $\lattice_\Bcell{A}$
 \eqref{BravLatt}, tiled by repeats of a finite volume {\pcell} $\Bcell{A}$.
 
\begin{figure}\begin{center}
		\begin{minipage}[c]{0.23\textwidth}\begin{center}
				\includegraphics[width=1.0\textwidth]{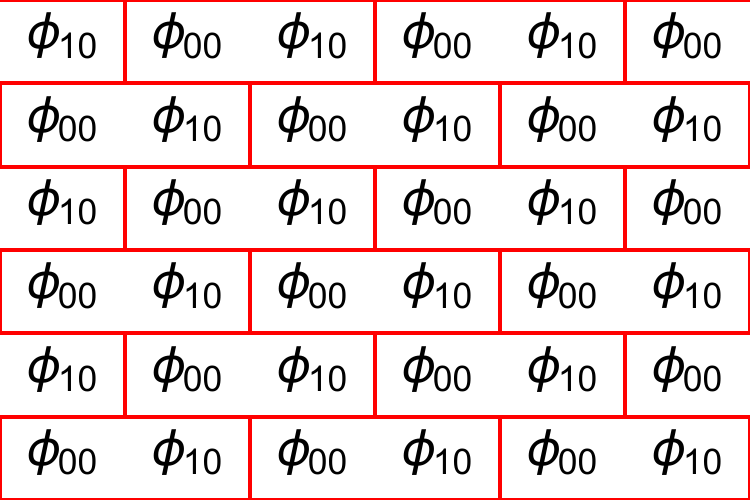}
				\\      (a)
		\end{center}\end{minipage}
		\hskip 2ex
		\begin{minipage}[c]{0.23\textwidth}\begin{center}
				\includegraphics[width=1.0\textwidth]{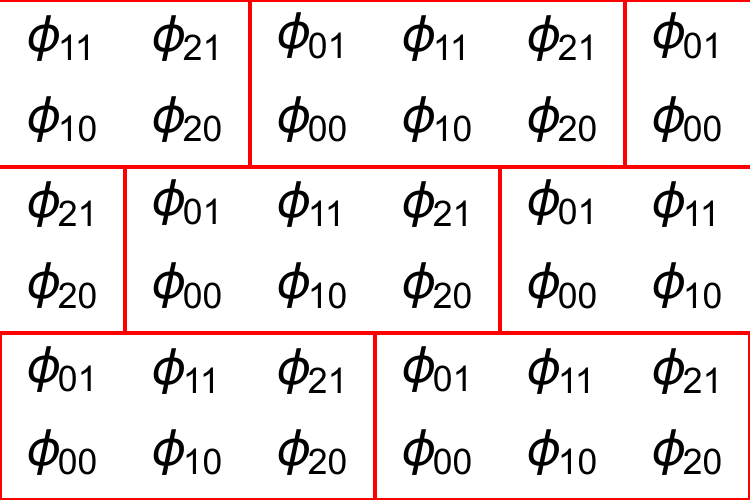} 
				\\     (b)
		\end{center}\end{minipage}
	\end{center}
	\vskip -12pt     
	\caption{\label{f:2x1rpo} 
		Examples of $\LTS{}{}{}$ {\fconfs}, %\refeq{2DHermiteBas},
		together with their {\spt} {\Blatt} tilings 	\eqref{LxT_S},
		visualized as brick walls.
		(a)
		$\BravCell{2}{1}{1}$, primitive vectors
		$\mathbf{a}_1=(2,0)$, $\mathbf{a}_2=(1,1)$;
		(b)
		$\BravCell{3}{2}{1}$,
		% of \reffig{f:BravLatt}\,(a), 
		primitive vectors
		$\mathbf{a}_1=(3,0)$, $\mathbf{a}_2=(1,2)$.
		Rectangular brick (red) encloses the {\pcell}. The tilt $\tilt{}$
		indicates by how much is the next row of bricks shifted.
		For a \mosaic\ visualization, see  \reffig{f:tilings}
		(From \refref{CL18})
		    }
\end{figure}

In  two spacetime dimensions, a  {\pcell} $\Bcell{A}$  \eqref{2DHermiteBasDL} is  spanned by a 
horizontal spatial 
primitive vector
$\mathbf{a}_1=(\speriod{}, 0)$, 
and a tilted spatiotemporal primitive vector
$\mathbf{a}_2=(\tilt{},\period{})$.
A 2{\dmn} {\Blatt}  is uniquely specified by 3 integers
\beq 
\lattice_\Bcell{A}=\LTS{}{}{} 
\,,
\ee{LxT_S} %\eqref{LxT_S}
which we visualize as a brick wall of 
\reffig{f:2x1rpo}
%$\BravCell{3}{2}{1}$ of \reffig{f:2x1rpo}\,(b).
where $\speriod{}$, $\period{}$ are the spatial width, temporal height of
a rectangular brick, with the brick above it shifted by a 
tilt $0 \leq \tilt{}<\speriod{}$.
A {\lst} $\Xx=\{\ssp_{n \zeit}\}$ is specified by values of the 
$\vol_\Bcell{A}=\speriod{}\period{}$  
{\pcell} lattice site fields  $\ssp_{n \zeit}$, 
unrolled over the spacetime {\Blatt} with relative-periodic \bcs
\bea 
\mbox{horizontally: } \quad && \ssp_{n \zeit} \,=\, 
													\ssp_{n + \speriod{}, \zeit} 
\continue
\mbox{vertically: }   \quad && \ssp_{n \zeit} \,=\, \ssp_{n + \tilt{}, 
	\zeit + \period{}} 
\,.
\label{screw} 
\eea

%%%%%%%%%%%%%%%%%%%%%%%%%%%%%%%%%%%%%%%%%%%%%%%%%%%%%%%%%%%
%2022-12-19 Han: figSrc/han/Mathematica/LiChCv26Figure/HL2dpcell.nb
%%%%%%%%%%%%%%%%%%%%%%%%%%%%%%%%%%%%%%%%%%%%%%%%%%%%%%%%%%%%%%%

An invariant of a system's symmetry subgroup is
an \emph{exact} invariant over the infinite spacetime, 
it serves as an invariant marker of a region in
system's {\statesp}, generalizing  
the role of rational ``notches'' on a ruler alluded to in the introduction.
There are no `thermodynamic limit' estimates to take, all calculations are
already performed over the infinite spacetime.

	\PCedit{
To summarize: In {\dft}, one populates the system's \statesp\ \eqref{dft}  by 
 {\lsts} $\Xx_c$,                         
weighing the relative importance of each by its {\stabexp} ${\Lyap}_{c}$,
and truncating the number of {\lsts} in 
the {\detSum} \eqref{detSumIntro} to as many as are needed 
to achieve the desired accuracy of a given observable.
We defer the evaluation of partition sums and {\detZeta}s\rf{CL18} to future work.
In this paper we focus on the evaluation of the weights \eqref{lstWeight}. 

In particular, we
1) show how to determine the {\stabexp} ${\Lyap}_{c}$ of a {\lst}  $\Xx_c$ for lattice discretization 
of a class of dissipative field theories; and%
	}
2) investigate stability and bifurcation structures of representative \PCedit{states}
as a function of the strength of system's nonlinearity.

%%%%%%%%%%%%%%%%%%%%%%%%%%%%%%%%%%%%%%%%%%%%%
\section{Stability of a {\spt}  {\lst}}
\label{s:orbJacob}

\begin{figure}\begin{center}
		\begin{minipage}[c]{0.15\textwidth}\begin{center}
				\includegraphics[width=1.0\textwidth]{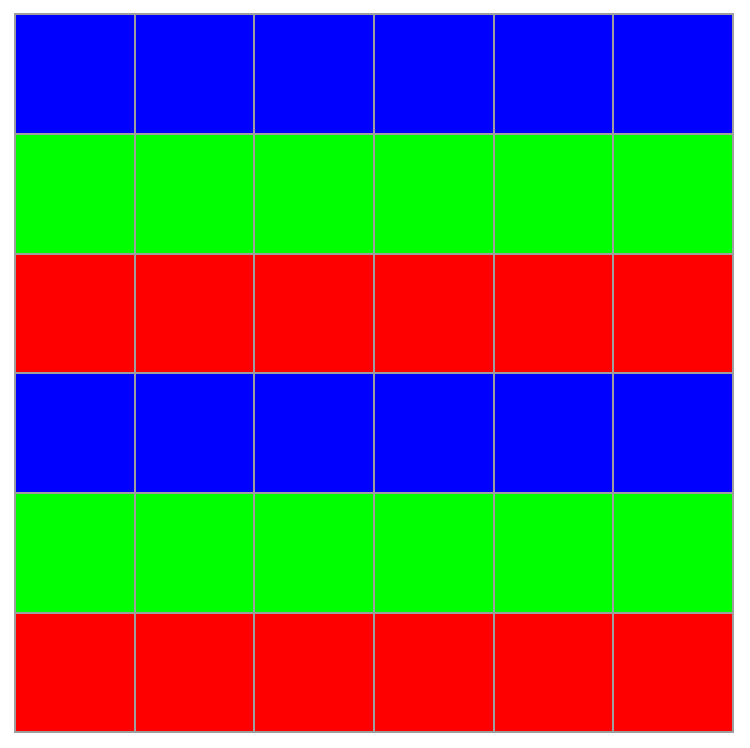}\\(a)
		\end{center}\end{minipage}
		\hskip 1.2ex
		\begin{minipage}[c]{0.15\textwidth}\begin{center}
				\includegraphics[width=1.0\textwidth]{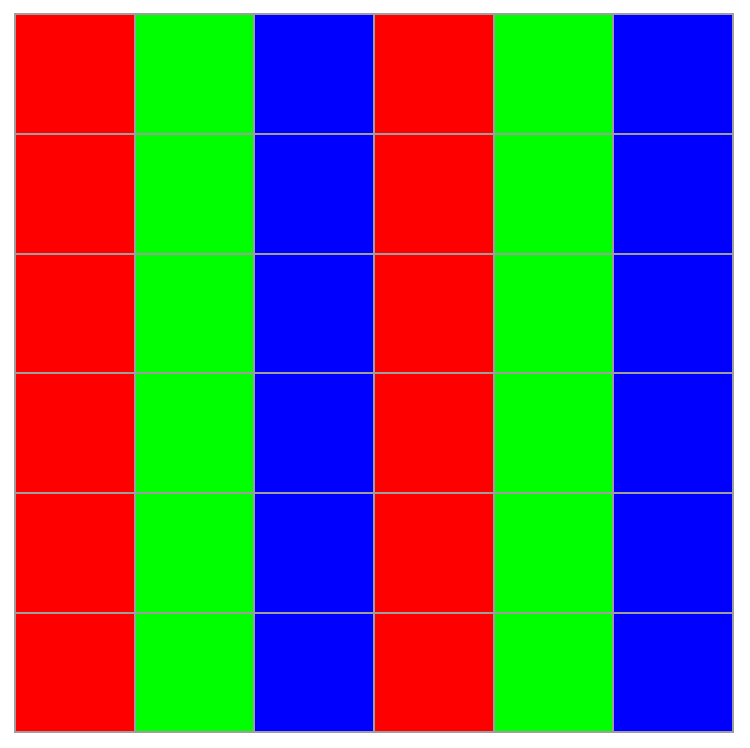}\\(b)
		\end{center}\end{minipage}
		\hskip 1.2ex
		\begin{minipage}[c]{0.15\textwidth}\begin{center}
				\includegraphics[width=1.0\textwidth]{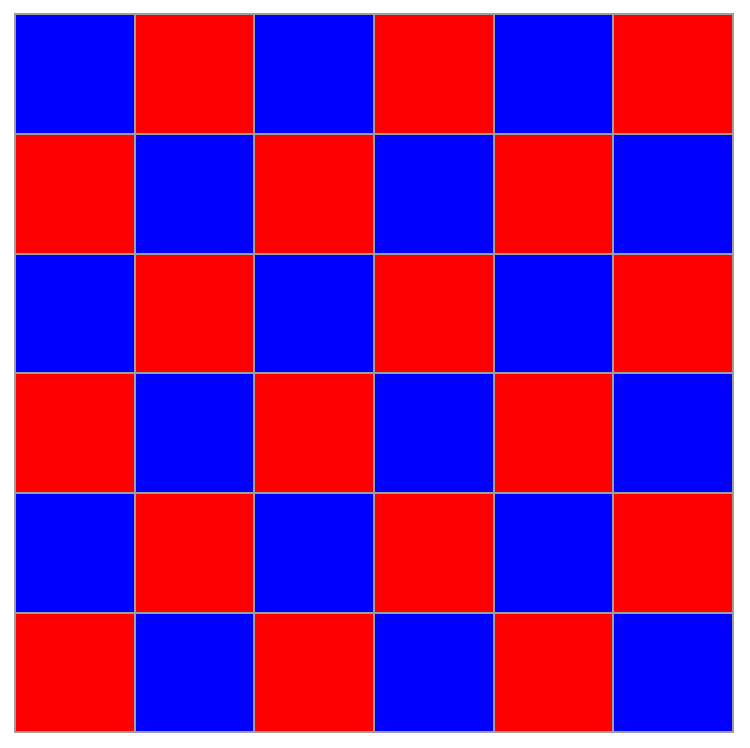}\\(c) % was (a)
		\end{center}\end{minipage}
%		\\\vskip  6pts:1xT_0
\begin{minipage}[c]{0.15\textwidth}\begin{center}
		\includegraphics[width=1.0\textwidth]{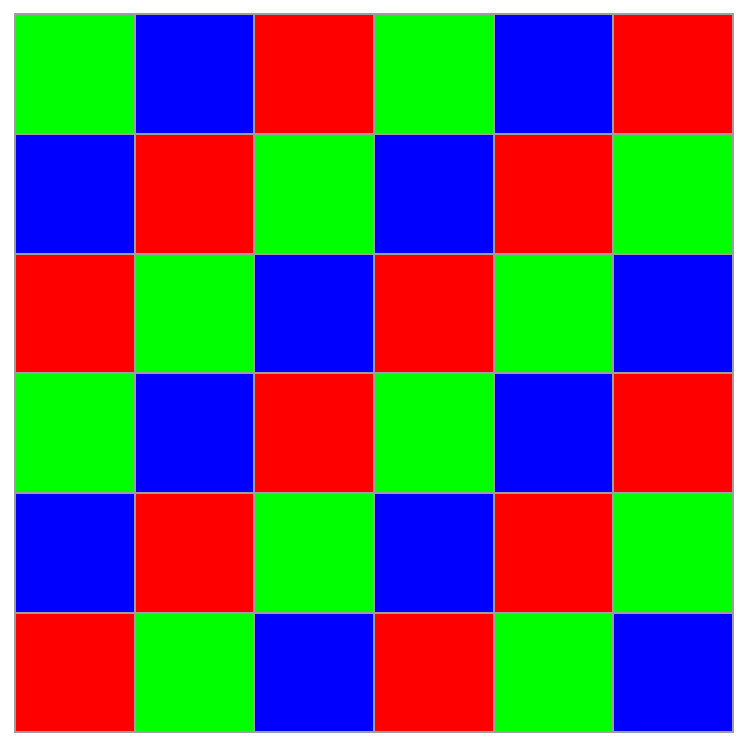}\\(d)
\end{center}\end{minipage}
\hskip 1.2ex
\begin{minipage}[c]{0.15\textwidth}\begin{center}
		\includegraphics[width=1.0\textwidth]{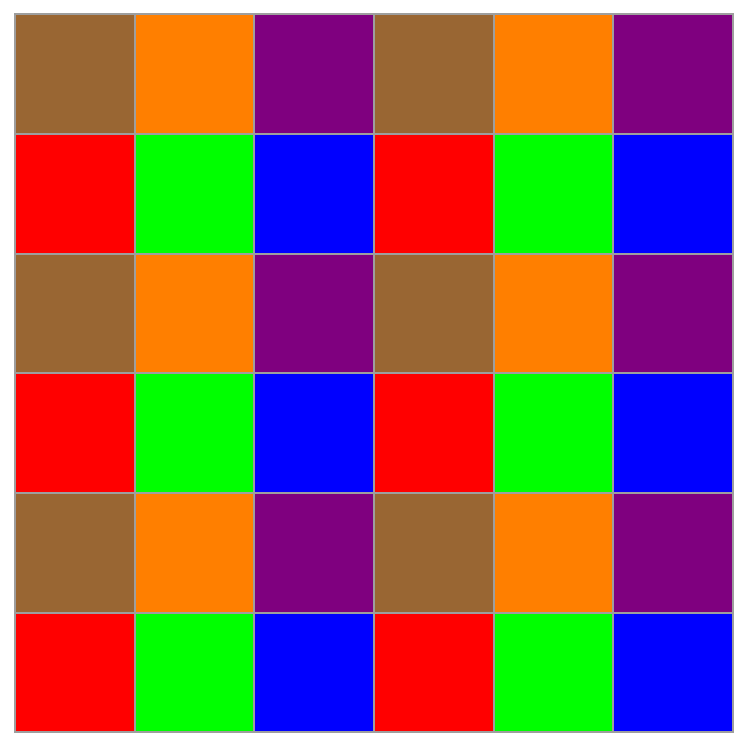}\\(e) % was (b)
\end{center}\end{minipage}
\hskip 1.2ex
\begin{minipage}[c]{0.15\textwidth}\begin{center}
		\includegraphics[width=1.0\textwidth]{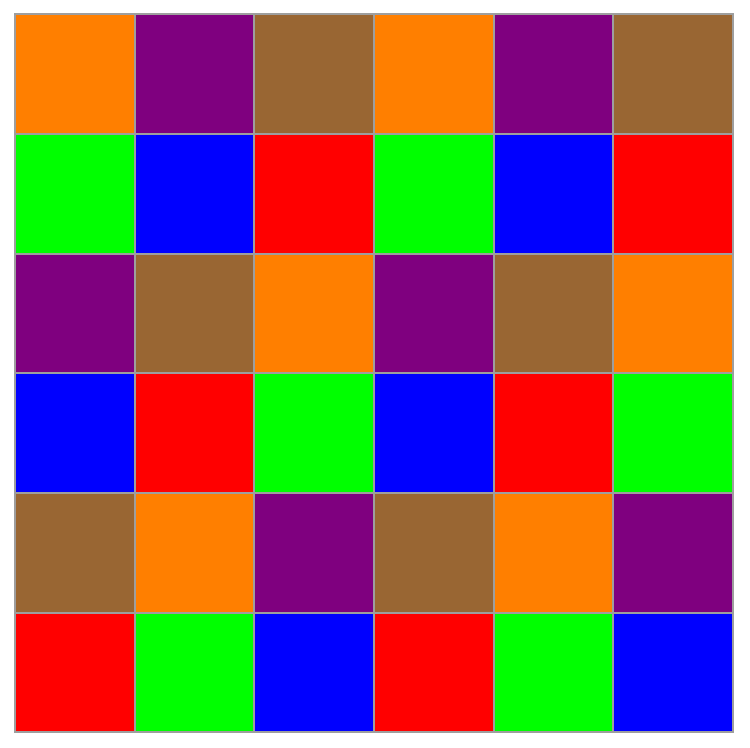}\\(f) % was (c)
\end{center}\end{minipage}
	\end{center}
	\vskip -12pt     
	\caption{\label{f:tilings}
		Examples of
		{\spt} {\mosaic} tilings of
		$\BravCell{6}{6}{0}$ {\pcell} by repeats of smaller prime
		{\lsts}.
(a)
		$\BravCell{1}{3}{0}$ spatially synchronized state of time period 3, 
		repeated  horizontally 6 times, vertically 2 times, \refsect{s:1x3_0}.
(b)
		$\BravCell{3}{1}{0}$ temporally \steady\ of spatial period-3, 
		repeated vertically  6 times, horizontally 2 times, \refsect{s:3x1_0}.
(c)
	$\BravCell{2}{1}{1}$
	relative-periodic {\primeOrb}, spatial period-2, temporal period-1, 
	repeated vertically  6 times, horizontally 3 times, \refsect{s:2x1_1}.
	%compare with \reffig{f:2x1rpo}\,(a).
		For a 
		\HREF{https://youtu.be/HrxX9TBj2zY}
		{you're just another brick in the wall} visualization, see \reffig{f:2x1rpo}\,(a).
(d)
	$\BravCell{3}{1}{1}$ relative-periodic {\primeOrb}, spatial period-3, temporal period-3.
(e)
	$\BravCell{3}{2}{0}$ spatial period-3, temporal period-2.
(f)
	$\BravCell{3}{2}{1}$ of \reffig{f:2x1rpo}\,(b),
	a relative-periodic {\primeOrb}, of spatial period-3, temporal period-6, tilt-1.
(From \refref{CL18})
	}
\end{figure}

Deterministic solutions
\(\Xx_c =\{\ssp_{00},\ssp_{01},\cdots,\ssp_{\speriod{}\period{}}\}\), 
\refeq{defEq}, are zeros $F[\Xx_c]_z=0$ of 
the set of $\vol_\Bcell{A}=\speriod{}\period{}$ equations,
one per each {\pcell} lattice site $z$.
In the spacetime formulation, deterministic chaos and turbulence belong to 
the  anti-integrable\rf{AuAb90,aub95ant,StMeiss98}
corner of Euclidean field theory,
dominated by local `potential' terms, such as  {\Diag} in \refeq{jacOrbD-K},
with tens of thousands of {\lsts} $\Xx_c$ easily determined%
\rf{Christiansen96,SCD07,DCTSCD14,GudorfThesis,orbithunter,WiGuOr25,LC21,CL18,WWLAFC22} 
by using as the initial guesses the non-interacting
lattice sites spatiotemporal {\mosaic}s $\Mm_c$
of \reffig{f:tilings} and \refeq{Mm}.

While a $\Xx_c$ {\lst} is $\lattice_\Bcell{A}$-periodic, its perturbations are not restricted to
the periodicity of the $\lattice_\Bcell{A}$ subspace,\rf{Pikovsky89,LC21,CL18}
so the reciprocal lattice {\jacobianOp} \eqref{jacOrbD-K},
\bea
\tilde{\jMorb}_c(k_1,k_2)_{m_1 m_2} &=&
												\label{jacOrbD-KRecipr}\\
																& &
\tilde{\Diag}_c(k_1,k_2)_{m_1 m_2} - \tilde{\Hops}(k_1,k_2)_{m_1 m_2}
\,,
\nnu
\eea
	\PC{2026-12-22}{
Should this be $\tilde{\jMorb}_c(k_1m_1;k_2m_2)$?
	}
has a continuous spectrum, and the {\stabexp} \refeq{lstStabExp} is evaluated as
an integral over the reciprocal lattice first {Brillouin} zone \eqref{d-BrillZ},
\beq
	{\Lyap}_c =
	\frac{1}{(2\pi)^2} \int_{\Bcell{B}}\!d k_1 d k_2\,
	\ln \left| \Det \tilde{\jMorb}_c(k_1,k_2) \right|
	\,.
	\label{StabExp} % was {lnDetStabExpApp}   % \tag{\ref{StabExp}} 
\eeq
	\PC{2026-12-08}{
	Fourier transformed operators as stated here are screwed up, fix, write out
	$\tilde{\jMorb}$, include the tilts $\tilt{}$.
	}
In the reciprocal space 
the hopping operator is diagonal,
\[
\tilde{\Hops}(k_1,k_2)_{m_1 m_2} = \Big(a\,\frac{1}{2} (e^{i\,k_1} + e^{-i\,k_1}) -  e^{i\,k_2}\Big)
															   \delta_{m_1 m_2}
\,,
\]
while the nonlinear stretching factors form a $\speriod{}\period{}${\dmn} non-diagonal matrix,
\[
\tilde{\Diag}_c(k_1,k_2)_{m_1 m_2} =
- (1-a)\sum_{n,\zeit} e^{i(k_1-k_1')n + i(k_2-k_2')\zeit}\diag_{n\zeit}
\,.
\]
		\PC{2025-10-12} {Write her the correct \bcs\ for tilted {\pcell}s:
			\\
with 
$k_1={2\pi m_1}/{\speriod{}}$,
${k}_{2}  = {2\pi}(-m_1 {\tilt{}}/{\speriod{}} + m_2)/{\period{}}$
for  a  \pcell\ $\LTS{}{}{}$.
	}
		\PC{2025-10-12} {
	Should emphasize someplace that due to {\stabexp} Bloch band integral 
	\eqref{StabExp}, {\lst} weights \eqref{lstWeight} are 
	multiplicative.
		}

    \subsection{\PCedit{Choice of potential}}
	\label{s:potential}

	\PCedit{
% 2026-12-26 Based on  2mar2022 siminos/spatiotemp/chapter/deviation.tex, blogCats.tex
Except for the {temporal Bernoulli}\rf{LC21} 
and {\catlatt}\rf{CL18} \eqref{sptCatlatt},
for which the {\lst} {\ELe} are piecewise linear and easily solved, for
	nonlinear {\dfts} the {\lsts} are roots of
	polynomials of arbitrarily high order. In general, we take a
	pragmatic, numerical route, and search for the fixed-point solutions
	starting with the deviation of an approximate {\fconf},
given by an anti-integrable limit {\mosaic}, from
the true {\lst} that satisfies the {\ELe} everywhere,
	and minimizing this deviation by a variational or
	optimization method\rf{CvitLanCrete02,lanVar1,orbithunter,AshSch23,LasBur26}.
Here, however, we find  analytic  form of a solution  insightful.
Such solutions which exist for a set of small lattice volume {\lsts}.
}

The simplest nonlinear local potential $V(\ssp)$ is 
a cubic, two parameter $\phi^3$  polynomial 
\[ %]beq
V(\ssp_z) = \frac{\mu^2}{2}\ssp_z^2 + \frac{g}{3!}\ssp_z^3
\,,
\] % ee{actionDscr}
with the scalar field $\phi$, the Klein-Gordon mass $\mu$, 
and a  cubic nonlinearity parameter $g$.
  As Hampton and Meiss\rf{HamMei21,HamMei22,HamMei23} show, 
  there is a rich repertoire of anti-integrable
  limits for the 2-parameter case.
  A parameter can be eliminated by additional assumptions,
		\PCedit{
for example by setting spatial and temporal couplings
to be of equal strength, as in the $\mu$-parameterized
Euclidean $\phi^n$ theories,
\refeq{sptHenlatt}.\rf{CL18,WWLAFC22}  
	}

For the diffusive coupled map lattice discretization \eqref{rectDifflatt},
Beck's idea (see \refappe{s:chaoticQFT}) %was {s:HillHistory})
was to maximize spacetime chaos.
\PCedit{He fixed a parameter in \refeq{GroBec06:map}} by
taking the local, lattice site nonlinearity to be the unimodal Ulam map
	\PCedit{
\bea
f(\ssp)_z	&=&                 % PC removed T_2(\ssp) = 
		2\ssp^2_z-1                       
\continue
\diag(\ssp)_z	&=& 4\ssp_z
\,,
\label{UlamMap}
\eea
	}
with the two monotone branches of parabola 
labeled by a 2-letter alphabet  \eqref{alphabet},
in the ChaosBook convention\rf{symb_dyn}
\beq
\A  = \{0,1\}
\,,
\ee{binAlphabet}
and  {\mosaic}s that
can be colored with two colors, let's say 
$\Ssym{0}=$white and 
$\Ssym{1}=$black.
	\PCedit{
In temporal evolution of 1{\dmn} maps, the
field is restricted to the non-escaping initial 
values $|\ssp|\leq1$, but, as we shall see below, 
there is no such restriction for a {\spt}  theory.
	}

Beck's parameterization of lattice site nonlinearity 
\refeq{UlamMap} leads to a $\phi^3$ field theory
that differs significantly from the Euclidean field theories 
\eqref{sptTempKG}-\eqref{sptPhi4}
investigated in detail in \refref{WWLAFC22}.
In particular, while there $\mu\to\infty$ is an  anti-integrable limit,%
\rf{AuAb90,aub95ant,StMeiss98}
here \PCedit{Beck's parameter} $a\to0$ only suppresses interactions with spatial neighbors,
leading, \emph{inter alia}, 
to bifurcations for small values of the diffusion parameter $a$, see \refsect{s:summary}.

We have checked our results also for Beck's $T_3$ Chebyshev polynomial
$\phi^4$ theory, but, as results are similar, do not report them here.
In this paper all calculations are carried for Beck's $\phi^3$  theory \PCedit{\eqref{UlamMap}}
in two spacetime dimensions.

%%%%%%%%%%%%%%%%%%%%%%%%%%%%%%%%%%%%%%
%%%%%%%%%%%%%%%%%%%%%%%%%%%%%%%%%%%%%%

    \subsection{\PCedit{{\Spt}ly {\lsts} investigated here}}
    \label{s:BlattsList}
 
\DL{2026-12-24}{The way I understand it is $\BravCell{\speriod{}}{1}{1}$ is either $L$-dimensional spatial,
or 1-dimensional spatiotemporal. What do you think?}
\PC{2026-12-25}{Does the new text here make it clearer?}
{\Lsts} are determined using as the initial guesses 
spatiotemporal {\mosaic}s $\Mm_c$ (see  \refeq{Mm} and
examples of mosaics of \reffig{f:tilings}).
What follows is computations of stability 
 and bifurcations for a representative set of 
0-, 1- and 2{\dmn} spatiotemporal {\Blatt}s \eqref{LxT_S} studied in this paper.
		\PCedit{{\Lsts} follow the usual dynamical systems hierarchy: 
0{\dmn} {\spt}ly constant states,
1{\dmn} time-evolving, spatially synchronized states, 
1{\dmn} spatially oscillatory, constant in time states, 
2{\dmn} {\spt} spatially varying, traveling in time states, 
with solutions that are either fully or in part analytic.
While the states can belong to 0{D} or 1{D} periodic subspaces, stability
perturbations of {\lsts} are always continuous spectrum, fully  2{\dmn}.

This is only a start of learning how to turn {\dft} into a practical tool.
For example, no genuine 2{\dmn}  $\BravCell{\speriod{}}{\period{}}{\tilt{}}$ multi-{\lsts}, 
which can only be computed numerically, are presented here.
	}
		\PCedit{
\begin{itemize}
	\item 0{D} lattice $\BravCell{1}{1}{0}${} single lattice site {\steady} (\refsect{s:1x1_0})
	\item 1{D} temporal lattice $\BravCell{1}{\period{}}{0}${} spatially synchronized time-{\lsts}    (\refsect{s:1xT_0})
	\begin{itemize}
		\item  1{D} temporal lattice $\BravCell{1}{2}{0}${}  
					spatially synchronized time period 2  (\refsect{s:1x2_0}) 
		\item 1{D} temporal lattice $\BravCell{1}{3}{0}${} 
					spatially synchronized time period 3 (\refsect{s:1x3_0}) 
	\end{itemize}	
	\item 1{D} spatial lattice $\BravCell{\speriod{}}{1}{0}${} spatially periodic time {\steady}s (\refsect{s:Lx1_0})
	\begin{itemize}
		\item 1{D} spatial lattice $\BravCell{2}{1}{0}${} spatial period 2 time {\steady}s  (\refsect{s:2x1_0})
		\item 1{D} spatial lattice $\BravCell{3}{1}{0}${} spatial period 3 time {\steady}s (\refsect{s:3x1_0})
	\end{itemize}
			\PCedit{
	\item 2{D} spatiotemporal lattice  $\BravCell{\speriod{}}{1}{\tilt{}}${} spatially periodic time traveling states (\refsect{s:Lx1_S})
	\begin{itemize}
		\item 2{D} spatiotemporal lattice $\BravCell{\speriod{}}{1}{1}${} spatially periodic time traveling states (\refsect{s:Lx1_1})
		\item  2{D} spatiotemporal lattice $\BravCell{2}{1}{1}${} spatial period 2  time traveling states (\refsect{s:2x1_1})
	\end{itemize}
					}
\end{itemize}	
	} % end PCedit

%%%%%%%%%%%%%%%%%%%%%%%%%%%%%%%%%%%%%%%%%%%%%
\section{\Steady\ $\BravCell{1}{1}{0}$}
\label{s:1x1_0} 

		\PC{2026-12-08}{
Would be cute if we cite the Feynman paper that introduced the Feynman's trick?  :)
Domenico, do you cite whoever did this contour integral first? Not Feynman?
	} 
We begin by reviewing the stability analysis\rf{Dettmann02,LC21,CL18,Lippolis25} 
\PCedit{
of the simplest, yet non-trivial stability configuration, a {\spt} {\steady}} 
$\BravCell{1}{1}{0}$, of spatial period $\speriod{}=1$ and temporal period $\period{}=1$, 
\ie, with field of the same constant value $\ssp_{n\zeit} =\ssp$ on every lattice site.
The space and time derivatives vanish, so
the {\ELe} \eqref{rectDifflatt} with quadratic nonlinear term \eqref{UlamMap} reduce to
\beq
2\ssp^2 - \ssp  -1 = (2\ssp+1)(\ssp-1)
= 0
\,,
\label{defEqUlam}
\eeq
with the left and the right roots of the parabola \eqref{defEqUlam}
the two {\steady}s $\ssp_c$,
\bea
\ssp_0  &=&  \;\; 1 \,,\qquad\;  \Ssym{z}=0 \,,
\continue
\ssp_1 &=& -1/{2} \,,\quad  \Ssym{z}=1
\,,
\label{steady1}
\eea
with mosaics $\Mm_c$ infinite spacetime of the same color, for either of 
the two 2-letter alphabet \eqref{binAlphabet} letters.

\begin{figure} %[tbh!]
	\centerline{
		\scalebox{.55}{\includegraphics{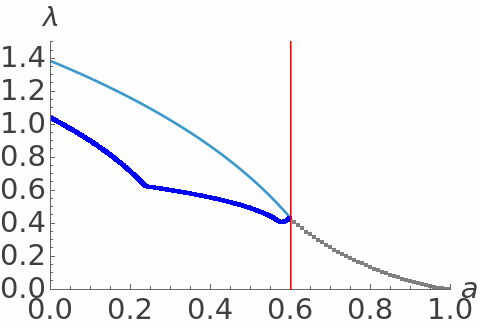}}
	}
	\caption{\label{SteadSt01lam}
		The {\stabexp} vs. coupling strength $a$ for the $\Xx_{01}$ {\spt}ly {\steady} (dark blue),
		and the spacetime {\steady}  $\Xx_0$ \eqref{steady1} (light blue and gray).
	}
\end{figure}

The reciprocal lattice  {\jacobianOp}  \eqref{jacOrbD-KRecipr} is diagonal
\beq
\PCedit{\tilde{\jMorb}} %_c(k_1,k_2)_{m_1 m_2} 
=  
\Big(-a\cos k_1 + e^{-ik_2}-(1-a)\,4\,\ssp_c \Big) \delta_{m_1 m_2}
\label{sseig}
\,,
\eeq
and with stretching factors \eqref{UlamMap}, 
$a=0$, the values of {\stabexp}s are
\bea
\diag_0  &=&  \;\; 4   \,,\quad\; \Lyap(0)_0 = 2 \Lyap_1
\continue
\diag_1 &=& -{2} \,,\quad \Lyap(0)_1 = \ln2 = 0.693\dots
\,,
\label{steady2}
\eea
see, for example, 
\reffigs{SteadSt01lam}{lamp2p1T2}.
%
%%%%%%%%%%%%%%%%%%%%%%%%%%%%%%%%%%%%%%%%%%%% 
\begin{figure}
	\begin{center}
		\includegraphics[width=0.4\textwidth]{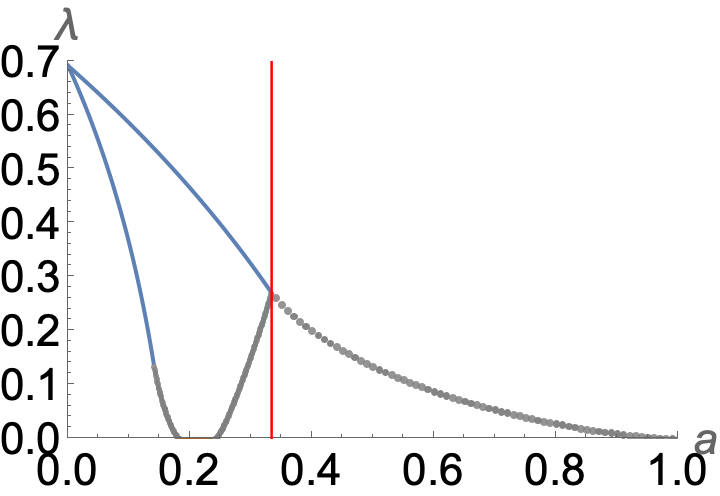}
	\end{center}
	\caption{\label{lamp2p1T2}
		The {\stabexp} ${\Lyap}$ versus strength of coupling $a$ for the spacetime {\steady} 
		 %$\BravCell{1}{1}{0}$ $\phi=-1/2$ 
		 $\Xx_1$ \eqref{steady1}
		 (upper curve), 
		and the temporal period-2 synchronized state 
		 $\BravCell{1}{2}{0}$ (lower curve). 
		Solid blue curve: full spectrum of the {\jacobianOp} is unstable and ${\Lyap}$ is given by~\eqref{SynchStAllpLam}. Grey dots: spectrum has mixed
		stabilities and ${\Lyap}$ is given by integral \eqref{k1intk1}, evaluated numerically. 
		The red vertical line flags the value of $a=1/3$ 
		at which a part of the spectrum turns stable, 
		while the temporal period-2 state disappears.
				}  
\end{figure}
%%%%%%%%%%%%%%%%%%%%%%%%%%%%%%%%%%%%%%%%%%%% 
% 
 %
%%%%%%%%%%%%%%%%%%%%%%%%%%%%%%%%%%%%%%%%%%
%%%%%%%%%%%%%%%%%%%%%%%%%%%%%%%%%%%%%%%%%%
%
%
%%%%%%%%%%%%%%%%%%%%%%%%%%%%%%%%%%%
\begin{figure} %[tbh!]
	\vskip 0.1cm
	\centerline{
		\scalebox{.55}{\includegraphics{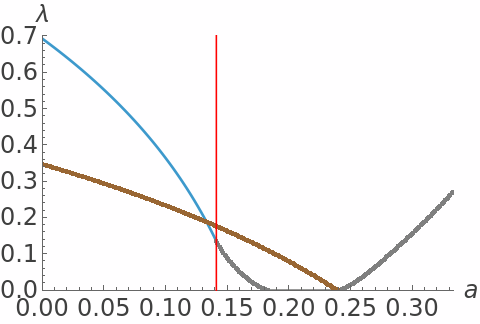}}}
	\caption{\label{Bloch01p2SS}
		The {\stabexp} vs. coupling strength $a$ for the Bloch band of the $\Xx_{01}$ {\spt}ly {\steady} (brown) coming from $\Lambda_{k,+}$ and the synchronized period-2 state (blue and gray).
		}
\end{figure}
%%%%%%%%%%%%%%%%%%%%%%%%%%%%%%%%%%%
%\tilde{\Diag}_{m_1 m_2}

The {\stabexp} yields the 
result~\refeq{SynchStAllpLam} as long as  $|\Lambda_{k_1,k_2}(a)|>1$, which is true for $a<a_*$ (red vertical line in~\reffig{lamp2p1T2}). For stronger couplings, 
some eigenvalues become stable, depending on the space frequency $k_1$, 
and the integral in $dk_1$ from~\refeq{StabExp} is evaluated
numerically over the frequency interval that makes the eigenvalues unstable (details in~\refref{Lippolis25}):
\beq
{\Lyap}_c(a) =  \frac{1}{2\pi} \int_{-k_1^*}^{k_1^*} dk_1 \ln|(1-a)\,4\,\ssp_c+a\cos k_1|
\,.
\label{k1intk1}
\eeq
Overall, the {\stabexp} exponent ${\Lyap}$ is always strictly positive 
for the spacetime {\steady} (\reffig{SteadSt01lam}, \reffig{lamp2p1T2} top curve), 
and it decreases
to vanish for $a\rightarrow1$ (no lattice site nonlinearity), 
as expected.   

\PC{2026-12-08}{
	Contrast with CL18, not   as here, where the $k_2$ integral is easy:
	\\
	While it is possible to evaluate such \steady\ integrals analytically 
	(see, for example, partition functions with twisted boundary conditions 
	of Ivashkevich \etal,\rf{IvIzHu02} and 
	papers\rf{Guttmann10,Martin06,Economou06} on 
	%\HREF{https://math.stackexchange.com/questions/288530/help-%computing-an-integral-for-greens-function-of-a-discrete-%laplacian-on-a-squ} 
	{Green's function of a discrete Laplacian on a square lattice}), there 
	are no analytic formulas for general \lsts, so we evaluate all such 
	integrals numerically. An example is the  $\mu^2 = 1$ {\catlatt} 
	{\stabexp} ${\Lyap}$ evaluated below in \refeq{catlattStabExp}. 
	
	The spatiotemporal \steady\ calculations are simple, as their {\jacobianOp}s are 
	fully diagonalized by Fourier transforms. For a spatiotemporal \steady\ the 
	unit hypercube {\pcell} state is \emph{prime}, all other {\lsts} over 
	larger {\pcell}s are non-prime repeats of the unit hypercube  {\lst} (see 
	\refsect{s:1DprimeOrb}). 
	%was {s:repeats}). 
}

%%%%%%%%%%%%%%%%%%%%%%%%%%%%%%%%%%%%%%%%%%%%%
\section{Temporal $\BravCell{1}{\period{}}{0}$}
\label{s:1xT_0}

\PCedit{
Spatially synchronized, time {\lsts} $\BravCell{1}{\period{}}{0}$ are 
solutions of the set of \period{} time lattice site index $\zeit$ cyclic permutations 
of  {\ELe} \eqref{rectDifflatt},
	\beq
	\ssp_{n\zeit}  -  (1-\diffClatt){f(\ssp)}_{n\zeit}  
	+\ssp_{n,\zeit+1} - \ssp_{n\zeit}= 0
	\,.
	\ee{e:1xT_0}
As for a spatially synchronized state 
the field is the same for any spatial position $n$,
\(
\ssp_{n\zeit} = \ssp_{\zeit}
\,,
\)
the spatial lattice derivatives vanish, 
and {\lsts} are computed on a 1{D} temporal lattice temporal lattice
 {\pcell} of \period{} lattice site fields.
	
	With the Ulam map quadratic nonlinear term \eqref{UlamMap} they are
	a set of \period{} quadratic equations, for which, thanks to the work of 
	Gallas \etal,\rf{Gallas99,EG05,EG05a,EndGal06,Gallas18,Gallas20},
	as well as \refrefs{Brown81,HitZe85,Stephen1992A,Bmack93},
	great deal is known analytically about their periodic solutions.	
}

What makes  spatially synchronized states \emph{not} 1{D} temporal
lattice systems is their 2{D} spacetime stability.\rf{AGGN91,GadAmr93,Dettmann02,Lippolis25}
	\PCedit{
In dynamical systems aproaches to stability, one computes the Lyapunov exponents by
stepping forward in time,
while on 1{D} temporal lattice we characterize {\spt} stabilty by {\lst}s
{\stabexp}.  By Hill's formula,\rf{LC21,LC22} the temporal evolution is
one of methods of evaluation of the {\stabexp}, sometimes convenient in 1{D},
awkward in higher {\spt} dimensions. What follows is one possible implementation
of the time-stepping approach.
	}

The forward-in-time
temporal matrix Jacobian computed for rectangular \pcell\ 
$\BravCell{\speriod{}}{\period{}}{0}$,
is a cyclic matrix of eigenvalues depending on the 
 spatial frequency, besides the lattice coupling strength.

Let us examine the stabilities of these spatially synchronized states 
of arbitrary temporal periodicity, by computing the {\jacobianOp} from the 
functional derivative \refeq{jacOrb} of the defining \eqref{rectDifflatt}. 
\begin{gather}                                                        
    \jMorb_{zz'} = 
     \delta_{nn'}G - \frac{a}{2}(\delta_{n+1,n'}\delta_{\zeit\zeit'}+\delta_{n-1,n'}\delta_{\zeit\zeit'})
    \\
    G \equiv \delta_{\zeit+1,\zeit'} - \delta_{\zeit\zeit'}\bigg((1-a)+V''(\ssp_\zeit)\bigg)
\end{gather}
or as a block matrix
\beq
    \jMorb = 
    \begin{pmatrix}
    G & -\frac{a}{2}I_T & 0 & 0 & \dots & -\frac{a}{2}I_T \\ 
    -\frac{a}{2}I_T & G & -\frac{a}{2}I_T & 0 \\
    0 & -\frac{a}{2}I_T & G & -\frac{a}{2}I_T \\
    0 & 0 & -\frac{a}{2}I_T & G \\
    \vdots &  &  &  & \ddots
    \\
    -\frac{a}{2}I_T
    \end{pmatrix}
\ee{NonSynchBlock}
we can easily block diagonalize this by putting it in Fourier space, leaving us with
\begin{equation}
    \jMorb = \bigoplus_{m_1=0}^{L-1}(G-a\cos k_1), \quad k_1 = \frac{2\pi m_1}{L}
\label{oneFblock}
\end{equation}
with determinant
\begin{equation} %\label{pullout_G}
  %  \det \jMorb = \det(G)^L\prod_{m_1=0}^{L-1}\det(I_T-a G^{-1}\cos k_1)
   \det \jMorb = \prod_{m_1=0}^{L-1}\det(G-I_Ta\cos k_1)
\label{detJ_G}
\end{equation}
and {\stabexp} in the infinite primitive cell limit
\beq
\label{synchonized_state_integral}
{\Lyap} =  \lim_{T\rightarrow \infty}
                   \frac{1}{T} \int_{-\pi}^\pi  \frac{dk_1}{2\pi}\log \left|\det (G-I_Ta\cos k_1)\right|
\,.
\eeq
%where $g_\zeit$ are the eigenvalues of $G$. We can diagonalize $G$ for arbitrary temporal periodicity. 
Let us rewrite the matrix inside the integral as 
\begin{equation}
    G -I_Ta\cos k_1 = 
    \begin{pmatrix}
    -D_0 & 1 & 0 & 0 & \dots \\
    0 & -D_1 & 1 & 0 \\
    0 & 0 & -D_2 & 1 \\
    0 & 0 & 0 & -D_3 \\
    \vdots &  &  &  & \ddots
    \\
    1
    \end{pmatrix}
\,,
\end{equation}
where $D_\zeit = (1-a) + V''(\ssp_\zeit) + a\cos k_1$. Of course, if we are looking at temporal periodicity $\tau$ (not necessarily $\tau = T$), then $D_\zeit = D_{\zeit+\tau}$. The determinant for this can be explicitly computed using the co-factor expansion, yielding 
\begin{equation}
    \det \left(G-I_Ta\cos k_1\right) = -D_0\det G_0 + \det G_T
    \,,
    \label{Gsplit}
\end{equation}
where we have two easily diagonalizable matrices
\begin{gather}
    G_0 = 
    \begin{pmatrix}
    -D_1 & 1 & 0 & 0 & \dots \\
    0 & -D_2 & 1 & 0 \\
    0 & 0 & -D_3 & 1 \\
    0 & 0 & 0 & -D_4 \\
    \vdots &  &  &  & \ddots
    \\    
    \end{pmatrix}
    \\
    G_T = 
    \begin{pmatrix}
    1 & 0 & 0 & 0 & \dots \\
    -D_1 & 1 & 0 & 0 \\
    0 & -D_2 & 1 & 0 \\
    0 & 0 & -D_3 & 1 \\
    \vdots &  &  &  & \ddots
    \\    
    \end{pmatrix}
\end{gather}
leaving us with 
\begin{equation}
    \det\left(G-I_Ta\cos k_1\right) = (-1)^{T+1}\bigg(1-\prod_{t=0}^{T-1}D_\zeit\bigg)
\,.
\label{detG}
\end{equation}
If it is the case that the product $|\prod_\zeit D_\zeit|> 1$ over one temporal period $\tau$, then 
we can write ${\Lyap}_T$ as 
\bea
%\nonumber
  {\Lyap} &=& %\lim_{T \rightarrow \infty} \log\right[ (-1)^{T+1}\bigg(1-\prod_{t=0}^{T-1}D_\zeit\bigg) \left]  \\
    \lim_{T \rightarrow \infty} \frac{1}{T} \int_{-\pi}^\pi  \frac{dk_1}{2\pi}\log\bigg|1-\prod_{t=0}^{T-1}D_\zeit\bigg| 
  \continue 
    &=&    
     \lim_{T \rightarrow \infty} \frac{1}{T}  \int_{-\pi}^\pi  \frac{dk_1}{2\pi} \sum_{t=0}^{T-1} \log| D_\zeit| 
     \,.
\label{lamT}     
\eea
Furthermore, we have $T=r\tau$, with $r$ number of repeats, and
\bea
    {\Lyap} &=& \lim_{T \rightarrow \infty} \frac{1}{T} \int_{-\pi}^{\pi}  \frac{dk_1}{2\pi} \sum_{t=0}^{T-1} \log | D_\zeit| 
    		 \continue
    &=&  \lim_{r \rightarrow \infty} \int_{-\pi}^{\pi}  \frac{dk_1}{2\pi} \frac{1}{r\tau} \sum_{t=0}^{\tau-1} \log |D_t|^r 
    		\label{synchint} \\ 
    &=& % \frac{1}{\tau} \sum_{t=0}^{\tau-1} \int_{-\pi}^{\pi}  \frac{dk_1}{2\pi}\log |-D_t|
 \frac{1}{\tau}\sum_{t=0}^{\tau-1}\int_{-\pi}^\pi  \frac{dk_1}{2\pi}\log |(1-a)+V''(\ssp_t)+a\cos k_1|
    		\nnu 
\,.
\eea
In other words, in the infinite domain limit, ${\Lyap}$ just evaluates to a finite sum. The condition $|\prod_t D_t|> 1$ over one temporal period $\period{}$,
once $a$ is fixed, is verified in general for $k_1$ in some subinterval of $[-\pi,\pi]$, which reduces the limits of integration of~\refeq{synchint}. 
This issue will be clarified in the following sections. In the special case of the coupling $a$ being such that  $|\prod_t D_t|> 1$ for all $k_1$ $\in[-\pi,\pi]$,  
the integral in~\refeq{synchint} can be evaluated analytically, to yield (now denoting $V''(\ssp_t) \equiv V''_t$)
\begin{equation}
    {\Lyap} = \frac{1}{\tau}\sum_{t=0}^{\tau-1}\log\frac{|a-1-V''_t|+\sqrt{(a-1-V''_t)^2-a^2}}{2}
\,.
\label{SynchStAllpLam}    
\end{equation}
A somewhat simpler result can be gotten in the anti-integrable limit when $|g^{-1}a|\ll1$. 
To see this, let us rewrite the determinant of the Jacobian~\refeq{detJ_G} as 
\begin{equation} \label{pullout_G}
 \det \jMorb = \det(G)^L\prod_{m_1=0}^{L-1}\det(I_T-a G^{-1}\cos k_1)
%   \det \jMorb = \prod_{m_1=0}^{L-1}\det(G-I_Ta\cos k_1)
%\label{detJ_G}
\,.
\end{equation}
We may split the {\stabexp} as
 \bea
  \label{SSInt_AI}  
    {\Lyap} &=&  {\Lyap}_T + \lim_{T\rightarrow \infty} \int_{-\pi}^\pi  \frac{dk_1}{2\pi}\sum_{t=0}^{T-1}\log |1-g_t^{-1}a\cos k_1| ,
   \continue
   {\Lyap}_T &=& \lim_{T\rightarrow\infty}\frac{1}{T}\log \left|\det G\right|
\,,
\nnu
\eea
where $g_t$ are the eigenvalues of $G$. %We can diagonalize $G$ for arbitrary temporal periodicity. 
In the anti-integrable limit $|g^{-1}a|\ll1$, 
%In this limit, $D_t$ are the eigenvalues of $G$, $g$. In the anti-integrable limit ($|g^{-1}a|<1$), 
 the second term in \eqref{SSInt_AI} integrates out to zero, as one can expand the logarithm as a power series and show that every term vanishes. 
 Evaluating the determinant of the remaining ${\Lyap}_T$ as in~\refeq{Gsplit}, and proceeding as before,
 we arrive at the simple formula for ${\Lyap}$ for arbitrary temporal period $\tau$
\begin{equation}
{\Lyap} = \frac{1}{\tau} \sum_{t=0}^{\tau-1}\log |(1-a) +V''(\ssp_t)|
\,,
\end{equation}
which restricts the result~\eqref{synchint} to the anti-integrable limit of a weakly coupled lattice 
with hyperbolic dynamics on each site.  

%%%%%%%%%%%%%%%%%%%%%%%%%%%%%%%%%%%%%%%%%%%%%
\subsection{Temporally \lst\ $\BravCell{1}{2}{0}$}
\label{s:1x2_0}
 
\PC{2026-12-08}{
	insert: \\ the {\ELe} \eqref{rectDifflatt} with quadratic nonlinear term \eqref{UlamMap} reduce to
}
	
	\PC{2026-12-11}{
	% CL18 \subsection{One{\dmn} $\phi^3$ field theory period-2 {\lst}}
	% \label{s:1dNonlin}
	has one period-2  {\primeOrb} $\{\Xx_{01},\Xx_{10}\}$, 
	with the 2-lattice site
	{\lst}, {\mosaic}
\beq
\Xx_{01}
=
\left[\begin{array}{c}
	{\ssp_{0}} \cr
	{\ssp_{1}}
\end{array}\right]
=
\left[\begin{array}{c}
	\overline{\ssp} - \sqrt{\frac{1}{4}-\overline{\ssp}^2} \cr
	\overline{\ssp} + \sqrt{\frac{1}{4}-\overline{\ssp}^2}
\end{array}\right]
,\quad
\Mm     =
\begin{array}{|c|c|}
	\hline
	0 & 1 \cr
	\hline
\end{array}
\,,
\ee{henLstLR} % in LC18 renamed {phi3per2lst}, but then dropped
where
$\overline{\ssp}=
(\ssp_{0}+\ssp_{1})/2=2/\mu^2$
is the {Birkhoff average} \refeq{BirkhoffSum} of the field
$\ssp_\zeit$.
In the anti-integrable limit \refeq{antiIntSptTemplatt} the lattice site 
field values tend to parabola 
\(
{1}/{4}-\ssp_{z}^2=0
\)
\steady\ values 
\(
\left[{\ssp_{0}},{\ssp_{1}}\right]
\,\to\,
\left[-1/2,1/2\right].
\)
}
	\PC{2026-12-19}{
My understanding is that $\BravCell{2}{\period{}}{0}$ {\lsts} 
were first studied in 
\rf{DetLip05}, so should it be cited here? If so, should we mention
that it goes further than this paper, all the way to the temporal,  {\dzeta}?
	}

\refeqs{synchint}{SynchStAllpLam}) rest on the assumption  $|\prod_t D_t|> 1$
for all space frequencies $k_1$. 
%The above result relies on the assumption that all eigenvalues of the {\jacobianOp} are unstable,
%independently of the coupling constant $a$. 
That is in general only the case when we are close enough
to the anti-integrable limit $a\rightarrow0$, \ie, for weak enough coupling.
It will be shown in what follows that
determinant and eigenvalues of  ${\jMorb}$ for steady- and periodic states 
may undergo stability changes and bifurcations for $a$  as small as  $O(10^{-2})$.  

We begin by reviewing the stability analysis\rf{Dettmann02,Lippolis25}  
of  $\BravCell{1}{2}{0}$, the simplest spatially synchronized state of temporal period 2.
A less intuitive behavior was found in~\refref{Lippolis25} for the synchronized state of time period 2, whose {\stabexp} 
exponent decreases with the coupling constant until it vanishes 
(\reffig{lamp2p1T2}, bottom curve) at $a\simeq0.1835$, 
only to unexpectedly reemerge at a larger value of 
$a\simeq0.2404$, until the orbit itself disappears (it becomes complex valued). 
It can also be seen in~\reffig{lamp2p1T2} that the stability change of 
$\Lambda_{k_1,k_2}(a)$ for the  synchronized  steady state $\ssp_{n\zeit}=-1/2$ 
occurs at the exact same value $a=1/3$ for which 
the period-2 synchronized state disappears into the complex plane. 
That suggests a bifurcation similar in spirit to a period-doubling one, 
but peculiar of
spatiotemporal lattices and orbit stability, where the two synchronized states interact. 
It is then legitimate to wonder whether such spatiotemporal bifurcations 
are the 
exception or rather the norm in the present model in particular, 
as in coupled map lattices in general. 
We begin to give an answer to this question by studying the domain
of existence and the stability of the next generation of synchronized states, 
of temporal period 3.

%%%%%%%%%%%%%%%%%%%%%%%%%%%%%%%%%%%%%%%%%%%%%
\subsection{Temporally \lst\ $\BravCell{1}{3}{0}$}
% {Temporal period-3 synchronized states}
\label{s:1x3_0}

\begin{figure} %[tbh!]
 \centerline{
 \scalebox{.55}{\includegraphics{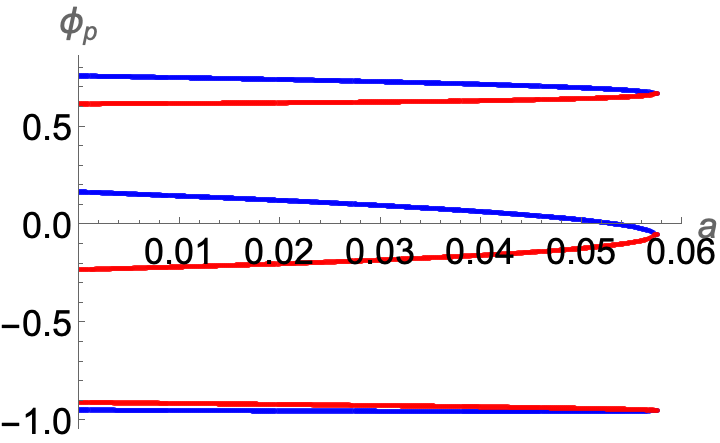}}}
 \caption{\label{p3synchbf}
 The bifurcation diagram of $\BravCell{1}{3}{0}$ 
 synchronized time-period-3 orbits $\Xx_{001}$ (blue), and  $\Xx_{011}$ (red).
 			}
 \end{figure}

%As with the time period-2 state $\BravCell{1}{2}{0}$, 
Next we consider a  spatially synchronized state of time period 3 \BravCell{1}{3}{0} \reffig{f:tilings}\,(a). 
The field is the solution to the system of 3 algebraic equations%
\footnote{Here we tag the periodic points according to the Ulam map symbolic dynamics\rf{ChaosBook}.}
\eqref{rectDifflatt},
\bea 
\nnu
 \ssp_{010} &=& 
    (1-a)T_2(\ssp_{001}) 
    + \frac{a}{2}(\ssp_{001} + \ssp_{001}) \continue
  \ssp_{100} &=& 
    (1-a)T_2(\ssp_{010}) 
    + \frac{a}{2}(\ssp_{010} + \ssp_{010})    
    	\label{ChebCMLp3SS} \\
   \ssp_{001} &=& 
    (1-a)T_2(\ssp_{100}) 
    + \frac{a}{2}(\ssp_{100} + \ssp_{100})   
\,. 
\nnu
\eea
For Ulam map there are two temporal period-3 synchronized {\primeOrb}s, 
$\Xx_{001} = \{\ssp_{001}, \ssp_{010}, \ssp_{100}\}$, and 
$\Xx_{011} = \{\ssp_{011}, \ssp_{101}, \ssp_{110}\}$, which we compute numerically,
see bifurcation diagram of \reffig{p3synchbf}.  
%
%%%%%%%%%%%%%%%%%%%%%%%%%%%%%%%%%%%%%%%%%%%%
%%%%%%%%%%%%%%%%%%%%%%%%%%%%%%%%%%%%%%%%%%%%

		\PC{whenever}{Dropped Domenico's text, as it was a repeat:
			\\
The {\jacobianOp} is obtained by taking the variational derivative of~\refeq{rectDifflatt}: 
 \begin{align}
\nnu
{\jMorb}_{n'\zeit';n\zeit} &= 
  (\delta_{\zeit',\zeit+1} - \delta_{\zeit',\zeit})\delta_{n',n}   - V''(\ssp_{n\zeit})\delta_{n',n}\delta_{\zeit',\zeit} \\
  &- \frac{a}{2}(\delta_{n',n-1} -2\delta_{n',n} + \delta_{n',n+1})\delta_{\zeit',\zeit} 
\,,
\nnu %label{2dOrbJac}
\end{align}
		}
We work in reciprocal space, with the reciprocal lattice  {\jacobianOp}  \eqref{jacOrbD-KRecipr} 
the Fourier transform of $\jMorb$ \eqref{jacobOp}. 
The potential term splits into three parts. Let $\bar{t}= t\, \mathrm{mod}\, 3$, $m=(m_1,m_2)$, 
$k_j = \frac{2\pi m_j}{L}$,
and  write
 \bea
\nnu
 \tilde{\jMorb}_{m,m'}  &=& \left[e^{-ik_2'}-1 -a(\cos k_1' -1)\right]\delta_{m',m}  + \\ \nnu
 &-&\frac{1}{3}\left[ \sum_{\bar{t}=0} e^{i(k_2-k_2')t}V''_{001} + \sum_{\bar{t}=1} e^{i(k_2-k_2')t}V''_{010}\right. + \\ 
 &+& \left.\sum_{\bar{t}=2} e^{i(k_2-k_2')t}V''_{100}\right]\delta_{m_1',m_1}
 \,, 
 \label{p3Jmn}
 \eea
and likewise for the other synchronized state.

\begin{figure} %[tbh!]
 \centerline{ 
(a)\scalebox{.32}{\includegraphics{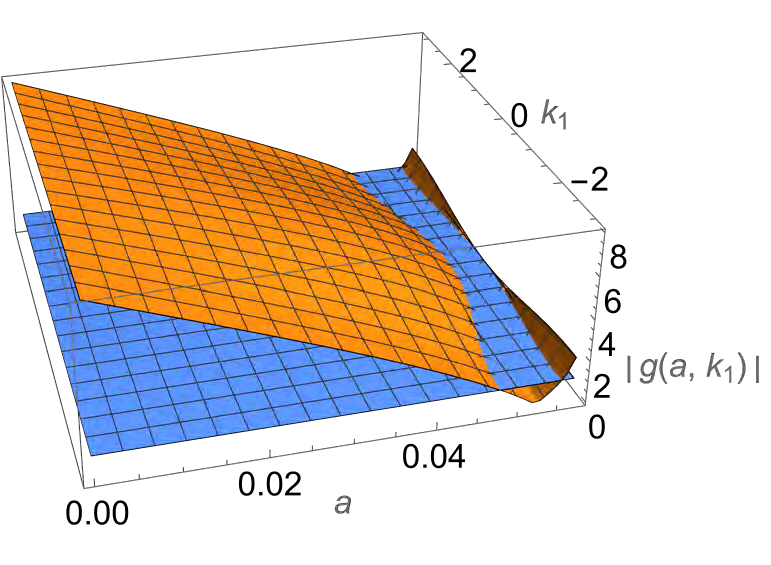}} 
(b)\scalebox{.32}{\includegraphics{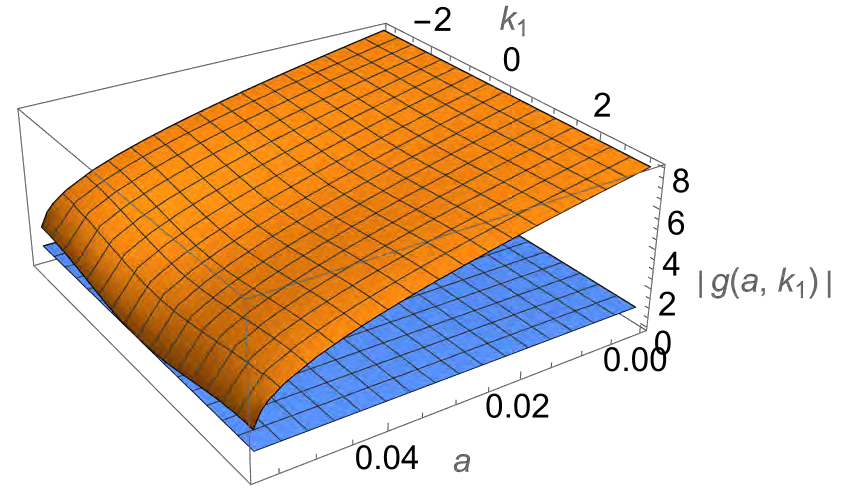}}}
\caption{\label{p3gk2}
	The range of $a$ and $k_1$ that make the integral~\eqref{dIg} vanish is determined by the intersection of the function $|g(a,k_1)|$ (in orange, $T_2$ model) with the plane $z=1$ (in blue). When $|g(a,k_1)|$ lies above the plane, the integral is finite, otherwise it vanishes. (a)  orbit $\Xx_{001}$ , (b)  orbit $\Xx_{011}$ .
			}
\end{figure}

In this case, $m_1=0,1,...,\speriod{}-1$, while $m_2=0,1,2$. 
Then, the split Fourier transforms in \refeq{p3Jmn} only count one term each, of phase 
\beq
k_2 - k_2' = \left\{
\begin{array}{cc}
0 & m_2-m_2'=0 \\
\pm\frac{2}{3}\pi & m_2-m_2'=\pm 1 \\
\pm\frac{4}{3}\pi & m_2-m_2' =\pm 2 
\end{array}
\right. 
\,.
\eeq
That produces diagonal entries
\[
\tilde{\jMorb}_{m,m}  = e^{-ik_2}-1 -a(\cos k_1 -1)  -\frac{1}{3}\left[ V''_{001} + V''_{010} + V''_{100}\right]
 \,, 
\]
and the only non-vanishing off-diagonal entries 
\bea
\tilde{\jMorb}_{m_1\,m_2,m_1\,(m_2\pm1)}  &=&  -\frac{1}{3}\left[ V''_{001} + e^{\mp2i\pi/3}V''_{010} + e^{\pm2i\pi/3}V''_{100}\right] 
\continue
\tilde{\jMorb}_{m_1\,m_2,m_1\,(m_2\pm2)}  &=&  -\frac{1}{3}\left[ V''_{001} + e^{\pm2i\pi/3}V''_{010} + e^{\mp2i\pi/3}V''_{100}\right]
\,.
\nnu
\eea
Because of the periodicity of the state, and the structure of the Jacobian matrix elements above, the stability analysis boils down to computing eigenvalues 
or determinant of the [$3\times3$] submatrix (the indices of the entries are the values of $m_2, m_2'$)
\beq
\tilde{\jMorb}_{m_1,m_1} = \left(
\begin{array}{ccc}
 \tilde{\jMorb}_{0,0}  & \tilde{\jMorb}_{0,1}  & \tilde{\jMorb}_{0,1}^*  \\
  \tilde{\jMorb}_{0,1}^* & \tilde{\jMorb}_{1,1}  & \tilde{\jMorb}_{0,1}  \\
 \tilde{\jMorb}_{0,1}  & \tilde{\jMorb}_{0,1}^*  & \tilde{\jMorb}_{2,2} 
\end{array} \right)
.
\eeq
Let us then compute the determinant 
	 \PCedit{
\bea
&& \det \tilde{\jMorb}_{m_1,m_1} =   e^{-3ik_2} +  \tilde{\jMorb}_{0,1}^3 +  
\left(\tilde{\jMorb}_{0,1}^*\right)^3 
   \label{detJp3}\\
&& +3\left|\tilde{\jMorb}_{0,1}\right|^2\left(1+a(\cos k_1-1)+
    \frac{1}{3}\left[ V''_{001} + V''_{010} + V''_{100}\right]\right) 
 \continue
&& -   \left(1+a(\cos k_1-1)+ \frac{1}{3}\left[ V''_{001} + V''_{010} + V''_{100}\right]\right)^3  
\,,
\nnu
\eea 
	}
where the diagonal entries of the Jacobian are spelled out so as to write the dependence on $k_1$, $k_2$, 
explicitly, while the off-diagonal elements $\tilde{\jMorb}_{0,1}$ and
their complex conjugates do not depend on the spatiotemporal frequencies.  Rewrite the previous as 
\[
\det \tilde{\jMorb}_{m_1,m_1} = g(a,k_1) + e^{-3ik_2}
\,,
\]
and the {\stabexp} is 
\[
\Lyap = \frac{1}{4\pi^2} \int_{-\pi}^{\pi} dk_1 \int_{-\pi/3}^{\pi/3} dk_2 \ln \left|g(a,k_1) + e^{-3ik_2}\right| 
\,.
\]
First evaluate
\[
\frac{dI(g)}{dg} =  \frac{1}{2\pi}  \int_{-\pi/3}^{\pi/3} dk_2  \frac{1}{g(a,k_1) + e^{-3ik_2}} 
\,,
\]
by setting $z=e^{-3ik_2}$,
\beq
  \frac{dI(g)}{dg} = \frac{1}{2\pi} \oint_ {\Gamma}  \frac{dz}{iz} \frac{1}{z + g(a,k_1)}
  \,, \;\;
\raisebox{-4.0ex}[0pt][0pt]{
 	\includegraphics[width=0.195\linewidth]{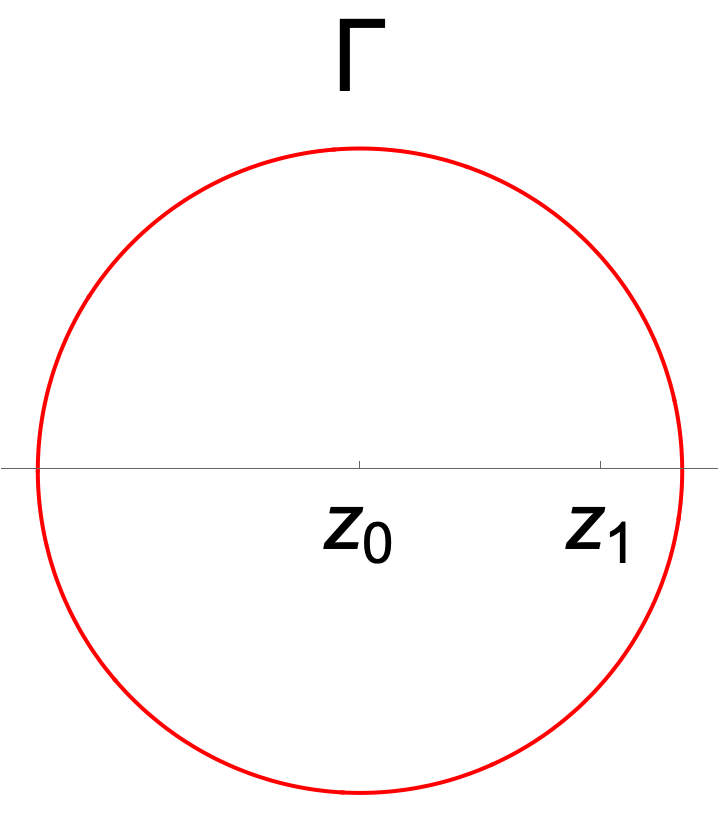}
}
\ee{dIg}
The integrand has two poles, $z_0=0$ and $z_1=-g(k_1)$. If $|g(k_1)|<1$, there are two equal and opposite contributions from the residues of both $z_0$ and $z_1$ to the 
above integral, that cancel each other, so that the {\stabexp} vanishes. If, otherwise,  $|g(k_1)|>1$, only $z_0$ contributes to the contour integral, which then equals
\beq
 \frac{dI(g)}{dg} = \frac{1}{3g(a,k_1)}  
\,.
\eeq
The condition $|g(a,k_1)|<1$ is portrayed in \reffig{p3gk2} for both time-period-3 synchronized states.

%%%%%%%%%%%%%%%%%%%%%%%%%%%%%%%%%%%%%%%%%%%%
%%%%%%%%%%%%%%%%%%%%%%%%%%%%%%%%%%%%%%%%%%%%

While $|g(a,k_1)|>1$ always for the orbit $\Xx_{011}$, \ie, not always the case for the other synchronized state, $\Xx_{001}$,
which apparently features stability changes at different intervals of the coupling constant $a$.  
%
%%%%%%%%%%%%%%%%%%%%%%%%%%%%%%%%%%%%%%%%%%%%
\begin{figure} %[tbh!]
 \centerline{ 
(a)\scalebox{.5}{\includegraphics{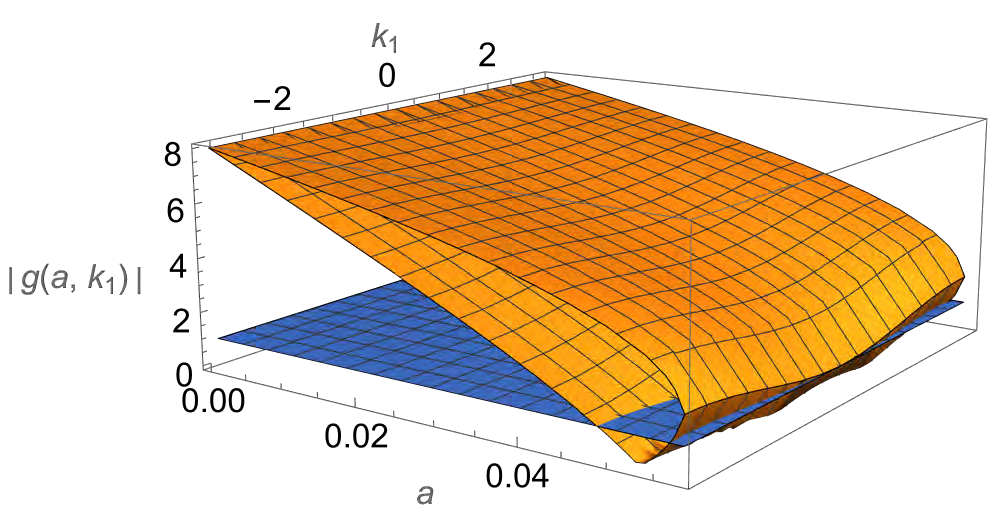}}}
\centerline{                           
(b)\scalebox{.5}{\includegraphics{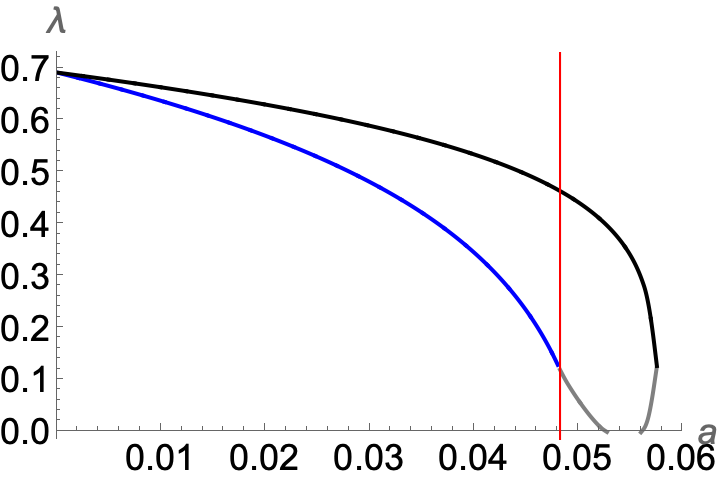}}}
\caption{\label{p3stab}
	(a) The function $|g(a,k_1)|$ portrayed in \reffig{p3gk2}, here plotted together for both time period-3 synchronized states. (b) The {\stabexp} ${\Lyap}$ for both 
synchronized states of period 3, \ie, $\Xx_{011}$ (black line), and $\Xx_{001}$ (blue and gray lines), as
a function of the coupling constant $a$. 
Some eigenvalues  of the Jacobian of the latter orbit feature a stability change in  for $a\gtrsim 0.048$ (red vertical line). The integrals~\eqref{p3lam}, \eqref{p3lamk2}, and \eqref{p3lamk2pi} are evaluated numerically with sampling resolution given by the step 
$\Delta a=5\cdot10^{-4}$ for the coupling constant $a$.
		}
\end{figure}
%%%%%%%%%%%%%%%%%%%%%%%%%%%%%%%%%%%%%%%%%%%%
%
In the ranges of $a$ where $|g(a,k_1)|>1$, the {\stabexp} is given by~\footnote{The integration of $\frac{dI}{dg}$  bears an additive constant C=0, when evaluated so that ${\Lyap}(a~=~0)~=~\frac{1}{3}\ln T'_2(\ssp_{001})T'_2(\ssp_{010})T'_2(\ssp_{100})$.}
\beq 
{\Lyap} = \frac{1}{2\pi}\int_{-\pi}^\pi dk_1 \frac{1}{3}\ln |g(a,k_1)| 
\,,
\label{p3lam}
\eeq
where we recall that $g(a,k_1)$ is given by the expression~\eqref{detJp3} minus $e^{-3ik_2}$. That happens in the full interval of existence of the synchronized state 
$\Xx_{011}$, \ie, $a\in[0,0.0575]$ (approximately), while  only in the smaller interval  $a\in[0,0.048]$ for the orbit  $\Xx_{001}$.
For greater values of the coupling constant, one has the following picture for the state $\Xx_{001}$ (all endpoints of the intervals but the last have been rounded off):
\begin{enumerate}
\item $a\in[0.048,0.053]$: the limits of integration of~\eqref{p3lam} reduce so as 
\beq 
{\Lyap} = \frac{1}{2\pi}\int_{-k^*_1}^{k_1^*} dk_1 \frac{1}{3}\ln |g(a,k_1)| 
\,,
\label{p3lamk2}
\eeq
where the function $|g(a,k_1)|>1$ for $k_1\in[-k_1^*,k_1^*]$ [as in \reffig{p3gk2}\,(a)].
\item  $|g(a,k_1)|<1$ for all $k_1$ within the interval $a\in[0.053,0.056]$, and so ${\Lyap}=0$.
\item For  $a\in[0.056,0.0575]$, the function $|g(a,k_1)|>1$ for $k_1\in[-\pi,-k_1^*]\bigcup[k_1^*,\pi]$,
as shown in \reffig{p3gk2}\,(a), and  
\beq 
{\Lyap} = \frac{1}{2\pi}2\int_{k^*_1}^{\pi} dk_1 \frac{1}{3}\ln |g(a,k_1)| 
\,.
\label{p3lamk2pi}
\eeq
\end{enumerate}
The overall dependence of the {\stabexp} is plotted in \reffig{p3stab}\,(b) for 
both $\Xx_{001}$  and $\Xx_{011}$: 
the joint profile of the ${\Lyap}$'s coming from each period-3 synchronized state
echoes with that of the `discriminant' $|g(a,k_1)|$ in \reffig{p3stab}\,(a), and the two curves eventually meet at the bifurcation point $a\simeq0.06$, where the two states `annihilate'.

The main observation here is that both stability changes and orbit collapse/disappearance take place at weak couplings, close to the anti-integrable limit $a~\rightarrow~0$, 
where in principle they would not be expected in {\po}s of such short temporal periods. 

Another consideration is in order, regarding the computation of the {\stabexp} of the 
\PCedit{{\spt} {\steady}}. Let 
\[
\beta(a,k_1) =  1+a(\cos k_1-1)+ \frac{1}{3}\left[ V''_{001} + V''_{010} + V''_{100}\right]
\,,
\]
as encountered in the {\Hilldet} \refeq{detJp3}. 
With that definition, the function $g(a, k_1)$ appearing in the 
computation of ${\Lyap}$ can be factorized as
\bea
&&g(a,k_1) = \left(\beta(a,k_1)-  2\mathrm{Re}\tilde{\jMorb}_{0,1}\right)\times 
		\continue  %\label{gfact}\\
&&\left(\beta^2(a,k_1) + 2\beta(a,k_1)\mathrm{Re}\tilde{\jMorb}_{0,1} 
+   2\mathrm{Re}\tilde{\jMorb}_{0,1}^2 - \left|\tilde{\jMorb}_{0,1}\right|^2\right)
\,.
\nonumber
\eea
The first factor is
\[
 \beta(a,k_1)-  2\mathrm{Re}\tilde{\jMorb}_{0,1} =
 1+ a(\cos k_1-1) + V_{001}''
 \,.
\]
Some algebra leads to the second factor of forms
\bea
&& \beta^2(a,k_1) + 2\beta(a,k_1)\mathrm{Re}\tilde{\jMorb}_{0,1} 
+   2\mathrm{Re}\tilde{\jMorb}_{0,1}^2 - \left|\tilde{\jMorb}_{0,1}\right|^2
			= 
			\continue
&& \left(1+ a(\cos k_1-1) + V_{010}''\right)\left(1+ a(\cos k_1-1) + V_{100}''\right)
\,.
\nonumber
\eea  
The result is that, as in \refeq{p3lam}, the {\stabexp} is 
\bea
{\Lyap} &=& \frac{1}{2\pi}\int_{-\pi}^\pi dk_1 \frac{1}{3}\ln |g(a,k_1)|  
	\continue
&=& \frac{1}{3}\sum_{t=0}^{\tau-1}\int_{-\pi}^\pi\frac{dk_1}{2\pi}\ln  \left|1+ a(\cos k_1-1) + V_{t}''\right| 
\,,
\nonumber
\eea
in agreement with \refeq{synchint}. 
Depending on the lattice coupling $a$,  the limits of integration can change from $[-\pi,\pi]$ to smaller intervals
involving $k_1^*$ as in the analysis shown earlier in this section, so as to ensure $|g(a,k_1)|>1$. 
the previous integrals are analytically solvable as \refeq{SynchStAllpLam}, yielding
\beq
{\Lyap} =  \frac{1}{3}\sum_{t=0}^{\tau-1}\ln\frac{(1-a)|f'(\ssp_t)| + \sqrt{(1-a)^2f'^2(\ssp_t) - a^2}}{2}
\,,
\eeq  
provided that $a<\frac{|f'(\ssp_t)|}{1+|f'(\ssp_t)|}$. 
The closed-form solution for the  {\stabexp} is thus only available
for sufficiently weak lattice couplings. 

%%%%%%%%%%%%%%%%%%%%%%%%%%%%%%%%%%%%%%%%%%%%%
\section{Spatially periodic $\BravCell{\speriod{}}{1}{0}$}
\label{s:Lx1_0}

	\PC{2026-12-08}{
	The asymmetry between  1{\dmn} temporal and spatial lattices is due to 
	the Hermite upper-triangular convention \eqref{pcell}.
	}
	
\PC{2026-12-08}{
	insert: \\ the {\ELe} \eqref{rectDifflatt} with quadratic nonlinear term \eqref{UlamMap} reduce to
}
\PC{2026-12-24}{
	Consider temporally steady, spatial period $\speriod{}$ {\lsts} 
	$\BravCell{\speriod{}}{1}{0}$.
	The temporal lattice derivative vanishes,
	and the {\ELe}  \eqref{rectDifflatt} for a spatial \speriod{}-lattice sites {\pcell}, 
	the same for all time $\zeit$, are the set of \speriod{} cyclic permutations of
	\beq
	\ssp_{n\zeit}  -  (1-\diffClatt){f(\ssp)}_{n\zeit}  
	- \frac{\diffClatt}{2} \left(\ssp_{n+1,\zeit} + \ssp_{n-1,\zeit}\right) = 0
	\,,
	\ee{e:Lx1_0}
}

The bifurcation found in~\reffig{lamp2p1T2} demonstrates an interaction between the shortest periodic states. Because the $T_2$ theory features a second synchronized steady
state, $\ssp_{n\zeit}=1$ for all $n,\zeit$, whose {\stabexp} ${\Lyap}$ behaves qualitatively in the same way\rf{Lippolis25} as that of $\ssp_{n\zeit}=-1/2$, we might expect the former state to also interact and possibly bifurcate with a short {\po}. Having already studied recurrent patterns that are uniform in space with short periods in time, we now turn our attention
to steady states (\ie, uniform in time, period 1) that are not synchronized, but periodic in the spatial coordinate with short periods, and look for a bifurcation with the {\spt}ly steady state $\ssp_{n\zeit}=1$.

%%%%%%%%%%%%%%%%%%%%%%%%%%%%%%%%%%%%%%%%%%%%%
\subsection{Spatial period 2 \lst\ $\BravCell{2}{1}{0}$}
\label{s:2x1_0}

\PC{2026-12-08}{
	insert: \\ the {\ELe} \eqref{rectDifflatt} with quadratic nonlinear term \eqref{UlamMap} reduce to
}

\PC{2026-02-10}{
% from CL18 \subsection{One{\dmn} $\phi^3$ field theory period-2 {\lst}} \label{s:1dNonlin}

Consider the $\phi^3$ theory \refeq{sptHenlatt}.
In one {\spt} dimension, this field theory is a temporal lattice
reformulation of the forward-in-time {\Henon} map, where large numbers of
periodic solutions can be easily computed.\rf{orbithunter}

binary alphabet
	\(
	\A  = \{0,1\}
	\,,
	\)
	\refeq{alphabet}, has one period-2  {\primeOrb} $\{\Xx_{01},\Xx_{10}\}$, 
	with the 2-lattice site
	{\lst}, \mosaic
\beq
\Xx_{01}
=
\left[\begin{array}{c}
	{\ssp_{0}} \cr
	{\ssp_{1}}
\end{array}\right]
=
\left[\begin{array}{c}
	\overline{\ssp} - \sqrt{\frac{1}{4}-\overline{\ssp}^2} \cr
	\overline{\ssp} + \sqrt{\frac{1}{4}-\overline{\ssp}^2}
\end{array}\right]
,\quad
\Mm     =
\begin{array}{|c|c|}
	\hline
	0 & 1 \cr
	\hline
\end{array}
\,,
\ee{henLstLR} % in LC18 renamed {phi3per2lst}, but then dropped
where
$\overline{\ssp}=
(\ssp_{0}+\ssp_{1})/2=2/\mu^2$
is the {Birkhoff average} %\refeq{BirkhoffSum}
 of the field $\ssp_\zeit$.
In the anti-integrable limit %\refeq{antiIntSptTemplatt} 
the lattice site  field values tend to parabola 
\(
{1}/{4}-\ssp_{z}^2=0
\)
\steady\ values 
\(
\left[{\ssp_{0}},{\ssp_{1}}\right]
\,\to\,
\left[-1/2,1/2\right].
\)

The Bloch theorem %\refeq{BlochThe} 
yields two eigenstate bands,
\beq
\ExpaEig_{\pm}(\wavenum)
= -2 \pm \sqrt{\mu^4 - 12 - p(2k)^2}
\,,
\ee{HenSpectPer2}
plotted  in
\reffig{f:recipCatCn}\,(b), in the $k\in(-\pi/2,\pi/2]$
{Brillouin} zone for $\mu^2 = 3.5$.
		}
	\PC{2026-12-27}{Make this period 2, the remove repeats in period 3:
			\\
	The temporally steady, spa1tial period $\speriod{}=2$ {\lsts} 
	$\BravCell{2}{1}{0}$
	is obtained as were the spatially {steady}, temporal period-2 synchronized
	{\lsts} $\BravCell{1}{2}{0}$ of \refsect{s:1x2_0}.
	In this case, the temporal lattice derivative vanishes,
	and the {\ELe}  \eqref{rectDifflatt} for a spatial 2-lattice sites {\pcell}, 
	the same for all time $\zeit$, are
	\bea
	\ssp_{0\zeit} - (1-a)f( \ssp_{0\zeit}) 
	- {a} \ssp_{1\zeit} &=& 0
	\continue
	\ssp_{1\zeit} - (1-a)f(\ssp_{1\zeit}) 
	- {a} \ssp_{2\zeit} &=& 0
	\label{e:2x1_0}\\
	\eea
	in the \HREF{https://youtu.be/HrxX9TBj2zY} {brick wall} 
	lattice site labeling of \reffig{f:2x1rpo}.
	
	With $f$ in {\ELe} \eqref{rectDifflatt} taken
	to be the Ulam map \eqref{UlamMap}, with a quadratic nonlinear term,
	in the $a=0$, no spatial coupling limit, lattice site
	fields can take two values 
	\refeq{steady1}, corresponding to
	the two roots of a parabola. 
	
	We now switch from the lattice site
	labeling of \reffig{f:2x1rpo}, to omitting the irrelevant time  $\zeit$,
	and replacing the spatial lattice site position $n$ by a 2-letter alphabet  \eqref{binAlphabet}
	{\mosaic} label.
	For $a$ sufficiently small, there are 
	two spacetime {\steady} solutions, repeats of
	$\BravCell{1}{1}{0}$, with {\mosaic}s $\Mm={000}$ and $\Mm={111}$,
	and there are two {\primeOrbs}
	$\Xx_{001}=\{\ssp_{100},\ssp_{010},\ssp_{001}\}$ and  
	$\Xx_{011}=\{\ssp_{011},\ssp_{101},\ssp_{110}\}$ 
	with  {\mosaic}s   $\Mm={001}$ and $\Mm={011}$. 
	
	Both have a discrete reflection symmetry,
	such that $\ssp_{010}=\ssp_{100}$ for $\Xx_{001}$, and 
	$\ssp_{101}=\ssp_{110}$  for $\Xx_{011}$, so there are  
	only 2 lattice site fields to determine, 
	with solutions of {\ELe} reduced to quadratic equations:
}
The simplest spatially periodic time steady state is build by coupling the `0' and the `1' fixed points of the uncoupled map. 
 This is obtained as the solution to the 2-site {\ELe}
  \bea 
\nnu
 \ssp_{0} &=& 
    (1-a)f(\ssp_{0}) 
    + a\ssp_{1} \\
  \ssp_{1} &=& 
    (1-a)f(\ssp_{1}) 
    + a\ssp_{0}     
\,,
\label{ChebCMLp2}
\eea
 namely
  \beq 
 \ssp_{0/1} = 
   \frac{1-a^2\mp\sqrt{(a-1)^2(9-18a+5a^2)}}{4(a-1)} 
\,.
\label{ChebCMLp2sol}
\eeq
	\PC{2026-12-12}{
Write as
\[
 \ssp_{0/1} = 
\frac{-(1+a)\mp\sqrt{9-18a+5a^2}}{4} 
?
\]
	}
 In \reffig{f:tilings}\,(b) {\mosaic} $\BravCell{2}{1}{1}$
 looks like a checkerboard. 
 The spatial period-2 $\BravCell{2}{1}{0}$ {\jacobianOp}  differs in essential ways from the
temporal period-2  $\BravCell{1}{2}{0}$ {\jacobianOp}.
 The reciprocal lattice  {\jacobianOp}  \eqref{jacOrbD-KRecipr} is
  \begin{flalign}
 \nnu
 \tilde{\jMorb}_{m,m'}  &= \left[e^{-ik_2'}-1 -a(\cos k_1' -1)\right]\delta_{m',m}   \continue\nnu
 &-\frac{1}{2}\left[ \sum_{n\,\mathrm{odd}} e^{i(k_1-k_1')n}V^{''}_{0} +  \sum_{n\,\mathrm{even}} e^{i(k_1-k_1')n}V^{''}_{1}\right]\delta_{m_2',m_2}
 \\
 \label{ss01Jmn}
 \end{flalign}
Here the matrix is diagonal in $m_2$, whereas the $m_1$ entries are 
disposed in [$2\times2$] blocs, according to
 \beq
k_1 - k_1' = \left\{
\begin{array}{cl}
0 & m_1-m_1'=0 \\
\pm\pi & m_1-m_1'=\pm 1
\end{array}
\right. 
\,.
\eeq
As a result, the matrix once again has a three-diagonal structure, with entries
 \beq
\tilde{\jMorb}_{m,m}  = e^{-ik_2'}-1 -a(\cos k_1' -1)  -\frac{1}{2}\left[ V^{''}_{0} + V^{''}_{1}\right]
 \,, 
\eeq
as long as the off-diagonal 
\beq
\tilde{\jMorb}_{m_2\,m_1,m_2\,(m_1\pm1)}  =  -\frac{1}{2}\left[ V^{''}_{0} - V^{''}_{1}\right]
\,.
\eeq
The eigenvalue $\Lambda_{k_1,k_2}$ is evaluated via the relation $\tilde{\jMorb}v_{k_1,k_2} = \Lambda_{k_1,k_2}v_{k_1,k_2}$, where $v_{k_1,k_2}$ is a vector of 
$2L$ components (recall I'm taking $L=2$), that we may take in the form $v_{k_1,k_2} = (a_{+},a_{-},a_{+},a_{-},...,a_{+},a_{-})^T$.  Because the only non-zero entries of the 
{\jacobianOp} in reciprocal space are $\tilde{\jMorb}_{m_2\,m_1,m_2\,m_1}$ and  $\tilde{\jMorb}_{m_2\,m_1,m_2\,(m_1\pm1)}$, every row of $\tilde{\jMorb}$ 
has but two non-zero entries, and we end up with two coupled equations, one coming from the $m_2,0$ row, and the other from the $m_2,1$ row, so to speak (we omit the index $m_2$ to simplify the notation, so as to keep track of $m_2,m_2'$ here below)
\bea
 \tilde{\jMorb}_{0,0}\,a_{+} +  \tilde{\jMorb}_{0,1}\,a_{-} = \Lambda_{k_2,k_1}\,a_{+} \\ 
 \tilde{\jMorb}_{1,1}\,a_{-} +  \tilde{\jMorb}_{1,0}\,a_{+} = \Lambda_{k_2,k_1}\,a_{-}
 \,.
\eea
The differences with the temporal period-2  synchronized state 
 $\BravCell{1}{2}{0}$ {\jacobianOp}
emerge as we spell out the resulting eigenvalues
\bea
\nonumber
\Lambda_{k_2,k_1} &=& \frac{\tilde{\jMorb}_{0,0}+ \tilde{\jMorb}_{1,1}\pm\sqrt{(\tilde{\jMorb}_{0,0}- \tilde{\jMorb}_{1,1})^2+4 \tilde{\jMorb}_{0,1} \tilde{\jMorb}_{1,0}}}{2}
\continue
&=& e^{-ik_2} -1 +a - \frac{1}{2}(V^{''}_{0} + V^{''}_{1}) \\ 
&\pm& \frac{1}{2}\sqrt{\Delta V^{''2}+4a^2\cos^2 k_1}
\,,
\label{ss01evals}
\eea
with $\Delta V^{''} = V^{''}_{0} - V^{''}_{1}$.
The {\stabexp} is therefore
\beq
 {\Lyap} = \frac{1}{4\pi^2} \int_{-\pi}^\pi dk_2 \int_{-\pi/2}^{\pi/2} dk_1 (\ln |\Lambda_{k,+}| + \ln |\Lambda_{k,-}|) 
 \,.
 \label{ss01stab}
 \eeq  
The integral in $k_2$ is differentiated with respect to $a$, to obtain, for either 
Bloch band,
 \bea
\nnu
 \frac{dI(a)}{da} = \int_{-\pi}^\pi dk_2 \frac{f'(a,k_1)}{e^{-ik_2} + f(a,k_1)} =  \\ = \left\{ 
 \begin{array}{cc} 
 \frac{2\pi f'(a,k_1)}{f(a,k_1)}\,, & |f(a,k_1)|>1 \\
 0\,, &    |f(a,k_1)|<1
 \end{array} \right.
 \,,
 \label{k1int}
 \eea
where
\beq
f(a,k_1) = -1 +a - \frac{1}{2}(V^{''}_{0} + V^{''}_{1}) \pm \frac{1}{2}\sqrt{{\Delta V^{''2}+4a^2\cos^2 k_1}}
\,.
\eeq
%
%%%%%%%%%%%%%%%%%%%%%%%%%%%%%%%%%%%%%%%%%%%%
\begin{figure} %[tbh!]
 \centerline{ 
(a)\scalebox{.35}{\includegraphics{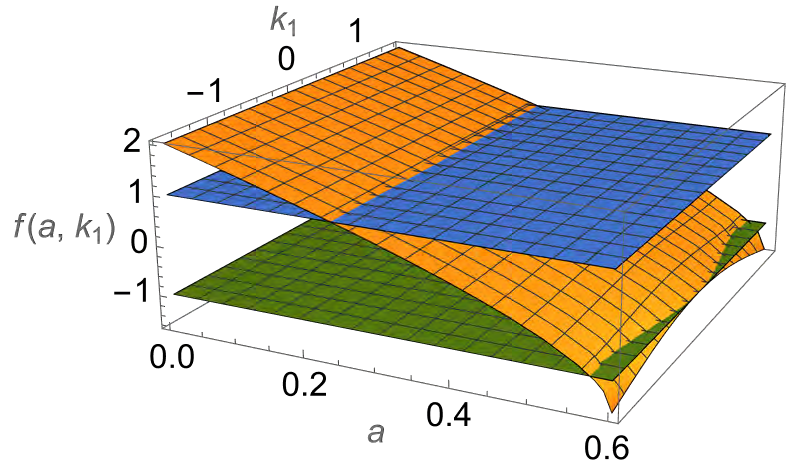}} 
(b)\scalebox{.35}{\includegraphics{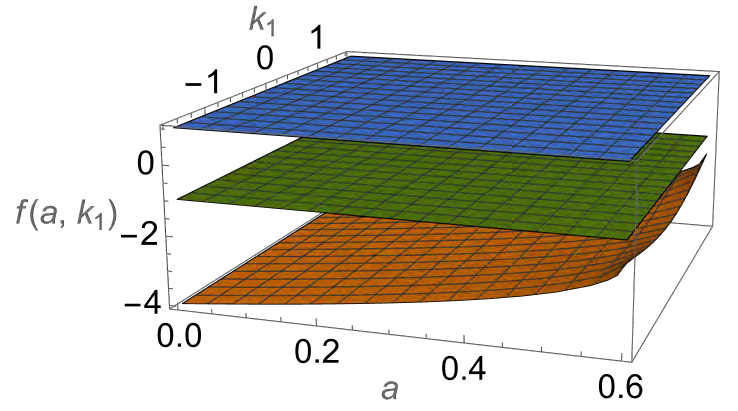}}}
\caption{The range of $a$ and $k_1$ that make the integral~\eqref{k1int} vanish is determined by the intersection of the function $f(a,k_1)$ (in orange, $T_2$ model) with the planes $z=\pm1$ (in blue and green). When $f(a,k_1)$ lies above the plane, the integral is finite, otherwise it vanishes. (a), (b) are the two Bloch bands corresponding to $\Lambda_{k,+}$ 
and $\Lambda_{k,-}$, respectively.}
\label{fakpmT2}
\end{figure}
%%%%%%%%%%%%%%%%%%%%%%%%%%%%%%%%%%%%%%%%%%%%
%
When the integral in $k_2$ is non-zero, the overall stability is given in each Bloch band as
 \bea
\nnu
 {\Lyap}_{\pm}(a) = \frac{1}{2\pi} \int_{-\pi/2}^{\pi/2} dk_1 \ln| -1 +a - (V^{''}_{0} + V^{''}_{1})  \\
 \pm \frac{1}{2}\sqrt{{\Delta V^{''2}+4a^2\cos^2 k_1}}|
 \,.
\label{lampmSteadSt01}
 \eea
Different outcomes of the integral~\eqref{k1int} split the above evaluations into the following intervals of the coupling strength $a$ (all endpoints but the last have been rounded off):
\begin{enumerate}
\item $a\in[0,0.237531]$: The integral~\eqref{k1int} is nonzero for both  $\Lambda_{k,+}$  and $\Lambda_{k,-}$, and therefore ${\Lyap}={\Lyap}_++{\Lyap}_-$ as in
\refeq{lampmSteadSt01}. 
 \item  $a\in[0.237531,0.240408]$: The integral~\eqref{k1int} for $\Lambda_{k,+}$ is nonzero in a restricted range of $k_1$, so that the second integral~\eqref{lampmSteadSt01}
 must be evaluated with $k_1\in[-k_1^*(a),k_1^*(a)]$, with $k_1^*(a)$ the solution to the equation $f(a,k_1)=1$ (intersection of manifold $f(a,k_1)$ and the $z=1$ plane,
 \reffig{fakpmT2}\,(a)). The integral~\eqref{k1int} for $\Lambda_{k,-}$ is always nonzero, instead (\reffig{fakpmT2}\,(b)).   
 \item $a\in[0.240408,0.572949]$: The integral~\eqref{k1int} for $\Lambda_{k,+}$ is zero, since $f(a,k_1)$ lies between the planes $z=\pm1$. The only contribution to the 
 {\stabexp} ${\Lyap}$ comes from  $\Lambda_{k,-}$.
 \item $a\in[0.572949,0.6]$: Once more, the integral~\eqref{k1int} for $\Lambda_{k,+}$ is nonzero in a restricted range of $k_1$, so that the second integral~\eqref{lampmSteadSt01}
 must be evaluate with~$k_1\in[-\pi/2,-k_1^*(a)]\bigcup[k_1^*(a),\pi/2]$, where this time  $k_1^*(a)$ the solution to the equation $f(a,k_1)=-1$ (intersection of manifold $f(a,k_1)$ and $z=-1$ plane, 
 \reffig{fakpmT2}\,(a)). 
 \end{enumerate}
%
%%%%%%%%%%%%%%%%%%%%%%%%%%%%%%%%%%%%%%%%%%%%
  \begin{figure} %[tbh!]
 \centerline{
 \scalebox{.55}{\includegraphics{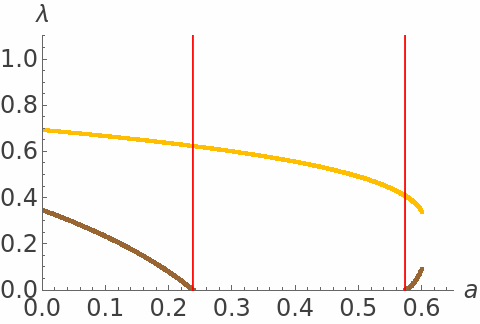}}}
 \caption{The {\stabexp} vs. coupling strength $a$ for the two Bloch bands of the $\Xx_{01}$ {\spt}ly {\steady}. ${\Lyap}_-$ above in yellow, ${\Lyap}_+$ below in brown.
 The red vertical lines mark stability changes of $\Lambda_{k,+}$, or, equivalently, the intersections of $f(a,k_2)$ with the planes $z=\pm1$ (cf. \reffig{fakpmT2}). }
\label{StdSt01lam}
 \end{figure}
 The split evaluation of the {\stabexp} is illustrated by \reffig{StdSt01lam}.
 
 That somehow this state may interact with others is hinted to us by two numbers: the first is $a=0.6$, beyond which value the orbit becomes complex, as one can compute from the solution~\eqref{ChebCMLp2sol}. The spacetime {\steady} $\phi=1$ was found to undergo\rf{Lippolis25} a stability change in the eigenvalues $\Lambda_{k_1}$
 exactly at the same value $a=0.6$. The {\stabexp} diagrams are then plotted together for the two states $\ssp_0, \ssp_1$ and spacetime {\steady} $\phi=1$ in~\reffig{SteadSt01lam}.                                                          
 The second suggestive number $a=240408...$ is the value of the coupling strength at which all the eigenvalues of  the Bloch band $\Lambda_{k,+}$ turn stable (\reffig{SteadSt01lam}). It is also the value of $a$ beyond which the synchronized state of period 2 turns from stable to unstable (\reffig{lamp2p1T2}).
 The two are compared in \reffig{Bloch01p2SS}. 
 
Two spatiotemporal bifurcations have been observed, involving 
the two {\steady}s  $\BravCell{1}{1}{0}$: one ($\Xx_1$) interacting with  
a period-2 time-synchronized state $\BravCell{1}{2}{0}$, and the other ($\Xx_0$) colliding with the steady state $\BravCell{2}{1}{0}$, respectively.
%
%%%%%%%%%%%%%%%%%%%%%%%%%%%%%%%%%%%%%%%%%%%%
   \begin{figure} %[tbh!]
 \centerline{
 \scalebox{.55}{\includegraphics{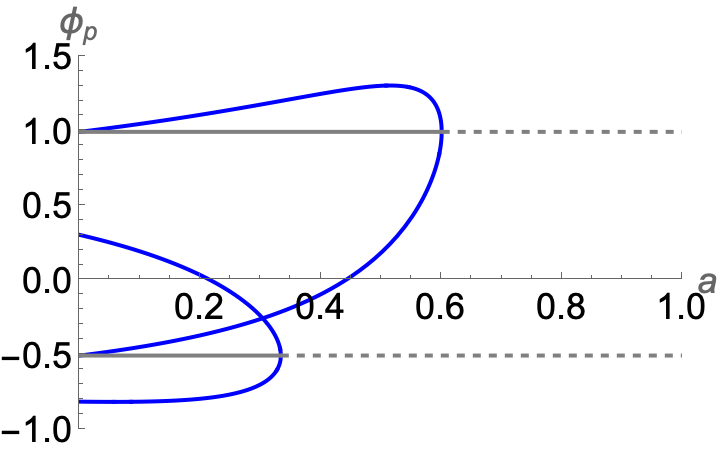}}}
 \caption{The bifurcation diagram of the $\BravCell{1}{1}{0}$ {\steady}s $\Xx_0$ ($\phi=-1/2$) and $\Xx_1$ ($\phi=1$) both in gray, interacting with the steady state $\BravCell{2}{1}{0}$,
 given by \refeq{ChebCMLp2sol} and the time synchronized state $\BravCell{1}{2}{0}$, respectively (blue). After the collision, both $\BravCell{2}{1}{0}$ and $\BravCell{1}{2}{0}$  disappear, whereas $\Xx_0$ and $\Xx_1$ feature 
 stable eigenvalues at certain frequencies, while maintaining a positive {\stabexp}.}
\label{p1p2bfrc}
 \end{figure}
 %%%%%%%%%%%%%%%%%%%%%%%%%%%%%%%%%%%%%%%%%%%%
 %
These are summarized in \reffig{p1p2bfrc}.

%%%%%%%%%%%%%%%%%%%%%%%%%%%%%%%%%%%%%%%%%%%%%
\subsection{Spatial period 3\PCedit{, time steady} $\BravCell{3}{1}{0}$}
\label{s:3x1_0}

\begin{figure} %[tbh!]
 \centerline{
 \scalebox{.55}{\includegraphics{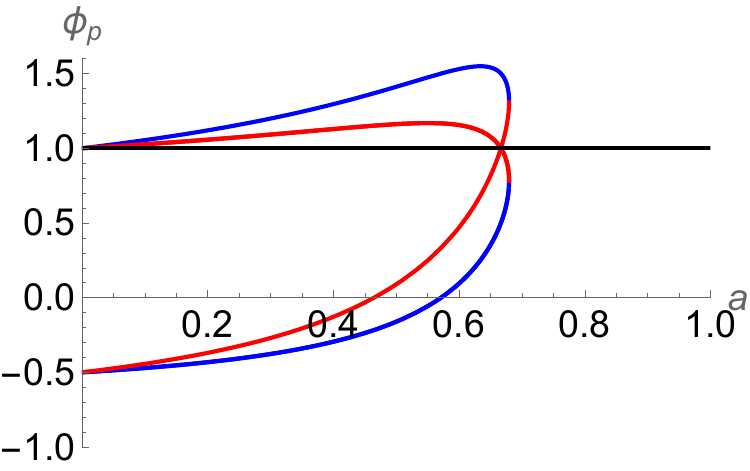}}}
 \caption{
 Spatial $\speriod{}=3$ states 
 $\Xx_{001}(a)$ (blue) and 
 $\Xx_{011}(a)$   (red) vs. coupling $a$.
 }
 \label{SteadStp3}
 \end{figure}

	\PCedit{
The next set of temporally steady, spatial period $\speriod{}=3$ {\lsts} 
$\BravCell{3}{1}{0}$ of \reffig{f:tilings}\,(b) 
is obtained as were the spatially {steady}, temporal period-3 synchronized
 {\lsts} $\BravCell{1}{3}{0}$ of \refsect{s:1x3_0}.
 In this case, the temporal lattice derivative vanishes,
 and the {\ELe}  \eqref{rectDifflatt} for a spatial 3-lattice sites {\pcell}, 
 the same for all time $\zeit$, are
 \bea
 \ssp_{0\zeit} 
 -(1-a)f( \ssp_{0\zeit}) 
 - \frac{a}{2}(\ssp_{2\zeit}+\ssp_{1\zeit}) &=& 0
 \continue
 \ssp_{1\zeit} 
 -(1-a)f(\ssp_{1\zeit}) 
- \frac{a}{2}(\ssp_{0\zeit}+\ssp_{2\zeit})  &=& 0
 \label{ChebCMLp3}\\
 \ssp_{2\zeit}
 -(1-a)f( \ssp_{2\zeit}) 
 - \frac{a}{2}(\ssp_{1\zeit}+\ssp_{0\zeit})  &=& 0
 % \,.
 \nnu
 \eea
 in the \HREF{https://youtu.be/HrxX9TBj2zY} {brick wall} 
 lattice site labeling of \reffig{f:2x1rpo}.
 
With $f$ in {\ELe} \eqref{rectDifflatt} taken
to be the Ulam map \eqref{UlamMap}, with a quadratic nonlinear term,
 in the $a=0$, no spatial coupling limit, lattice site
 fields can take two values 
 \refeq{steady1}, corresponding to
the two roots of a parabola. 

We now switch from the lattice site
labeling of \reffig{f:2x1rpo}, to omitting the irrelevant time  $\zeit$,
and replacing the spatial lattice site position $n$ by a 2-letter alphabet  \eqref{binAlphabet}
{\mosaic} label.
For $a$ sufficiently small, there are 
two spacetime {\steady} solutions, repeats of
 $\BravCell{1}{1}{0}$, with {\mosaic}s $\Mm={000}$ and $\Mm={111}$,
 and there are two {\primeOrbs}
 $\Xx_{001}=\{\ssp_{100},\ssp_{010},\ssp_{001}\}$ and  
$\Xx_{011}=\{\ssp_{011},\ssp_{101},\ssp_{110}\}$ 
with  {\mosaic}s   $\Mm={001}$ and $\Mm={011}$. 

Both have a discrete reflection symmetry,
such that $\ssp_{010}=\ssp_{100}$ for $\Xx_{001}$, and 
 $\ssp_{101}=\ssp_{110}$  for $\Xx_{011}$, so there are  
 only 2 lattice site fields to determine, 
 with solutions of {\ELe} reduced to quadratic equations:
 	}
  \bea
\ssp_{001} &=& \frac{1-a^2+(1-a)\sqrt{9-18a+7a^2}}{4(1-a)^2} 
   			\label{ChebCMLp3sol}\\
 \ssp_{010} &=&  \frac{1-a-\sqrt{9-36a+52a^2-32a^3+7a^4}}{4(1-a)^2}  
 % \ssp_{010,100} 
   		  \continue
\mbox{ and } &&  \qquad\qquad\qquad\qquad 
		  \continue
 \ssp_{011} &=& 
   \frac{1-a^2-\sqrt{9-36a+52a^2-32a^3+7a^4}}{4(1-a)^2}
   		  \continue
% \ssp_{101,110} &=& 
\ssp_{101} &=& \frac{1-a+\sqrt{(1-a)^2(9-18a+7a^2)}}{4(1-a)^2}
   \,,
\nnu
\eea
%\end{widetext}
shown in \reffig{SteadStp3} vs. the coupling constant. 
\PC{2026-12-24}{
Please factor out $(1-a)$'s throughout the paper, as in 	\refeq{ChebCMLp2sol}.
	}

%%%%%%%%%%%%%%%%%%%%%%%%%%%%%%%%%%%%%%%%%%%%
%%%%%%%%%%%%%%%%%%%%%%%%%%%%%%%%%%%%%%%%%%%%

Analogously to the \PCedit{spatially steady,  temporal period $\period{}=3$ {\lst}} $\BravCell{1}{3}{0}$, 
the Fourier transforms of the entries of 
the {\jacobianOp} may be split into three parts (let $\bar{n}= n\, \mathrm{mod}\, 3$)
 \bea
\nnu
 \tilde{\jMorb}_{m,m'}  &=& \left[e^{-ik_2'}-1 -a(\cos k_1' -1)\right]\delta_{m',m}  + \\ \nnu
 &-&\frac{1}{3}\left[ \sum_{\bar{n}=0} e^{i(k_1-k_1')n}V''_{001} + \sum_{\bar{n}=1} e^{i(k_1-k_1')n}V''_{010}\right. + \\
&+& \left.\sum_{\bar{n}=2} e^{i(k_1-k_1')n}V''_{100}\right]\delta_{m_2',m_2}
 \,, 
 \label{SStp3Jmn}
 \eea
and likewise for the other steady state.

\begin{figure} %[tbh!]
 \centerline{
 \scalebox{.65}{\includegraphics{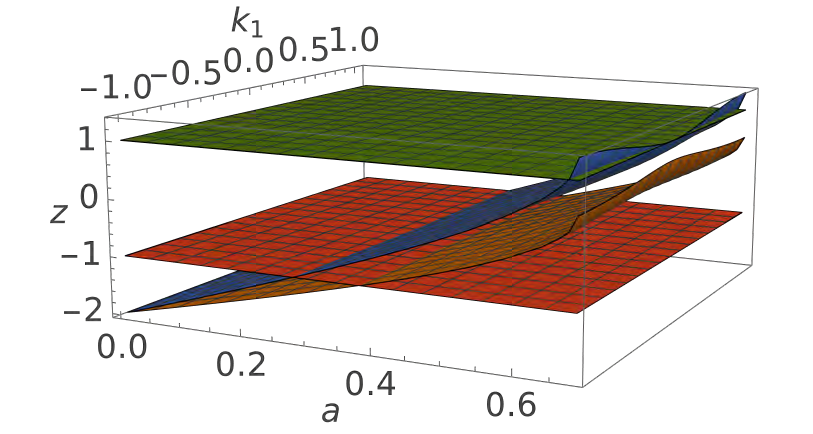}}
 }                                              
 \caption{Poles $z_2(a,k_1)$ (blue manifold) and $z_3(a,k_1)$ (brown manifold)  versus the planes $z=\pm1$. The pole $z_1(a,k_1)$ (not shown) is always above $z=1$, and thus it does not contribute to the {\stabexp}. }
 \label{SSp3poles}
 \end{figure}

Now, considering the simplest {\Bcell{}} 
$\BravCell{3}{\period{}}{0}$, we have  $m_2=0,1,...,\period{}-1$, while $m_1=0,1,2$. Then, the split Fourier transforms in \refeq{SStp3Jmn} only count one term each, of phase 
\beq
k_1 - k_1' = \left\{
\begin{array}{cc}
0 & m_1-m_1'=0 \\
\pm\frac{2}{3}\pi & m_1-m_1'=\pm 1 \\
\pm\frac{4}{3}\pi & m_1-m_1' =\pm 2 
\end{array}
\right. 
\,.
\eeq
The diagonal entries are
\[
\tilde{\jMorb}_{m,m}  = e^{-ik_2}-1 -a(\cos k_1 -1)  -\frac{1}{3}\left[ V''_{001} + V''_{010} + V''_{100}\right]
 \,, 
\]
and the non-vanishing off-diagonal entries are
\bea
\tilde{\jMorb}_{m_1\,m_2,(m_{1\pm1})\,m_2}  &=&  -\frac{1}{3}\left[ V''_{001} -V''_{100}\right] 
			\continue
\tilde{\jMorb}_{m_1\,m_2,(m_{1\pm2})\,m_2}  &=&  -\frac{1}{3}\left[ V''_{001} -V''_{100}\right]
\,.
\nnu
\eea
The above result for the off-diagonal entries looks bizarre, but it is motivated by the $e^{\pm2i\pi/3}$ phases and the redundancy of two of the orbit points.    
Because of the periodicity of the state, and the structure of the Jacobian matrix elements above, the stability analysis consists of evaluating eigenvalues 
or determinant of the [$3\times3$] submatrix (the indices of the entries are the values of $m_1, m_1'$)
\[
\tilde{\jMorb}_{m_2,m_2} = \left(
\begin{array}{ccc}
 \tilde{\jMorb}_{0,0}  & \tilde{\jMorb}_{0,1}  & \tilde{\jMorb}_{0,1}  \\
  \tilde{\jMorb}_{0,1} & \tilde{\jMorb}_{1,1}  & \tilde{\jMorb}_{0,1}  \\
 \tilde{\jMorb}_{0,1}  & \tilde{\jMorb}_{0,1}  & \tilde{\jMorb}_{2,2} 
\end{array} \right)
\,.
\]
The determinant of this matrix is
\bea
\nonumber
\det \tilde{\jMorb}_{m_2,m_2} = 2\tilde{\jMorb}_{0,1}^3  
		\PCedit{-\tilde{\jMorb}_{0,1}^2} \left( \tilde{\jMorb}_{0,0}+\tilde{\jMorb}_{1,1} +\tilde{\jMorb}_{2,2} \right) + \\ \nnu
+ \tilde{\jMorb}_{0,0}\tilde{\jMorb}_{1,1}\tilde{\jMorb}_{2,2}   \,.
\label{detJSSp3}
\eea 
Now, the $\cos k_1$ term in the diagonal entries can be written as $\cos k_1$ for $m_1=0$, $\cos (k_1+2\pi/3)$ for $m_1=1$, and $\cos (k_1-2\pi/3)$  for $m_1=2$.
As a result, the $\cos$ terms cancel out in the sum of the diagonal entries, which spells
\[
 \tilde{\jMorb}_{0,0}+\tilde{\jMorb}_{1,1} +\tilde{\jMorb}_{2,2} = 3e^{-ik_2} -3(1-a) -(V''_{001} + 2V''_{100})
 \,, 
\]
while  the term $-\frac{a^3}{4}\cos 3k_1$ is the only one of its kind in an otherwise cumbersome expression for the product
$\tilde{\jMorb}_{0,0}\tilde{\jMorb}_{1,1}\tilde{\jMorb}_{2,2}$. The outcome is that we may write the {\stabexp} as the log of a polynomial in power of $e^{-ik_2}$,
of the type
\[
 {\Lyap} = \frac{1}{4\pi^2} \int_{-\pi/3}^{\pi/3} \!\!\!\!\!\!dk_1 \int_{-\pi}^{\pi} \!\!\!\!\! dk_2 
 \ln\left| \sum_{j=0}^{3} g_j(a)e^{-ijk_2} -\frac{a^3}{4}\cos 3k_1\right|
	%\label{SSp3lam}
\]
Taking the derivative with respect to $\xi=-\frac{a^3}{4}\cos 3k_1$, and making the change of variable $z=e^{-ik_2}$, we obtain 
\[
\frac{d{\Lyap}}{d\xi} =  \frac{1}{4\pi^2} \int_{-\pi/3}^{\pi/3} dk_1  \oint \frac{dz}{iz} \frac{1}{\sum_{j=0}^{3} g_j(a)z^{j} + \xi} 
\,.
  % \label{SSp3lamz}
\] 
% No matter where the zeroes of the polynomial in $z$, 
$z_0=0$ is always a contributing pole to the integral. The contribution to ${\Lyap}$ to its residue 
alone is 
\[
 \frac{1}{2\pi} \int_{-\pi/3}^{\pi/3} dk_1 \frac{1}{-(z_1z_2z_3)}
 \,,
\]
where $z_1$, $z_2$, $z_3$ are the roots of the cubic equation. In fact, the theory of the  cubic equations 
says that\rf{AbrSte64} 
\[
z_1z_2z_3 = -(g_0(a) + \xi)
\,,
\]
and therefore 
\[
\left.\frac{d{\Lyap}}{d\xi}\right|_{z=0} =  \frac{1}{2\pi} \int_{-\pi/3}^{\pi/3} dk_1 \frac{1}{g_0(a) + \xi}
\,.
\]
Integration over $\xi$ and a change of variables inside the integral yield
\bea
\left.{\Lyap}\right|_{z=0} 
	&=&  \frac{1}{6\pi} \int_{-\pi}^{\pi} dk \ln|g_0(a) -\frac{a^3}{4}\cos k| 
			\label{z0ctb}\\ 
	&=& \frac{1}{3}\ln \frac{|g_0(a) + \mathrm{sgn}(g_0)\sqrt{g_0^2(a) - a^6/16}|}{2}
\,. 
\nonumber
\eea
The {\stabexp} is determined by the contributions of the other poles to the integral, as well. 
For example, the state $\{\ssp_{001}(a),\ssp_{010}(a),\ssp_{100}(a)\}$ 
results in the pole $|z_1(a,k_1)|>1$ for all $k_1$ and $a$ 
(so no contribution from that), whereas the remaining poles do cross the unit disk. 
The first to do so is $z_2(a,k_1)$ at  $a\approx0.275$ (\reffig{SSp3poles}).    
 At that point, the full ${\Lyap}$ is no longer just given by \refeq{z0ctb}, and the evaluation of the contribution yielded by $z_2(a,k_1)$ and (for $a\gtrsim0.37$)  $z_3(a,k_1)$, is   
 more complicated, due to the functional form at the denominator of $\frac{d{\Lyap}}{d\xi}$, whose primitive does not seem obvious at first sight. 

In order to compute the {\stabexp} for all couplings and frequencies, we resort to a different evaluation of the {\jacobianOp},
similar to that of \refsect{s:1xT_0}.

\textbf{General computation of the {\stabexp}}
Let us now attempt to evaluate the determinant of the {\jacobianOp} of a non-synchronized steady state starting not from reciprocal-, but rather
real space and time. Similarly to \PCedit{\refeq{NonSynchBlock}} % PC: was {SynchBlock} 
but swapping space and time in the argument,
the {\jacobianOp} is written as
\beq
  \jMorb \,=\,  
    \begin{pmatrix}
    M & I_\speriod{} & 0 & 0 & \dots \\
    0 & M & I_\speriod{} & 0 \\
    0 & 0 & M & I_\speriod{} \\
    0 & 0 & 0 & M \\
    \vdots &  &  &  & \ddots
    \\
    I_\speriod{}
    \end{pmatrix}
\,,
\ee{Lx1_1temp}
where $I_\speriod{}$ is the [$\speriod{}\times \speriod{}$] identity matrix, and so is
\begin{equation}
   M = 
    \begin{pmatrix}
    \diag_0 & -\frac{a}{2} & 0                  & 0 & \dots & -\frac{a}{2} \\ 
    -\frac{a}{2} & \diag_1 & -\frac{a}{2}  & 0                      \\
    0 & -\frac{a}{2} & \diag_2 & -\frac{a}{2}                                       \\
    0 & 0 & -\frac{a}{2} & \diag_{3}                                                     \\
    \vdots          &  &  &  & \ddots                                                         \\
    -\frac{a}{2}  &  &  & &                                            &  \PCedit{\diag_{\speriod{}-1}}
    \end{pmatrix}
\,,
\label{SynchBlock}
\end{equation}
 with \PCedit{$\diag_n = -1+a - V''(\ssp_n)$}. The {\jacobianOp} becomes block diagonal in the
Fourier space of the time coordinate (\textit{cf.}~\refeq{oneFblock}):
\begin{equation}
    \jMorb = \bigoplus_{m_2=0}^{T-1}(M+ e^{i k_2}I_\speriod{}), \quad k_2 = \frac{2\pi m_2}{T}
\,,
\label{oneFblock2}
\end{equation}
and the {\Hilldet} is
\[
   \Det \jMorb = \prod_{m_2=0}^{T-1}\det(M + e^{i k_2}I_\speriod{})
\label{detJ_M}
\,.
\]
 As shown in  \refappe{s:app2x2}, we can use the product 
\begin{equation}
S = S_{\speriod{}-1}S_{\speriod{}-2}\cdot\cdot\cdot S_1S_0
\end{equation}
of the matrices
\[
S_n = \begin{pmatrix}
-1-V''_n +a + e^{ik_2} & -\frac{a^2}{4} \\
1 & 0
\end{pmatrix}
\]
to rewrite 
\beq
\det(M + e^{i k_2}I_\speriod{}) =    \tr S 
      \PCedit{- 2\left(\frac{a}{2}\right)^\speriod{}}
\,, 
\ee{MandS}
and so now in terms of the trace of a product of [$2\times2$] matrices along the spatial orbit. 
In analogy with the temporally periodic, spatially {\steady} and~\refeq{lamT}, 
\bea
  {\Lyap} &=& \lim_{\speriod{} \rightarrow \infty}  \frac{1}{\speriod{}} \int_{-\pi}^\pi  \frac{dk_2}{2\pi}\log\left|\det(M + e^{i k_2}I_\speriod{}) \right|    
  	\continue
     &=& \lim_{\speriod{} \rightarrow \infty} \frac{1}{\speriod{}} \int_{-\pi}^\pi  \frac{dk_2}{2\pi}\log
     \bigg|\tr S \PCedit{- 2\left(\frac{a}{2}\right)^\speriod{}}\bigg| 
     \label{lamL} \\
    &=& 
     \lim_{r \rightarrow \infty} \frac{1}{rl}  \int_{-\pi}^\pi  \frac{dk_2}{2\pi}\log
     \bigg|
     \tr  \PCedit{\prod_{n}^\speriod{} S_n^r - 2\left(\frac{a}{2}\right)^{r\speriod{}}}
     \bigg|   
     \,,    
\nonumber
\eea
since we assume a spatial $\speriod{}-$periodicity that makes the product $S_p = \prod_{n}^lS_n$ repeat. 
Because $S_p$ is $2\times 2$, its eigenvalues are
\beq
\mu_\pm = \frac{\tr S_p \pm \sqrt{(\tr S_p)^2 - 4(-a/2)^{2\speriod{}}}}{2}
\,,
\label{evs2x2}
\eeq
and
\bea
  {\Lyap} &=& \lim_{r \rightarrow \infty} \frac{1}{r\speriod{}}  
  		\int_{-\pi}^\pi  \frac{dk_2}{2\pi}\log\bigg|\mu_+^r + \mu_-^r 
  		\PCedit{-  2\left(\frac{a}{2}\right)^{r\speriod{}}}\bigg| 
\continue
              &=& \lim_{r \rightarrow \infty} 
		\frac{1}{r\speriod{}}  \int_{-\pi}^\pi  \frac{dk_2}{2\pi}\log\bigg|\mu_+^r\left[1+ o(1)\right]\bigg| 
\label{leadstabexp}\\
&\longrightarrow&  \frac{1}{\speriod{}}  \int_{-\pi}^\pi  \frac{dk_2}{2\pi}\log\bigg| \frac{\tr S_p \pm \sqrt{(\tr S_p)^2 - 4(-a/2)^{2\speriod{}}}}{2}\bigg| 
\,,
\nonumber
\eea
 where $\mu_+(a,k_2)$ denotes the eigenvalue of larger modulus, so that   $|\mu_+|>(a/2)^l>|\mu_-|$, since $\mu_+\mu_-= (a/2)^{2l}$.
Thus,
\beq
{\Lyap} =  \frac{1}{l}  \int_{-\pi}^\pi  \frac{dk_2}{2\pi}\log \mathrm{max}(|\mu_+|,|\mu_-|)
\,.
\label{SS2x2}
\eeq 
\begin{figure} %[tbh!]
(a)\centerline{
 \scalebox{.8}{\includegraphics{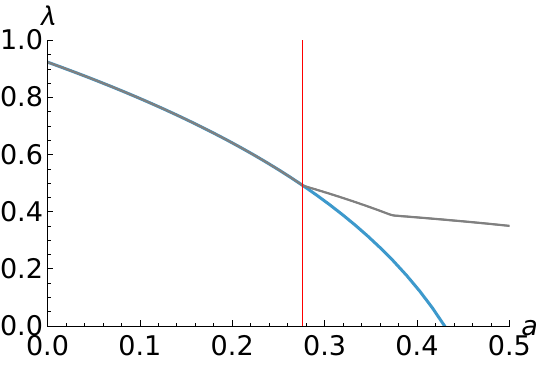}}}
(b)\centerline{
 \scalebox{.75}{\includegraphics{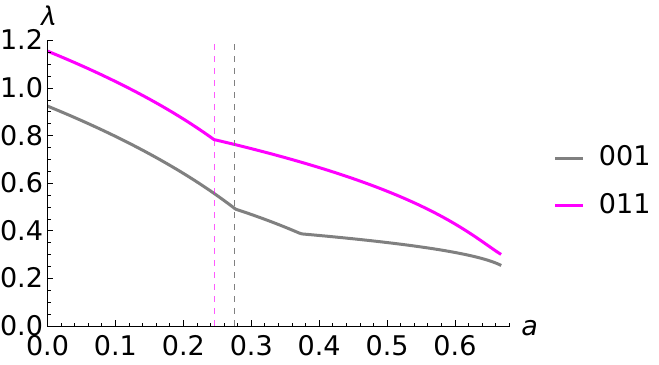}}}
 \caption{ \label{SteadStp3exp}
 	(a) 
 \PCedit{Blue: the contribution to {\stabexp} from the pole $z=0$ only, \refeq{z0ctb},}
 	 for the state $\Xx_{001}(a)$.
\PCedit{Gray: the full computation,} ~\refeq{SS2x2}. 
The two lines part at the point where the pole $z_3$ crosses the $z=-1$ plane in~\reffig{SSp3poles}.
   (b) 
 \PCedit{{\Stabexp} \refeq{SS2x2} for}  
 $\Xx_{001}(a)$ (gray) and 
 $\Xx_{011}(a)$  (magenta) {\lsts}.
 			}
 \end{figure}
While the previous integral expression is not always computable analytically, it can be so numerically, thanks to the simple form of the 
eigenvalues~\refeq{evs2x2}. The trace of $S_p$ is a polynomial in $z=e^{ik_2}$ that becomes longer with the spatial period $\speriod{}$, 
but the advantage of evaluating~\refeq{SS2x2} is that we no longer need to find the roots of that polynomial. \refFig{SteadStp3exp} 
shows the behavior of the {\stabexp} versus lattice coupling parameter for both {\lsts}~\eqref{ChebCMLp3sol},
using~\refeq{SS2x2}, as well as in comparison with the result given by a single Bloch band [\refeq{z0ctb}] for one of the states.
We can observe in the latter case, \reffig{SteadStp3exp}\,(a), that the full {\stabexp} diverges from the single Bloch band
given by the residue at $z_0=0$ as soon as the lattice coupling allows for a new contribution from the residue at $z_3$, as already shown in     
\reffig{SSp3poles}.   

%%%%%%%%%%%%%%%%%%%%%%%%%%%%%%%%%%%%%%%%%%%%%
\section{Spatiotemporal $\BravCell{\speriod{}}{1}{\tilt{}}$}
\label{s:Lx1_S}

\PC{2026-12-08}{
	insert: \\ the {\ELe} \eqref{rectDifflatt} with quadratic nonlinear term \eqref{UlamMap} reduce to
}

Now consider a temporally {\steady} of spatial period $\speriod{}$ that is shifted by $\tilt{}$ 
spatial lattice sites at every time step. The simplest example is 
the checkerboard  $\BravCell{2}{1}{1}$ in \reffig{f:tilings}\,(c), where $\speriod{}=2$, $\period{}=1$ and $\tilt{}=1$. We may say that the potential
\beq
V(\ssp_{n\zeit}) = V_{n+\tilt{},\zeit}
\,,
\eeq
that $V$ is time-steady in the comoving coordinates 
$u=n+\tilt{}\zeit\,$ mod$\,\speriod{}$, since $V_{u+\speriod{}} = V_u$.%
\footnote{Equivalently, define $u=n-\tilt{}\zeit\,$ mod$\,\speriod{}$.}   
The {\jacobianOp}  \eqref{jacobOp} in the comoving coordinates $u,\zeit$ is
 \begin{gather}
\nonumber
    \jMorb_{uu',\zeit\zeit'} = \delta_{u+\tilt{},u'}\delta_{,\zeit+1,\zeit'} - \frac{a}{2}(\delta_{u+1,u'}\delta_{tt'}+\delta_{u-1,u'}\delta_{tt'})
   \\ - \delta_{tt'}\delta_{uu'}\bigg((1-a)+V''(\ssp_u)\bigg)
\,.
\end{gather}
As the {\jacobianOp} is now steady in time, we take a Fourier transform in $\zeit$ only, so that,
setting $k_2=2\pi m_2/\period{}$, the {\jacobianOp} is
\begin{eqnarray}
\nonumber
    \jMorb(k_2)_{uu',m_2m'_2} &=&  e^{ik_2}\delta_{u+\tilt{},u'}\delta_{m_2,m'_2} \continue 
    &-& \delta_{m_2m'_2}\delta_{uu'}\bigg((1-a)+V''(\ssp_u)\bigg) \\ \nnu
&-& \frac{a}{2}(\delta_{u+1,u'}\delta_{m_2m'_2}+\delta_{u-1,u'}\delta_{m_2m'_2}) 
\,,
\end{eqnarray}
or,  compactly as in \eqref{jMorbMixOrd1},
\[
\jMorb(k_2) = e^{ik_2}\mathbf{r}^\tilt{} - \frac{a}{2}(\mathbf{r} + \mathbf{r}^{-1}) + {\Diag}
\,,
\]
where ${\Diag}$ is a diagonal matrix of nonzero  entries $\diag_j=-1+a-V''(\ssp_j)$, while
\beq
\mathbf{r} = \left(\begin{array}{ccccc}
0 & 1 & 0 & ... & 0 \\
0  & 0 & 1 & ... & 0 \\
... & ... & ... & ... & ... \\
0 & 0 & 0 & ... & 1 \\
1 & 0  & ... & 0 & 0   
\end{array}
\right)
\label{rmat}
\eeq
is the shift matrix. 

%%%%%%%%%%%%%%%%%%%%%%%%%%%%%%%%%%%%%%%%%%%%%
\subsection{Spatiotemporal $\BravCell{\speriod{}}{1}{1}$}
\label{s:Lx1_1}

\PC{2026-12-08}{
	insert: \\ the {\ELe} \eqref{rectDifflatt} with quadratic nonlinear term \eqref{UlamMap} reduce to
}

If $\tilt{}=1$, the {\jacobianOp} takes the cornered tridiagonal form
\[
   \jMorb = 
    \begin{pmatrix}
    \diag_0 & e^{ik_2}-\frac{a}{2} & 0 & 0 & \dots & -\frac{a}{2} \\ 
    -\frac{a}{2} & \diag_1 & e^{ik_2}-\frac{a}{2} & 0 \\
    0 & -\frac{a}{2} & \diag_2 & e^{ik_2}-\frac{a}{2} \\
    0 & 0 & -\frac{a}{2} & \diag_{l} \\
    \vdots &  &  &  & \ddots
    \\
    e^{ik_2}-\frac{a}{2}
    \end{pmatrix}
\,,
%\label{JRelStS}
\]
which makes the computation of the {\Hilldet} and {\stabexp} 
analogous to that for time-steady states, except for the $k_2-$dependent winding terms. 
We may again use the product  
\[
S = S_{\speriod{}-1}S_{\speriod{}-2}\cdot\cdot\cdot S_1S_0
\]
of the matrices
\[
S_u = \begin{pmatrix}
\diag_u & \frac{a}{2}\left(e^{ik_2}-\frac{a}{2}\right) \\
1 & 0
\end{pmatrix}
\]
to write the {\Hilldet} as in \refeq{MandS},
\[
\det \jMorb =    \tr S 
    \PCedit{-\left(\frac{a}{2}\right)^\speriod{} 
                  -\left(\frac{a}{2} - e^{ik_2}\right)^\speriod{}}
\,.
%\label{Jrew}
\]
Now we write an expression for the {\stabexp} akin to~\refeq{lamL} for the steady states,
in terms of $\tr S$ and winding terms, and where again the periodicity $S=(S_p)^r$ and the    
eigenvalues of $S_p$ 
\[
\mu_\pm = \frac{\tr S_p \pm \sqrt{(\tr S_p)^2 - 4(\frac{a^2}{4}-\frac{a}{2}e^{ik_2})^{l}}}{2}
\,,
% \label{evs2x2rel}
\]
appear:
\bea
  {\Lyap} = \lim_{r \rightarrow \infty} \frac{1}{r\speriod{}}  \int_{-\pi}^\pi  
  			\frac{dk_2}{2\pi}\log
 \bigg|\mu_+^r + \mu_-^r 
  			\PCedit{-\left(\frac{a}{2}\right)^{r\speriod{}}}
\continue
			\PCedit{-\left(\frac{a}{2}e^{ik_2}\right)^{r\speriod{}}}
\bigg|   
\,. 
\nonumber
\eea
Unlike in~\refeq{leadstabexp}, the last term may become leading if its modulus exceeds the eigenvalues', namely 
%\beq
%\left|e^{ik_2}-\frac{a}{2}\right| = \left(1-a\cos k_2 +\frac{a^2}{4}\right)^{1/2} > 1 
%\eeq
%and
\beq
\frac{\left|e^{ik_2} -\frac{a}{2}\right|^{l}}{\mathrm{max}(|\mu_-|,|\mu_+|)} > 1
\,.
\eeq
Repeating the reasoning of~\refeq{leadstabexp}, we may conclude that
\beq
{\Lyap} =  \frac{1}{l}  \int_{-\pi}^\pi  \frac{dk_2}{2\pi}\log \mathrm{max}(|\mu_+|,|\mu_-|,\left|e^{ik_2}-\frac{a}{2}\right|^l )
\,.
\label{relSS2x2}
\eeq  
As we show below for the checkerboard relative steady state, the maximum above may strongly depend on both the time frequency $k_2$, and
the lattice coupling $a$. 

%%%%%%%%%%%%%%%%%%%%%%%%%%%%%%%%%%%%%%%%%%%%%
\subsection{Spatiotemporal checkerboard $\BravCell{2}{1}{1}$}
\label{s:2x1_1}

\PC{2026-12-08}{
	insert: \\ the {\ELe} \eqref{rectDifflatt} with quadratic nonlinear term \eqref{UlamMap} reduce to
}

As the simplest example of a relative-periodic state, consider the checkerboard 
{\mosaic} \reffig{f:tilings}\,(c), 
obtained by shifting the  brick above time-steady  $\period{}=1$, 
spatial period  $\speriod{}=2$  state
\(
\begin{array}{|c|c|}
	\hline
	\ssp_0 & \ssp_1 \cr
	\hline
\end{array}
\)
by $\tilt{}=1$, as in \reffig{f:2x1rpo}\,(a).
In the co-moving frame, the {\ELe} read
\[
\ssp_{u+1}-\ssp_u = \frac{a}{2}\left(\ssp_{u+1} -2\ssp_u + \ssp_{u-1}\right) 
		+ (1-a)\left[V'(\ssp_u)-\ssp_u\right]
\,,
\]
and the period-2 orbit is realized by the condition
\beq
\ssp_{u+1} = \ssp_{u-1}
\,.
\eeq
That is verified by
\beq
\ssp_{0/1} =  \frac{-1\pm\sqrt{5}}{4}
\,,
\eeq
displayed as a checkerboard on the lattice.

The computation of the {\stabexp}, as given by the expression~\eqref{relSS2x2}, involves the evaluation of the maximum
among the moduli of the two eigenvalues $\mu_\pm$ of the $S_{01}=S_1S_0$ matrix, and the winding term, for every $a$ and $k_2$.   
\begin{figure} %[tbh!]
 \centerline{
 \scalebox{.9}{\includegraphics{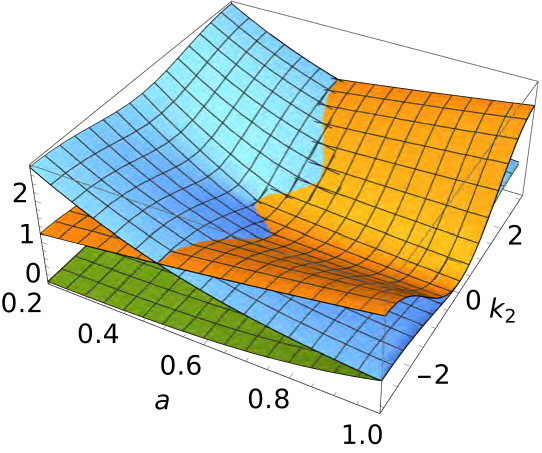}}}
 \caption{Moduli of the eigenvalues $\mu_-(a,k_2)$ (blue manifold) and $\mu_+(a,k_2)$ (green manifold), and winding term $\left|e^{ik_2}-\frac{a}{2}\right|$ (orange manifold), versus the lattice coupling $a$ and the time frequency $k_2$. }
 \label{sheetsrelSTS}
 \end{figure}

\begin{figure} %[tbh!]
 (a)\centerline{
 \scalebox{.9}{\includegraphics{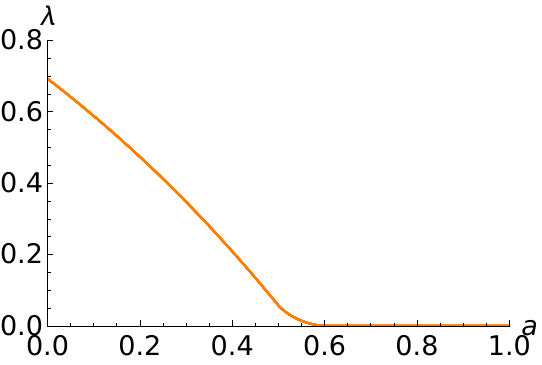}}}
 (b)\centerline{
 \scalebox{.9}{\includegraphics{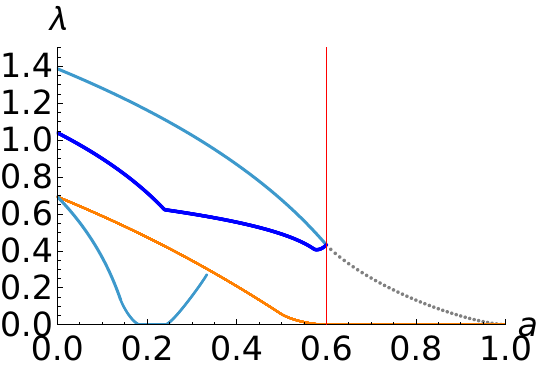}}}
 \caption{\label{checker} (a) {\Stabexp} of the checkerboard state. (b)  {\Stabexp} of (from top curve to bottom): synchronized $[1\times1]_0$ state, 
		$\BravCell{2}{1}{0}$ state (\textit{cf.} \reffig{SteadSt01lam}), 
		the relative-periodic checkerboard $\BravCell{2}{1}{1}$,  and the space-steady, time period-2 $\BravCell{2}{1}{0}$ state.  
 		}%(orange line), and {\stabexp} of the original steady state
%$\{\ssp_0, \ssp_1\}$ (blue line) as computed in~\refeq{ss01stab} (\textit{cf.} \reffig{SteadSt01lam}).}
\label{checkerlam}
 \end{figure}

\refFig{sheetsrelSTS} compares $|\mu_\pm|$ with $\left|e^{ik_2}-\frac{a}{2}\right|$: for $a<1/2$, the dominant term is $|\mu_-(a,k_2)|$, 
and  the resulting {\stabexp}
decreases monotonically with the lattice coupling, \reffig{checkerlam}\,(a). 
%and it reveals
%a relatively rich landscape, that results in four intervals where the integral~\eqref{relSS2x2} must be computed differently. 
%Here we outline the salient features of the calculation, whose outcome is then shown in \reffig{checker}.%, together with the
%{\stabexp} of the original steady state $\{\ssp_0, \ssp_1\}$.  
%
%%%%%%%%%%%%%%%%%%%%%%%%%%%%%%%%%%%
 %%%%%%%%%%%%%%%%%%%%%%%%%%%%%%%%%%%
 %
%\begin{enumerate}
%\item In the anti-integrable regime $a=0$, and for small diffusion, $a\ll1$, the dominant eigenvalue is $\mu_-$, 
%until they separate at $a\simeq0.240408$. That is the point where one of the two Bloch bands of the 
%steady state becomes stable [\textit{cf.} discussion following~\refeq{lampmSteadSt01}], and it consequently experiences a cusp.   

For $1/2<a<3/5$, the magnitude $|\mu_-(a,k_2)|$ of the eigenvalue and the winding term $\left|e^{ik_2}-\frac{a}{2}\right|$   
are ordered depending on the frequency $k_2$, but the integral~\eqref{relSS2x2} still decreases with $a$ to vanish at $a=3/5$.

For $a>3/5$, the winding term becomes dominant, but the integral~\eqref{relSS2x2} is identically zero, and the {\stabexp} with it. 

The checkerboard relative {\primeOrb} $\BravCell{2}{1}{1}$ is obtained 
by tilting the time-{\steady}  $\BravCell{2}{1}{0}$, \ie, shifting it
after every time period $\period{}=1$  by $\tilt{}=1$.
It is pre-periodic in the sense that it can also be viewed 
as a non-{\primeOrb} on a square {\pcell} $\BravCell{2}{2}{0}$,
the result of two shifts by $\tilt{}=1$ after time period $\period{}=2$. 
For that reason, it is informative to plot in \reffig{checkerlam}\,(b) the {\stabexp}~\eqref{relSS2x2} 
together with that of the states 
$\BravCell{1}{2}{0}$, $\BravCell{2}{1}{0}$,
and $\BravCell{1}{1}{0}$ 
%since the latter state was found to bifurcate with $\BravCell{2}{1}{0}$ 
(\textit{cf.}~\reffig{SteadSt01lam}). 
Stability wise, the checkerboard state is born out of $\BravCell{1}{2}{0}$ (they coincide for $a=0$), but its {\stabexp} goes down 
monotonically and approaches zero exactly at the bifurcation point ($a=3/5$) of $\BravCell{1}{1}{0}$ and $\BravCell{2}{1}{0}$ where the latter 
state disappears.          

The checkerboard is another example of a short recurrent pattern that becomes stable for strong-enough lattice coupling.      
%\end{enumerate}
%%%%%%%%%% commented out periodic orbit theory%%%%%%%%%%%%%

    \ifboyscout\color{blue}
Ho, ho
	\fi\color{black}
%%%%%%end of periodic orbit theory%%%%%%%%%%%%%%

%%%%%%%%%%%%%%%%%%%%%%%%%%%%%%%%%%%%%%%%%%%%%%%%%%%%
\section{Summary}
\label{s:summary}

We study stability and bifurcations of
{\spt}ly {\lsts} within the framework of {\dft}.
While papers\rf{LC21,CL18,WWLAFC22}  develop the 1{D} and 2{D} 
{\spt} deterministically chaotic Euclidean lattice field theory, 
new {\detZeta}s, 
and a novel treatment of time-reversal invariance, this paper, 
on a 2{D} {\spt}  chaotic diffusion-reaction systems, is an essential step 
towards formulating the {\spt}  theory
of dissipative systems, such as Navier-Stokes PDEs.
\PCedit{Our results show that while
much of the intuition developed within the time-evolution, ODE dynamical framework 
generalizes to higher{\dmn}, PDE field theory of {\spt} chaos and turbulence, 
study of stability of its deterministic solutions 
requires now concepts and tools. 
}

For small {\pcell}s the {\stabexp}s per unit lattice volume can often be determined analytically.
They give us insights into existence of a  {\lst}, variation of its stability, and the bifurcations
of a collection of related {\lsts}  as a function of the coupling parameter $a$.
The spectrum of a {\lst}'s {\jacobianOp} gives us detailed information  about which 
parts of it are unstable.

Our investigations reveal a variety of orbit-orbit interactions and bifurcations, 
visible in the plots of a deterministic solution $\Xx_c$ local lattice-site 
field  ($\diffClatt,\ssp_z$), and of 
the global stability ($\diffClatt, {\Lyap}$) as function of 
the coupling parameter $\diffClatt$. \PCedit{For example}, 
a rich bifurcation picture emerges, where
the spatially synchronized unstable states of time periods as short as 
$\period{}=2$ turn stable for minute coupling  $\diffClatt$,
only to turn unstable again for stronger couplings, 
before coalescing with a {\spt}ly {\steady}  in a
{\spt} analog of a pitchfork bifurcation.

The pair of spatially synchronized states of time period $\period{}=3$ 
exhibits a similar behavior, and coalesce in a {\spt} tangent bifurcation. 
Counter-intuitively, stability changes occur for these orbits at
very weak lattice couplings, which challenges the intuition of strong chaos 
everywhere in spacetime near anti-integrable limits. That is presumably a consequence of
Beck’s parametrization \refeq{UlamMap}, of local, site-wise nonlinearity 
that differs significantly from the Euclidean $\phi^3$
field theory\rf{CL18} parametrization in terms of Klein-Gordon
mass parameter $\mu$. In particular, while there $\mu\to\infty$ 
is an anti-integrable limit,\rf{AuAb90,aub95ant,StMeiss98} Beck’s $\diffClatt\to0$ limit is not
anti-integrable, it only suppresses interactions with spatial
neighbors.

It is also worth \PCedit{noting} the interaction of individual stability Bloch
bands belonging to distinct orbits (\textit{cf.}~\reffig{Bloch01p2SS} and~\reffig{StdSt01lam})
that deserves further investigation.

	\PCedit{  %2026-12-23}{To insert here: \\
Finally, what are these Dirac porcupine \eqref{DiracDeltaExp} `ruler notches'?
Visualizing $\infty${\dmn} {\spt} spaces is hard. Here is what we know so far:
Deterministic probability density is a field of spiky blades of grass 
embedded in an infinite-dimensional {\statesp}, height of each given by 
$\exp$(-{\pcell}~volume$\,\times\,${\stabexp}), \refeq{lstWeight}.
In the temporal evolution setting, 1997 Christiansen  {\etal}\rf{Christiansen96} 
 and 
2008 Gibson {\etal}\rf{GHCW07} papers explain how to construct beautiful, 
\HREF{https://www.lego.com/en-us/product/star-trek-u-s-s-enterprise-ncc-1701-d-10356}
{Starship Enterprise} 
quality 2- and 
\HREF{https://ChaosBook.org/tutorials/thousPix.html}
{3{\dmn} projections} (not Lorenz style truncated models) from 
the numerically exact Dirac spikes embedded in an $\infty${\dmn} PDE's function {\statesp}, 
in order to visualize relative placement of handfuls of these spikes.
So far, 
we have no such projection for deterministic $\phi^3$ or $\phi^4$ field theories' {\statesp}s.
As we are in the maximally nonlinear corner of parameter space, 
the spikes are not equally spaced Dirac combs;
their disposition is more of spikes of a porcupine.
 \PCedit{Following Smale,\rf{smale} 
 we assume that the closure of all {\lsts}  is the `non-wandering', 
deterministic set \refeq{dft}, and that the accuracy of theory's predictions
depends on how many {\lsts} are kept in truncations of 
the {\detSum} \refeq{detSumIntro}.
}
We imagine their support to be topologically self similar fractals, embedded in 
the $\infty${\dmn} {\spt} spaces, but in this paper, and in
\HREF{https://arXiv.org/pdf/2503.22972v3\#section*.81}{Appendix~C.2}
of \refref{CL18} only a handful of these spikes have been determined, 
so we still have not a glimpse of the beautiful porcupine hiding there.
	}

Looking forward, to challenges yet unexplored: While
for Navier-Stokes the coordinate $\zeit$ is the physical time,
in many applications, such as Newton descent solution
searches,\rf{GM00aut, CvitLanCrete02,lanCvit07}  
diffusion models,\rf{Anderson82} 
normalizing flows in machine learning,\rf{TabVan10}   
Parisi-Wu stochastic quantization\rf{ParWu81}
and Beck chaotic quantization of field theories\rf{Beck95,Beck02}
$\tau$ is a fictitious time. 
A fascinating application of such quantization is 
the 2021 Kitano, Takaura, and Hashimoto\rf{KiTaHa21}
lattice QED evaluation of the anomalous magnetic moment of the electron 
to a surprisingly good accuracy,\rf{Kitano24} 
see \refappe{s:chaoticQFT}. 
A {\spt} {\po} reformulation of such lattice gauge 
calculations is one of the future challenges for the theory developed here.

%%%%%%%%%%%%%%%%%%%%%%%%%%%%%%%%%%%%%%%%%%%%%%%%%%%%%%%%%%%%%%%%%%%%%%%%
\begin{acknowledgments}
D.~L.  was supported by RIKEN Global Commons and by RIKEN TRIP initiative (RIKEN Prediction Science) .
P.~C. was fully supported by the Solla-Cvitanovi\'c Foundation.
We are grateful to  H.~Liang, S.D.V.~Williams, M.N.~Gudorf and X.~Wang for many 
inspiring discussions. 
\end{acknowledgments}
%%%%%%%%%%%%%%%%%%%%%%%%%%%%%%%%%%%%%%%%%%%%%%%%%%%%%%%%%%%%%%%%%%%%%%%%%%

%    \ifboyscout
%%    \clearpage
%\bigskip\noindent
%    {\scriptsize
%To obtain a simple heading of `Appendix' use the code
%\verb"\section*{Appendix}". If it contains numbered equations, figures or
%tables the command \verb"\setcounter{section}{1}" must follow it.
%    }
%    \fi %end of the internal draft switch

\appendix

%%%%%%%%%%%%%%%%%%%%%%%%%%%%%%%%%%%%%%%%%%%%%
	\section{\Dft} %{Chaotic {field theory}}
 	\label{s:latDFT} 
% used siminos/coupled/latDFT.tex version of 			 2026-04-17

A glossary of basic concepts of {\dft} referred to in this paper. 
For derivations and in-depth discussion, consult \refref{CL18}. 

%    \paragraph{{Lattice field theory}.} \label{p:lft}
In a hypercubic discretization of a field 
{\ssp} (a single scalar field, or a multiplet of real or complex fields),
\beq
\mbox{field : }\qquad  
\ssp_z = \ssp(x) 
    \,,\quad x =  \sum_{j=1}^d z_{j}\mathbf{e}_j 
    %= \mbox{lattice site } z
    %\,,\qquad z \in \integers^d
\,, 
\ee{lattField} 
is a discrete array of field values
evaluated on a hypercubic integer lattice 
$z=z_1 z_2 \cdots z_d$ 
spanned by $d$ basis vectors $\mathbf{e}_j$, with  
\beq
\mbox{lattice spacing : }\qquad  
a_{j}=|\mathbf{e}_{j}|=\Delta{x}_{j} 
\ee{LattConst} 
along the $j$th direction.
%of vector $\mathbf{e}_{j}$. 
% We shall use lattice units, almost always setting \(a_j=1\). 
A  {\fconf} \Xx\ is 
% a set of field values $\ssp_{z}$, 
a {point} in system's {\statesp} 
\beq
\pS %_\lattice
  =
\left\{\Xx \mid \ssp_{z}\in\reals\,,\; z \in \integers^d \right\} 
\,. 
\ee{StateSp} 

%\paragraph{Translations.}\label{p:ShiftOp}
A  {\shiftOp}
\beq 
(\shift_j)_{zz'} = 
\delta_{z{}^{}_{1}{z}'_1}\cdots\delta_{z{}^{}_j+1,z_j'}\cdots\delta_{z{}^{}_{d}z'_{d}} 
\ee{shiftOp2d} 
translates a {\fconf} by one lattice spacing in the $j$th  direction, 
\(
(\shift_j\Xx)_{z}=\ssp_{z_1\cdots{z_{j+1}}\cdots{z_d}}
\,.
\)

%\paragraph{Lattice derivatives.} \label{p:lattDer}
The  {forward partial lattice derivative},
\[ %beq
(\pde_{j} \ssp)_z
        =
    \frac{\ssp(x+\mathbf{e}_j) - \ssp(x)}{\Delta{x}_{j}}
\,,
\] %ee{latticePartDer}
or, with lattice spacing set to $1$, the lattice derivative operator,
\beq
\pde_{j} = \shift_{j}  - \unit
\,,
\ee{forDer}
compares two adjacent fields, while the
lattice Laplacian operator: 
\beq
\Box\,\ssp_z = 
    \sum_{z'}^{||z'-z||=1} \!\! (\ssp_{z'} - \ssp_z)
 \quad 
%\mbox{ for all } 
    z,z' \in  \integers^d
\,,
\ee{LapOp}
compares the field at $z$ to the mean of its nearest neighbors.
In this paper, we focus on systems with one space, one time dimension, 
\bea
z_1 , z_2  								  &\to& n, \zeit  \continue
\Delta{x}_{1} , \Delta{x}_{2} &\to& \Delta{x}, \Delta{\zeit}   
\,,
\label{D=2}
\eea
for which
the square lattice temporal time derivative,
spatial Laplacian are given by
\bea
\pde_{2}\ssp_{n\zeit}   		&=&  \ssp_{n,\zeit+1} - \ssp_{n\zeit}   \continue
\Box_1\ssp_{n\zeit}  			  &=&  \ssp_{n+1,\zeit} - 2\,\ssp_{n\zeit} + \ssp_{n-1,\zeit}
\,.
\label{LapSpace}
\eea

Let $\Xx_c$ be a {\fconf} that 
satisfies system's {\ELe}, 
\beq
F[\Xx_c]_z=0
\,,
 \tag{\ref{defEq}} %was \label{defEq}
\eeq
 on every lattice  site $z$. 
The {\dft}'s {\statesp}  $\pS_{det}=\{\Xx_c\}\subset\pS$,
\beq
\big(\pS_{det},F\big)
%\,,
 \tag{\ref{dft}}
 \eeq
is the set of all deterministic solutions of {\ELe} $F$.

%%%%%%%%%%%%%%%%%%%%%%%%%%%%%%%%%%%%%%%%%%%%%
% was \subsection{Examples of {\dfts}}   \label{s:dft}

We consider {\dfts}  with {\ELe} that are
of a `kinetic' + `potential' separable form, 
\beq 
F[\Xx]_{z} = K\,\Xx_{z} + {V'}[\Xx]_{z} = 0 
\,,
\ee{defEqSep} 
with the linear operator $K\,\Xx_{z}$
containing lattice derivatives acting on a {\fconf} $\Xx$, 
and nonlinear terms collected in the functional derivative 
${\delta}/{\delta \ssp_{z}}$ of a `potential' functional $V[\Xx]$
evaluated locally, on the lattice site $z$. 

\refRefs{LC21,CL18,WWLAFC22} investigate 
$d${\dmn} hypercubic lattice \eqref{lattField} discretized Klein-Gordon 
free-field theory, {\catlatt}, 
{\spt} {$\phi^3$} theory, and 
{\spt}  {$\phi^4$} theory, with, respectively {\ELe} 
% \refeq{defEqSep},
\bea 
- \Box\,\ssp_{z} \;+\;  {\mu^2}\ssp_{z} 
&=&
0 \,, \quad \ssp_{z} \in \reals \,, 
\label{sptTempKG}\\
- \Box\,\ssp_{z} \;+\;  {\mu^2}\ssp_{z} - \Ssym{z} 
&=&
0 \,, \quad \ssp_{z} \in [0,1) 
\,,
\label{sptCatlatt}\\
- \Box\,\ssp_{z} \;+\;  \mu^2\,({1}/{4}-\ssp_{z}^2) 
&=&
0 \,, 
\label{sptHenlatt}\\
- \Box\,\ssp_{z} \;+\; \mu^2(\ssp_{z}-\,\ssp_{z}^3) 
&=&
0 \,. 
\label{sptPhi4}
\eea 

\refRef{LC21} uses the first order in time  $1{D}$  lattice
derivative \refeq{forDer}  `{temporal Bernoulli}' \ELe,
\beq
-(\pde + (s-1))\ssp_{\zeit} - \Ssym{\zeit} =0
\,,\qquad  \ssp_{\zeit} \in [0,1)
\,,
\ee{1dBernLatt}
as the simplest example of a {\dft} of temporal chaos.
This paper studies 
the first order in time, second order in space derivatives $2{D}$  spacetime lattice
{$\phi^3$} theory,  with {\ELe} \eqref{rectDifflatt}.

If the lattice sites fields $\ssp_z$ values are partitioned 
into $|\A|$ disjoint intervals, one
labels each interval by a letter $\Ssym{z}\in\A$ drawn from an 
\beq 
\mbox{alphabet : }\qquad  
 \A  =
 \{a,b,\cdots,|\A|\}
\,, 
\label{alphabet}
\eeq
and associates to a  $d${\dmn} deterministic solution $\Xx_c$ the $d${\dmn}
\beq 
\mbox{{\mosaic} : }\qquad  
\Mm_c
  =
\left\{\Ssym{z}\right\} \,,\quad 
   \Ssym{z}\in\A
   %\,,\; z\in \Bcell{A}
\,. 
\ee{Mm} 

    \paragraph %{\Blatt}s hierarchy of Multi-{\Lsts} {\Blatt:}
    {Multi-periodic {\fconfs}.}
    \label{p:Blatt}
{\ELE}  \eqref{defEq} that are of the same form for every lattice 
site are invariant under
\beq 
\mbox{lattice translations : }\qquad  
T=\{\shift_1^{m_1}\shift_2^{m_2}\cdots\shift_d^{m_d} 
    % \,|\,    m_j\in\integers
    \}\,, 
\ee{dDimTranslGrp} 
where $\shift_j$ 
is the {\shiftOp} \eqref{shiftOp2d}.
A  {\fconf} is
\beq 
\lattice_\Bcell{A}\mbox{-periodic if : }\qquad  
%\Xx({x} + {R}) = \Xx({x})
\ssp_{z+\shift} = \ssp_z 
\ee{periodLConf}  % was {1DprimePO}
for any discrete translation 
$\shift$
% =n_{1}\mathbf{a}_1+n_{2}\mathbf{a}_2+\cdots+n_{d}\mathbf{a}_d$ 
in the {\Blatt} 
\beq 
% \mbox{{\Blatt}  : }\qquad  
\lattice_\Bcell{A} = 
    \Big\{
 \shift = \sum_{j=1}^d n_{j}\mathbf{a}_j 
 \mid n_{j} \in {\integers} \Big\}
\,, 
\ee{BravLatt} 
defined by the 
{Hermite} 
upper-triangular  $[d\!\times\!d]$ basis matrix $\Bcell{A}$
formed from primitive integer lattice vectors $\{\mathbf{a}_j\}$ 
that define a $d${\dmn} 
%\emph{\pcell} \Bcell{A}.
\beq
\mbox{{\pcell} : }\qquad  
\Bcell{A} = 
\left[
\mathbf{a}_{1}, \mathbf{a}_{2}, \cdots,  \mathbf{a}_{d}
\right]
\,.
\ee{pcell} 
If all lattice spacings \eqref{lattField} are set to 1, 
\beq
\mbox{lattice volume : }\qquad  
\vol_\Bcell{A} = |\Det\Bcell{A}| 
\ee{lattVolume} 
is the number of lattice sites $z\in\Bcell{A}$ within the {\pcell}.
{\Fconf}s \eqref{StateSp} take values in the $\vol_\Bcell{A}${\dmn}
{\pcell} {\statesp} : 
\beq
\pS_\Bcell{A} 
  =
\left\{\Xx \mid \ssp_{z}\in\reals\,,\; z\in \Bcell{A} \right\} 
\,. 
\ee{pCellStateSp} 
For a square  lattice the 
primitive vectors  
$\mathbf{a}_1=(\speriod{}, 0)$, 
$\mathbf{a}_2=(\tilt{},\period{})$, 
form a square lattice {\pcell} 
\beq 
% \mbox{square lattice {\pcell} : }\qquad  
\Bcell{A} = 
\left[\begin{array}{cc} 
\speriod{} & \tilt{} \cr
0 & \period{} 
\end{array}\right]
\,, 
\ee{2DHermiteBasDL} 
where $\speriod{}$, $\period{}$ are the `spatial', `temporal' lattice 
periods, respectively, 
tilts $0 \leq \tilt{}<\speriod{}$ impose relative-periodic {\bcs}, and 
lattice volume is 
$\vol_\Bcell{A} = \speriod{}\period{}$. 
In our notation the 2{\dmn} {\Blatt} {\pcell}
\beq 
% \mbox{2{\dmn} {\Blatt} : }\qquad  
\lattice_\Bcell{A}=\LTS{}{}{} 
\,, 
\tag{\ref{LxT_S}} %\label{LxT_S} 
\eeq
is a rectangle of spatial width $\speriod{}$, temporal height 
$\period{}$, with the rectangle above it shifted by $S$.

    \paragraph{Reciprocal lattice.}
    \label{p:Brillouin}
For an $\lattice_\Bcell{A}$-{periodic} {\Blatt}, discrete 
Fourier transform
wave numbers $\wavenum=(k_1,k_2,\cdots,k_d)$ form {reciprocal lattice}
\beq 
% \mbox{{reciprocal lattice} : }\qquad  
\lattice_{\tilde{\Bcell{A}}}= \Big\{\wavenum = \sum_{j=1}^{d} m_{j} 
\tilde{\mathbf{a}}_j 
        \mid m_{j} \in\mathbb{Z}\Big\} 
\,, 
\ee{rcprLatt} 
spanned by $d$  reciprocal primitive vectors 
$\tilde{\mathbf{a}}_j$\,, 
$\tilde{\mathbf{a}}_i \cdot \mathbf{a}_j = 2 \pi \delta_{ij}$. 
For a square lattice \pcell\ $\Bcell{A}$, there are 
$\vol_\Bcell{A}=\speriod{}\period{}$ reciprocal lattice sites  
$\wavenum=({k}_{1},{k}_{2})$, 
within the reciprocal {\pcell} $\tilde{\Bcell{A}}$ 
\beq
\wavenum = \Big(
\frac{2\pi}{\speriod{}} m_1
\,,
\frac{2\pi}{\period{}} (-\frac{\tilt{}}{\speriod{}} m_1 + m_2)
\Big)
\,, 
\ee{2dwavenum}
indexed by pairs $m=m_1m_2$,
$m_1=0,1,\cdots,\speriod{}-1$;\, 
$m_2  =  0,1,\cdots,\period{}-1$.

    \paragraph{Lattice momentum.}
    \label{p:lattMom}

The discrete Fourier transform of the lattice 
derivative operator \eqref{forDer} in $j$th  {\spt}  direction is the 
\beq
\mbox{lattice momentum : }\qquad  
p_j = 2i\sin\frac{k_j}{2} 
\,.
\ee{dDimlattMom} 

    \paragraph{First Brillouin zone.}
    \label{p:1stBrillouin}

For an $\lattice_\Bcell{A}$-{periodic} {\Blatt}, the wave numbers 
$\wavenum$ are continuous, conventionally restricted to the 
first Brillouin zone
\beq 
% \mbox{first Brillouin zone : }\qquad  
\Bcell{B} = \Big\{ k_j\in(-\pi/\speriod{j},\pi/\speriod{j}] \Big\} 
\,,
\ee{d-BrillZ} 
where \speriod{j} is the period of {\pcell} \Bcell{A} along $j$th lattice 
direction. 

    \paragraph{{\Lsts}.}
    \label{p:lst}

We refer to a $\lattice_\Bcell{A}$-{periodic} deterministic solution as a 
\beq
\mbox{{\lst} : }\qquad  
\Xx_c   %\in\pS_c
\,.
\ee{lst}  
Each such solution has its \Blatt\ $\lattice_\Bcell{A}$-periodicity, so 
the \pcell\ label \Bcell{A} is subsumed in label $c$.

    \paragraph{Weight of a {\lst}.}
    \label{p:stabexp}

For a {\dft}, the
\beq 
\mbox{probability density  : }\qquad  
 p[\Xx]\,=\, \frac{1}{Z}\,\delta(F[\Xx]) 
\,, 
\tag{\ref{DiracDeltaExp}}
\eeq
of {\fconf}s $\Xx$ over {\statesp} \eqref{StateSp} is 
a Dirac porcupine, non-vanishing only 
at the {exact} solutions $\Xx_c$ of {\ELe}
% (that's what we mean by determinism), 
with $\vol_\Bcell{A}${\dmn} Dirac delta function 
$\delta(\cdots)$ enforcing the {\ELe} on every lattice site.
The {\lst} weight
\beq 
%\mbox{\lst\ weight : }%\qquad  
\int_{c} d\Xx\,\delta(F[\Xx])\,
=
\frac{1}{\left|\Det\!\jMorb_{c}\right|}\,
    =
{e}^{-{\vol_c} \Lyap_{c}}
%\,, 
\label{detWeight}   %was {ClassPartitF}
\eeq
 is
%, up to the normalization factor $Z$, 
the integral over an open infinitesimal neighborhood of \statesp\ point 
$\Xx_c$, where the
\beq 
\mbox{{\Hilldet} : }\qquad  
\Det\jMorb_{c}
\,, 
\label{Hilldet}  %was {ClassPartitF}
\eeq
is the functional determinant of the                            %\toCL
\beq 
\mbox{{\jacobianOp} : }\qquad  
(\jMorb_c)_{z'z} = \frac{\delta F[\Xx_c]_{z}}{\delta \ssp_{z'}}
\,, 
\tag{\ref{jacOrb}}
\eeq
and the {\stabexp}
\beq
% \mbox{{\stabexp} : }\qquad  
{\Lyap}_c =
 \frac{1}{(2\pi)^d} \int_{\Bcell{B}}\!d \wavenum \,
 \ln \left| \Det \tilde{\jMorb}_c(\wavenum) \right|
\,, 
\tag{\ref{StabExp}} 
\eeq
per unit lattice volume is evaluated over the reciprocal lattice first 
{Brillouin} zone \eqref{d-BrillZ}. 

    \paragraph{Observables.}
    \label{p:observ}
An 
{observable} `\obser' is a function or a set of {\fconf} functions 
$\obser_z=\obser_z[\Xx]$
evaluated on a {\spt} lattice site $z$.   
For a $\lattice_\Bcell{A}$-periodic {\lst} $\Xx_c$, 
\beq 
\mbox{Birkhoff average : }\;
{\obser}_c = 
\frac{1}{\vol_\Bcell{A}}\,\Obser_c
                        %\sum_{z\in\Bcell{A}} \obser_z
    \,,\;
\Obser_c = \sum_{z\in\Bcell{A}} \obser_z 
\,,
\ee{BirkhoffAver}
of observable $\obser$ per lattice site is
given by the Birkhoff sum $\Obser_c$.

    \paragraph{{\DetSum}.}
    \label{p:detSum}
Predictions of a {\dft} are encapsulated in its
\beq
\mbox{{\detSum} : }\; Z(\beta,{z}) \,=\, \sum_c \,t_c
\,,
\ee{detSumAppe}
% \eqref{detSumAppe}, 
the sum over 
all solutions $\Xx_c$ of its  \ELe, each of 
\beq
\mbox{{\lst} weight : }\;
t_c \,=\,    \Big(
         {e}^{\beta\cdot{\obser}_c-{\Lyap}_{c}} \, z
             \Big)^{\vol_c}
\,,
\ee{lstWeight1}
where ${\Lyap}_{c}$ is the {\stabexp} \eqref{StabExp}, $\obser_c$ 
the observable $\obser$ averaged over \lst\ $\Xx_c$, 
$\vol_c$ is the {\Blatt} $\lattice_c$ volume \eqref{lattVolume}, and $z$ is 
a generating function `entropy' variable. 
The array of `sources' $\mathsf{\beta}=\{\beta_{i}\}$ 
facilitates the evaluation of expectation values of sets of
observables $\{\obser_i\}$.
\PC{2025-10-12} {
    Should we emphasize here that due to {\stabexp} Bloch band integral 
    \eqref{StabExp}, {\lst} weights \eqref{lstWeight1} are 
    multiplicative?
    }

    \paragraph{Theory's task} %{\Po\ theory}
    \label{p:heTask} 
is to 
identify, compute and weigh {the totality} of {\primeOrbs} for 
a given field theory. They can be constructed by (i) 
enumerating all {\Blatt}s $\lattice_\Bcell{A}$, and (ii) determining 
{\primeOrbs} for each {\pcell} $\Bcell{A}$.

%%%%%%%%%%%%%%%%%%%%%%%%%%%%%%%%%%%%%%%%%%%%%
\section{Chaotic quantization}
\label{s:chaoticQFT} % was \section{Historical context} \label{s:HillHistory}

This appendix is a brief recap of Beck' chaotic quantization program, what is difference between synchronization 
and {\spt} chaos, and why are we \emph{really} doing this.
		\PCedit{
For historical overviews of sources of {\dft}, see
	appendix~A of \refref{LC21} and
	\HREF{https://arxiv.org/pdf/2503.22972v3\#section*.66}
	{Sect.~XIII.1 {\em What is new?}} of \refref{CL18}.
		}

While for the reaction-diffusion system \refeq{rectDiffPDE} 
(and \NS) the coordinate $\zeit$ is  physical time, in many 
applications, such as Newton descent solution 
searches,\rf{CvitLanCrete02,lanCvit07}
machine learning diffusion models,\rf{Anderson82} 
normalizing flows,\rf{TabVan10} and Parisi-Wu 
stochastic quantization,\rf{ParWu81} the coordinate $\zeit$ is a 
\emph{fictitious} time. 

    \paragraph{Stochastic quantization.}
To explore {regions} of {\statesp} where the probability density 
is concentrated, Parisi and Wu\rf{ParWu81} give a random 
kick to the value of  every lattice site field $\ssp_{z}$, penalize 
departures from $\Xx_c$ by a damping factor $\action'[\Xx]$ (where $\action[\Xx]$ is the action), 
and keep track of a succession of kicks by promoting $\ssp_{z}$ to $\ssp_{z\tau}$, 
where  $\tau$ is a discrete {fictitious} time. This results in the 
Langevin equation of  \eqref{rectDiffPDE} type,
\begin{align}
	\frac{\ssp_{z,\tau+1}-\ssp_{z\tau}}{\Delta\tau}
	= - \frac{\delta\action[\Xx_c]}{\delta\ssp_{z\tau~}} + \eta_{z\tau}
	\,,
	\label{eq:Langevin}
\end{align}
driven by Gaussian noise $\eta_{z\tau}$,
\beq
\langle \eta_{z\tau} \rangle_\eta = 0, \quad
\langle \eta_{z\tau} \eta_{z'\tau'} \rangle_\eta
= 2\,\delta_{zz'} \delta_{\tau\tau'},
\label{eq:Gaussian}
\eeq
where $\langle \cdots \rangle_\eta$ denotes an ensemble average over
the random noise.

The expectation values of field products obtained by the
fictitious time averages over the Langevin trajectories converge to the correlation
functions obtained by the path integral quantization,
\beq
\langle  \ssp_{z_1} \cdots \ssp_{z_k} \rangle
= \lim_{\period{} \to \infty} \frac{1}{\period{}}
\sum_{\tau=\tau_0}^{\tau_0 + \period{}}
\ssp_{z_1\tau} \cdots \ssp_{z_k\tau}
\,,
\label{eq:LangevinAver}
\eeq
as $\period{}\to\infty$. 
This follows from the fact that the {\detSum} %\eqref{ProbConf} 
probability density, $e^{-S}$, is the fixed point of the Fokker-Planck 
equation associated with the Langevin equation \eqref{eq:Langevin}. 

In this context our interest is in learning how to compute {\Hilldet}s for spatially
extended Langevin / Fokker-Planck systems \eqref{rectDifflatt}, \eqref{eq:Langevin}, 
of first order in time 
direction, second or higher in spatial directions, as a preparation to 
applying the {\spt} {\po} theory\rf{CL18,LC21,GudorfThesis} to nonlinear 
systems with a stochastic 
component\rf{conjug_Fred,CviLip12,HenCviLip14}. 

   \paragraph{Chaotic quantization.}

In his 1995 {\em Chaotic quantization of field theories}\rf{Beck95} paper
%\CBlibrary{Beck95}.
(for an overview of the program, see the 2002 monograph\rf{Beck02}),
%{\em Spatio-Temporal Chaos and Vacuum Fluctuations of Quantized Fields}),
%\CBlibrary{Beck02}
\HREF{https://webspace.maths.qmul.ac.uk/c.beck/} {Christian Beck}
constructed a coupled map lattice \eqref{rectDifflatt} of diffusively 
coupled Chebyshev maps, replacing the Parisi-Wu Gaussian noise 
quantization \eqref{eq:Gaussian} by {deterministic} 
chaos. 

Chebyshev maps have the least higher-order correlations among all systems 
conjugated to Bernoulli shifts\rf{HilBec01}, and in that sense exhibit 
the strongest chaotic behavior and  are closest to Gaussian white noise, 
though completely deterministic. 
Beck choose the map $f$
in \eqref{rectDifflatt} to be a Chebyshev polynomial \eqref{UlamMap}
\beq
\ssp_{n,\zeit+1}=T_{N}(\ssp_{n\zeit})
\ee{eq:ChebishevN}
with field confined to interval $\ssp\in [-1,1]$.
\PC{2026-12-08}{
Beck's idea 
was to maximize spacetime chaos by
taking the local, lattice site nonlinearity to be the unimodal Ulam map
 $T_2(\ssp)=2\ssp^2-1$ \eqref{UlamMap},
or a Chebyshev polynomial multi-modal map
\(
T_3(\ssp) = 4\ssp^3 - 3 \ssp
\,,\;\cdots \,,
\)
with $3$ or more letters alphabet, and multi-colored {\mosaic}s.
}
These spatially local, lattice site maps $T_N$ are non-hyperbolic, with $N$-$1$ critical 
points. In  \refrefs{CL18,WWLAFC22} the order $2$ Chebyshev 
$T_2(\ssp)$ is referred to as the $\phi^3$ 
theory.

In pedagogical examples, Beck discretizes one fictitious time, one 
spatial direction, \ie\ a 1+1-dimensional strongly self-interacting 
discrete field theories  over a square {\spt} lattice\rf{Beck02a}. As the 
spatial discretization can be visualized as $N$-body chain evolving in 
fictitious time, Beck calls this a `chaotic string' or 
a `turbulent quantum state'.  He 
defines its stability by the Floquet eigenvalues of the 
forward-in-time, period \period{} Floquet \emph{matrix} over a rectangular 
$\BravCell{\speriod{}}{\period{}}{0}$ \pcell, and diagonalized the space 
direction by a discrete Fourier transform. 

   \paragraph{Stable synchronized states.}
	\label{s:sync} % \refsect{s:sync}.
In his 2002 
%{\em Stable synchronized states of coupled {Tchebyscheff} maps}
paper\,\rf{Dettmann02}
Dettmann focuses on the stable synchronized {\lsts}.
	Synchronized states $\BravCell{1}{\period{}}{0}$ are solutions in which
\(
\ssp_{n\zeit} = \ssp_{\zeit}
\)
is, for given time $\zeit$ the same for all spatial sites $n\zeit$, 
so their {\ELe} act on one-dimensional temporal lattice.
They are the simplest bridge from 1{\dmn} systems to their
2{\dmn} transverse modes, continuous $k$ stability.

Dettmann noted that what makes them \emph{not} 1{D} temporal
lattice systems is their 2{D} spacetime stability. He did not, however,
introduce {\spt} {\jacobianOp}, and our {\stabexp} evaluated over the
first Brillouin zone.

In {\spt} field theory, the focus is on \emph{unstable} {\lsts},
but Dettmann's solutions are closely related
to the unstable ones studied here, and very useful in cross-checking 
our calculations.\rf{Lippolis25}
		\PC{2026-08-20}{
	Beck 
	and Dettmann are thinking forward-in-time, throughout.
They never introduce our
	{\spt} {\jacobianOp}, and our \Hilldet\ evaluated over the Brillouin
	zone; names Bravais, Brillouin are nowhere in the text.
	Numerically, Beck finds stable \lsts,
	such as $\BravCell{\speriod{10}}{\period{2}}{0}$.
	No unstable {\po}s are ever computed.
	
	What we call $\BravCell{1}{\period{}}{0}$, they call `synchronized state'.
	
	[2022-02-22 Predrag]
	Pecora and Carroll\rf{PecCar98}
	{\em Master stability functions for synchronized coupled systems} (1998)
	has been cited 3,200 times. 10\% of its citations have been received in
	the past two years, suggesting that it is currently receiving a lot of
	interest.
	
	A network is {\em completely synchronizable}
	%\index{synchronizable, completely }
	if some open set of initial conditions converges to a completely
	synchronous state. That is, there is a dynamically stable, completely
	synchronous state.

Complete synchronization refers to the {\it existence} of completely
	synchronous solutions, while complete synchronizability refers to the
	ability of the network to achieve a {\it stable} completely synchronous
	state\rf{PecCar98}. %\citep{pecoraMSF}.
	
}
The crucial advance of {\spt} {\dft} is the discovery that the correct
notion of stability is given by the infinite {\Blatt}  {\stabexp} that we
evaluate in this paper.

    \paragraph{Lattice QED.}
\label{s:latticeQED}
An illustration is afforded the 2021-2025 Kitano, Takaura, and 
Hashimoto,\rf{KiTaHa21}
application of stochastic quantization of Euclidean lattice QED to 
evaluation of the anomalous magnetic moment 
of the electron. 
The multi-component photon field $A^\mu_z$ on lattice site $z$ is 
promoted to $A^\mu_{z\tau}$ governed by a multi-component version of 
Langevin equation \eqref{eq:Langevin}, and the expectation value of the 
observable corresponding to the anomalous magnetic moment is obtained by 
numerical averaging, without any Feynman diagrams, to a surprisingly good 
accuracy.\rf{Kitano24}

%%%%%%%%%%%%%%%%%%%%%%%%%%%%%%%%%%%%%%%%%%%%%
\section{Derivation of~\refeq{MandS}}
\label{s:app2x2}

  \PC{2026-11-18}{
	This appears to be a rederivation of Xuanqi's
	% Domenico's \refappe{s:app2x2},
	and Bountis	\refeq{Bount81eq2.18b}.
	% though it has been in my Field Theory and ChaosBook booklets for many decades.
}
\PC{2026-08-20}{
	Bountis and Hellemann\rf{Bount81}  $H(0)$ is the {\pcell} {\jacobianOrb}
	on 1{D} temporal lattice.
	The stability criterion they got is
	\beq
	\left| 2 + \Det H(0) \right|
	\begin{cases}
		< 2       & \quad \text{stable or "elliptic",} \\
		> 2       & \quad \text{unstable or "hyperbolic",}\\
		= 2       & \quad \text{marginally (un)stable, "parabolic".}\\
	\end{cases}
	\ee{Bount81eq2.18b}
}

\begin{widetext}

Let us begin with the matrix
\begin{equation}
  \mathbf{M}(a,k_2) = M+e^{ik_2}I_L = 
    \begin{pmatrix}
    -\diag_0 + e^{ik_2} & -\frac{a}{2} & 0 & 0 & \dots & -\frac{a}{2} \\ 
    -\frac{a}{2} & -\diag_1 + e^{ik_2} & -\frac{a}{2} & 0 \\
    0 & -\frac{a}{2} & -\diag_2 + e^{ik_2} & -\frac{a}{2} \\
    0 & 0 & -\frac{a}{2} & -\diag_{l} + e^{ik_2} \\
    \vdots &  &  &  & \ddots
    \\
    -\frac{a}{2}
    \end{pmatrix}
\,.
\label{NonSBlockK}
\end{equation}

\end{widetext}
This is a tri-diagonal matrix with corners. Its determinant is best expanded by means of Leibniz's formula
\beq
\det \mathbf{M}(a,k_2) = \sum_{\sigma\in P_L}\mathrm{sgn} (\sigma)\prod_{n=1}^L \mathbf{M}_{n,\sigma(n)}
\,,
\label{Leib}
\eeq
where $P_L$ are all possible permutations that associate a column $\sigma(n)$ to a row $n$ for all rows from $1$ to $L$.
Observing the matrix~\refeq{NonSBlockK}, we can infer that each product of the sum in~\refeq{Leib} is nonzero only if 
$\sigma(n)=\{n-1,n,n+1\}$, or, at the corners, $\sigma(1)=L$ or $\sigma(L)=1$. We can then distinguish three types of 
permutations. \begin{enumerate}
\item Permutations that do not involve the two corner elements: in that case, those can be ignored and the 
corresponding contribution to $\det \mathbf{M}(a,k_2)$ is the determinant of the $L\times L$ tridiagonal matrix, which
we denote by the continuant $K_L$.
\item Permutations that involve both corner entries, so that $\sigma(1)=L$ and $\sigma(L)=1$: in that case the corner entries 
contribute $(a^2/4)$ times a $(-1)$ coming from the  transposition of the permutation, times
 the determinant of the inner $(L-2)\times(L-2)$ tridiagonal matrix whose diagonal entries go 
from $-\diag_1 + e^{ik_2}$ to $-\diag_{L-2} + e^{ik_2}$, which is again a continuant $K_{1,L-2}$, so that the overall contribution to
 $\det \mathbf{M}(a,k_2)$ is   $-(a^2/4)K_{1,L-2}$.
\item Permutations that only use one of the corner entries, either $i)$ $\sigma(1)=L\implies\sigma(L)=L-1\implies\sigma(L-1)=L-2\,...$,
so that the resulting contribution is $(-1)^{L-1}$ (sign of the permutation) times $(-a/2)^L$,  or $ii)$  
$\sigma(L)=1\implies\sigma(1)=2\implies\sigma(2)=3\,...$,
so that the resulting contribution is again $(-1)^{L-1}$ (sign of the permutation) times $(-a/2)^L$. The overall contribution 
to  $\det \mathbf{M}(a,k_2)$  is thus $2(-1)^{L-1}(-a/2)^L$. 
\end{enumerate}
So far we have
\beq
\det \mathbf{M}(a,k_2) = K_L -\frac{a^2}{4}K_{1,L-2} + 2(-1)^{L-1}\left(-\frac{a}{2}\right)^L
\,.
\label{detMK}
\eeq 
Define the matrix
\begin{equation}
S_n = \begin{pmatrix}
-\diag_n + e^{ik_2} & -\frac{a^2}{4} \\
1 & 0
\end{pmatrix}
\,.
\end{equation} 
We claim that 
\begin{equation}
S = S_{L-1}S_{L-2}\cdot\cdot\cdot S_1S_0
\label{Sprod}
\end{equation}
is also equal to
\begin{equation}
S = \begin{pmatrix}
K_L & -\frac{a^2}{4}K_{1,L-1} \\
K_{0,L-2} & -\frac{a^2}{4}K_{1,L-2} 
\end{pmatrix}
\,,
\label{Scont}
\end{equation} 
where $K_L$ is the determinant of the full tridiagonal matrix without corner entries (indices run from 0 to $L-1$),
and we denote by $K_{i,j}$ the continuant of  the tridiagonal matrix that begins with
the diagonal entry $-\diag_i + e^{ik_2}$ and ends with the one $-\diag_j + e^{ik_2}$. 

Let us prove that~\refeq{Sprod} equals~\refeq{Scont} by induction. 
\begin{enumerate}
\item Let $L=1$. In that case $S=S_0$, while~\refeq{Scont} reads
\begin{equation}
S = \begin{pmatrix}
-\diag_0 + e^{ik_2} & -\frac{a^2}{4} \\
1 & 0
\end{pmatrix}
\,,
\end{equation} 
since, by definition, $K_{i,i-1}=1$, and $K_{i,i-2}=0$. Then the identity between~\refeq{Sprod} 
and~\refeq{Scont} is realized.
\item Now assume~\refeq{Scont} for some $L$, and compute $S$ for $L+1$ as
\begin{widetext}
 \begin{eqnarray}
\nonumber
S &=& \begin{pmatrix}
-\diag_L + e^{ik_2} & -\frac{a^2}{4} \\
1 & 0
\end{pmatrix}
\,
 \begin{pmatrix}
K_L & -\frac{a^2}{4}K_{1,L-1} \\
K_{0,L-2} & -\frac{a^2}{4}K_{1,L-2} 
\end{pmatrix} \\ &=&
\begin{pmatrix}
(-\diag_L + e^{ik_2})K_L -\frac{a^2}{4}K_{0,L-2}  &  (-\diag_L + e^{ik_2})\left(-\frac{a^2}{4}\right)K_{1,L-1} +\frac{a^4}{16}K_{1,L-2} \\
K_L & -\frac{a^2}{4}K_{1,L-1} 
\end{pmatrix}
= \begin{pmatrix}
K_{L+1} & -\frac{a^2}{4}K_{1,L} \\
K_{0,L-1} & -\frac{a^2}{4}K_{1,L-1} 
\end{pmatrix}
\,,
\end{eqnarray} 
\end{widetext}
\end{enumerate} 
where we have used the continuants recursion relation
\beq
K_{i,j} = (-\diag_j + e^{ik_2})K_{i,j-1} -\frac{a^2}{4}K_{i,j-2}
\,, \hspace{1cm} j\geq i
\eeq
valid for the matrix~\eqref{NonSBlockK}. Now recall~\refeq{detMK} for the determinant
of $\mathbf{M}(a,k)$, and recognize the trace of $S$ in the first two terms. That means
\begin{equation}
\det(M + e^{i k_2}I_L) =    \tr S + 2(-1)^{L+1}\left(-\frac{a}{2}\right)^L
\,.
\tag{\ref{MandS}}
\end{equation}
%%%%%%%%%%%%%%%%%%%%%%%%%%%%%%%%%%%%%%%%%%%%%%%%%%%%%%%%

%%%%%%%%%%%%%%%%%%%%%%%%%%%%%%%%%%%%%%%%%%%%%%%%%%%%%%
% \input{../spatiotemp/tables/LxTsmuSq}
%%%%%%%%%%%%%%%%%%%%%%%%%%%%%%%%%%%%%%%%%%%%%%%%%%%%%%
% 2020-06-09 HL siminos/mathematica/PrimeSolutions.nb
%            Edited the tables of numbers of prime solutions
% Predrag 2020-02-23    called by blogCats.tex and LiChCv26.tex
% Predrag 2023-04-25 converted \reftab{tab:LxTs} to \mu^2=(2s-4) parameterization
% Predrag 2025-03-27 in LiChCv26 removed $\Dn{4}$ point-group orbits
%            those are still in \reftab{tab:LxTsmuSqR}.

%%%%%commented out the following%%%%%%%%%%%
    \color{black}
%%%%%%%%end of comment%%%%%%%%%%%%%%

%%%%%%%%%%%%%%%%%%%%%%%%%%%%%%%%%%%%%%%%%%%
\section*{References}
\bibliography{../../bibtex/siminos}

%aipnum4-2.bst 2019-01-14 (MD) hand-edited version of apsrev4-1.bst
\begin{thebibliography}{71}%
\makeatletter
\providecommand \@ifxundefined [1]{%
 \@ifx{#1\undefined}
}%
\providecommand \@ifnum [1]{%
 \ifnum #1\expandafter \@firstoftwo
 \else \expandafter \@secondoftwo
 \fi
}%
\providecommand \@ifx [1]{%
 \ifx #1\expandafter \@firstoftwo
 \else \expandafter \@secondoftwo
 \fi
}%
\providecommand \natexlab [1]{#1}%
\providecommand \enquote  [1]{``#1''}%
\providecommand \bibnamefont  [1]{#1}%
\providecommand \bibfnamefont [1]{#1}%
\providecommand \citenamefont [1]{#1}%
\providecommand \href@noop [0]{\@secondoftwo}%
\providecommand \href [0]{\begingroup \@sanitize@url \@href}%
\providecommand \@href[1]{\@@startlink{#1}\@@href}%
\providecommand \@@href[1]{\endgroup#1\@@endlink}%
\providecommand \@sanitize@url [0]{\catcode `\\12\catcode `\$12\catcode
  `\&12\catcode `\#12\catcode `\^12\catcode `\_12\catcode `\%12\relax}%
\providecommand \@@startlink[1]{}%
\providecommand \@@endlink[0]{}%
\providecommand \url  [0]{\begingroup\@sanitize@url \@url }%
\providecommand \@url [1]{\endgroup\@href {#1}{\urlprefix }}%
\providecommand \urlprefix  [0]{URL }%
\providecommand \Eprint [0]{\href }%
\providecommand \doibase [0]{https://doi.org/}%
\providecommand \selectlanguage [0]{\@gobble}%
\providecommand \bibinfo  [0]{\@secondoftwo}%
\providecommand \bibfield  [0]{\@secondoftwo}%
\providecommand \translation [1]{[#1]}%
\providecommand \BibitemOpen [0]{}%
\providecommand \bibitemStop [0]{}%
\providecommand \bibitemNoStop [0]{.\EOS\space}%
\providecommand \EOS [0]{\spacefactor3000\relax}%
\providecommand \BibitemShut  [1]{\csname bibitem#1\endcsname}%
\let\auto@bib@innerbib\@empty
%</preamble>
\bibitem [{\citenamefont {Metropolis}\ \emph {et~al.}(1953)\citenamefont
  {Metropolis}, \citenamefont {Rosenbluth}, \citenamefont {Rosenbluth},
  \citenamefont {Teller},\ and\ \citenamefont {Teller}}]{MRRTT53}%
  \BibitemOpen
  \bibfield  {author} {\bibinfo {author} {\bibfnamefont {N.}~\bibnamefont
  {Metropolis}}, \bibinfo {author} {\bibfnamefont {A.~W.}\ \bibnamefont
  {Rosenbluth}}, \bibinfo {author} {\bibfnamefont {M.~N.}\ \bibnamefont
  {Rosenbluth}}, \bibinfo {author} {\bibfnamefont {A.~H.}\ \bibnamefont
  {Teller}},\ and\ \bibinfo {author} {\bibfnamefont {E.}~\bibnamefont
  {Teller}},\ }\bibfield  {title} {\enquote {\bibinfo {title} {Equation of
  state calculations by fast computing machines},}\ }\href
  {https://doi.org/10.1063/1.1699114} {\bibfield  {journal} {\bibinfo
  {journal} {J. Chem. Phys.}\ }\textbf {\bibinfo {volume} {21}},\ \bibinfo
  {pages} {1087--1092} (\bibinfo {year} {1953})}\BibitemShut {NoStop}%
\bibitem [{\citenamefont {Liang}\ and\ \citenamefont
  {Cvitanovi{\'c}}(2022)}]{LC21}%
  \BibitemOpen
  \bibfield  {author} {\bibinfo {author} {\bibfnamefont {H.}~\bibnamefont
  {Liang}}\ and\ \bibinfo {author} {\bibfnamefont {P.}~\bibnamefont
  {Cvitanovi{\'c}}},\ }\bibfield  {title} {\enquote {\bibinfo {title} {A
  chaotic lattice field theory in one dimension},}\ }\href
  {https://doi.org/10.1088/1751-8121/ac76f8} {\bibfield  {journal} {\bibinfo
  {journal} {J. Phys. A}\ }\textbf {\bibinfo {volume} {55}},\ \bibinfo {pages}
  {304002} (\bibinfo {year} {2022})}\BibitemShut {NoStop}%
\bibitem [{\citenamefont {Cvitanovi{\'c}}\ and\ \citenamefont
  {Liang}(2026)}]{CL18}%
  \BibitemOpen
  \bibfield  {author} {\bibinfo {author} {\bibfnamefont {P.}~\bibnamefont
  {Cvitanovi{\'c}}}\ and\ \bibinfo {author} {\bibfnamefont {H.}~\bibnamefont
  {Liang}},\ }\bibfield  {title} {\enquote {\bibinfo {title} {A chaotic lattice
  field theory in two dimensions},}\ }\href {https://doi.org/10.1063/5.0273642}
  {\bibfield  {journal} {\bibinfo  {journal} {Chaos}\ }\textbf {\bibinfo
  {volume} {36}},\ \bibinfo {pages} {023130} (\bibinfo {year}
  {2026})}\BibitemShut {NoStop}%
\bibitem [{\citenamefont {Euler}(1783)}]{Euler1783}%
  \BibitemOpen
  \bibfield  {author} {\bibinfo {author} {\bibfnamefont {L.}~\bibnamefont
  {Euler}},\ }\bibfield  {title} {\enquote {\bibinfo {title} {On the remarkable
  properties of the pentagonal numbers},}\ }\href
  {https://arxiv.org/abs/math/0505373} {\bibfield  {journal} {\bibinfo
  {journal} {Acta Academiae Scientarum Imperialis Petropolitinae}\ }\textbf
  {\bibinfo {volume} {4}},\ \bibinfo {pages} {56--75} (\bibinfo {year}
  {1783})}\BibitemShut {NoStop}%
\bibitem [{\citenamefont {Bell}(2005)}]{Bell05}%
  \BibitemOpen
  \bibfield  {author} {\bibinfo {author} {\bibfnamefont {J.}~\bibnamefont
  {Bell}},\ }\href {https://arxiv.org/abs/math/0510054} {\enquote {\bibinfo
  {title} {Euler and the pentagonal number theorem},}\ } (\bibinfo {year}
  {2005})\BibitemShut {NoStop}%
\bibitem [{\citenamefont {Patterson}(1988)}]{Patterson88}%
  \BibitemOpen
  \bibfield  {author} {\bibinfo {author} {\bibfnamefont {S.~J.}\ \bibnamefont
  {Patterson}},\ }\href {https://doi.org/10.1017/cbo9780511623707} {\emph
  {\bibinfo {title} {An introduction to the theory of the {Riemann}
  {Zeta-Function}}}}\ (\bibinfo  {publisher} {Cambridge Univ. Press},\ \bibinfo
  {year} {1988})\BibitemShut {NoStop}%
\bibitem [{\citenamefont {Gaspard}\ and\ \citenamefont
  {Rice}(1989)}]{GaspRice89a}%
  \BibitemOpen
  \bibfield  {author} {\bibinfo {author} {\bibfnamefont {P.}~\bibnamefont
  {Gaspard}}\ and\ \bibinfo {author} {\bibfnamefont {S.~A.}\ \bibnamefont
  {Rice}},\ }\bibfield  {title} {\enquote {\bibinfo {title} {Scattering from a
  classically chaotic repellor},}\ }\href {https://doi.org/10.1063/1.456017}
  {\bibfield  {journal} {\bibinfo  {journal} {J. Chem. Phys.}\ }\textbf
  {\bibinfo {volume} {90}},\ \bibinfo {pages} {2225--2241} (\bibinfo {year}
  {1989})}\BibitemShut {NoStop}%
\bibitem [{\citenamefont {Gutzwiller}(1990)}]{gutbook}%
  \BibitemOpen
  \bibfield  {author} {\bibinfo {author} {\bibfnamefont {M.~C.}\ \bibnamefont
  {Gutzwiller}},\ }\href@noop {} {\emph {\bibinfo {title} {{Chaos in Classical
  and Quantum Mechanics}}}}\ (\bibinfo  {publisher} {Springer},\ \bibinfo
  {address} {New York},\ \bibinfo {year} {1990})\BibitemShut {NoStop}%
\bibitem [{\citenamefont {Ruelle}(2004)}]{ruelle}%
  \BibitemOpen
  \bibfield  {author} {\bibinfo {author} {\bibfnamefont {D.}~\bibnamefont
  {Ruelle}},\ }\href {https://doi.org/10.1017/cbo9780511617546} {\emph
  {\bibinfo {title} {{Thermodynamic Formalism: The Mathematical Structure of
  Equilibrium Statistical Mechanics}}}},\ \bibinfo {edition} {2nd}\ ed.\
  (\bibinfo  {publisher} {Cambridge Univ. Press},\ \bibinfo {address}
  {Cambridge},\ \bibinfo {year} {2004})\BibitemShut {NoStop}%
\bibitem [{\citenamefont {Cvitanovi{\'c}}\ \emph {et~al.}(2026)\citenamefont
  {Cvitanovi{\'c}}, \citenamefont {Artuso}, \citenamefont {Mainieri},
  \citenamefont {Tanner},\ and\ \citenamefont {Vattay}}]{ChaosBook}%
  \BibitemOpen
  \bibfield  {author} {\bibinfo {author} {\bibfnamefont {P.}~\bibnamefont
  {Cvitanovi{\'c}}}, \bibinfo {author} {\bibfnamefont {R.}~\bibnamefont
  {Artuso}}, \bibinfo {author} {\bibfnamefont {R.}~\bibnamefont {Mainieri}},
  \bibinfo {author} {\bibfnamefont {G.}~\bibnamefont {Tanner}},\ and\ \bibinfo
  {author} {\bibfnamefont {G.}~\bibnamefont {Vattay}},\ }\href
  {https://ChaosBook.org/} {\emph {\bibinfo {title} {{Chaos: Classical and
  Quantum}}}}\ (\bibinfo  {publisher} {Niels Bohr Inst.},\ \bibinfo {address}
  {Copenhagen},\ \bibinfo {year} {2026})\BibitemShut {NoStop}%
\bibitem [{\citenamefont {Williams}\ \emph {et~al.}(2025)\citenamefont
  {Williams}, \citenamefont {Wang}, \citenamefont {Liang},\ and\ \citenamefont
  {Cvitanovi{\'c}}}]{WWLAFC22}%
  \BibitemOpen
  \bibfield  {author} {\bibinfo {author} {\bibfnamefont {S.~D.~V.}\
  \bibnamefont {Williams}}, \bibinfo {author} {\bibfnamefont {X.}~\bibnamefont
  {Wang}}, \bibinfo {author} {\bibfnamefont {H.}~\bibnamefont {Liang}},\ and\
  \bibinfo {author} {\bibfnamefont {P.}~\bibnamefont {Cvitanovi{\'c}}},\ }\href
  {https://ChaosBook.org/overheads/spatiotemporal/} {\enquote {\bibinfo {title}
  {Nonlinear chaotic lattice field theory},}\ } (\bibinfo {year} {2025}),\
  \bibinfo {note} {in preparation}\BibitemShut {NoStop}%
\bibitem [{\citenamefont {Beck}(1995)}]{Beck95}%
  \BibitemOpen
  \bibfield  {author} {\bibinfo {author} {\bibfnamefont {C.}~\bibnamefont
  {Beck}},\ }\bibfield  {title} {\enquote {\bibinfo {title} {Chaotic
  quantization of field theories},}\ }\href
  {https://doi.org/10.1088/0951-7715/8/3/008} {\bibfield  {journal} {\bibinfo
  {journal} {Nonlinearity}\ }\textbf {\bibinfo {volume} {8}},\ \bibinfo {pages}
  {423--441} (\bibinfo {year} {1995})}\BibitemShut {NoStop}%
\bibitem [{\citenamefont {Beck}(2002{\natexlab{a}})}]{Beck02}%
  \BibitemOpen
  \bibfield  {author} {\bibinfo {author} {\bibfnamefont {C.}~\bibnamefont
  {Beck}},\ }\href {https://doi.org/10.1142/9789812778239} {\emph {\bibinfo
  {title} {{Spatio-Temporal Chaos and Vacuum Fluctuations of Quantized
  Fields}}}}\ (\bibinfo  {publisher} {World Scientific},\ \bibinfo {address}
  {Singapore},\ \bibinfo {year} {2002})\BibitemShut {NoStop}%
\bibitem [{\citenamefont {Dettmann}(2002)}]{Dettmann02}%
  \BibitemOpen
  \bibfield  {author} {\bibinfo {author} {\bibfnamefont {C.~P.}\ \bibnamefont
  {Dettmann}},\ }\bibfield  {title} {\enquote {\bibinfo {title} {Stable
  synchronised states of coupled {Tchebyscheff} maps},}\ }\href
  {https://doi.org/10.1016/s0167-2789(02)00624-3} {\bibfield  {journal}
  {\bibinfo  {journal} {Physica D}\ }\textbf {\bibinfo {volume} {172}},\
  \bibinfo {pages} {88--102} (\bibinfo {year} {2002})}\BibitemShut {NoStop}%
\bibitem [{\citenamefont {Burgers}(1940)}]{Burgers40}%
  \BibitemOpen
  \bibfield  {author} {\bibinfo {author} {\bibfnamefont {J.~M.}\ \bibnamefont
  {Burgers}},\ }\bibfield  {title} {\enquote {\bibinfo {title} {Application of
  a model system to illustrate some points of the statistical theory of free
  turbulence},}\ }\href {https://dwc.knaw.nl/DL/publications/PU00017383.pdf}
  {\bibfield  {journal} {\bibinfo  {journal} {Proc. Acad. Sci. Amsterdam}\
  }\textbf {\bibinfo {volume} {43}},\ \bibinfo {pages} {2--12} (\bibinfo {year}
  {1940})}\BibitemShut {NoStop}%
\bibitem [{\citenamefont {Hopf}(1950)}]{hopf50}%
  \BibitemOpen
  \bibfield  {author} {\bibinfo {author} {\bibfnamefont {E.}~\bibnamefont
  {Hopf}},\ }\bibfield  {title} {\enquote {\bibinfo {title} {The partial
  differential equation {$u_t + uu_x = u_{xx}$}},}\ }\href
  {https://doi.org/10.1002/cpa.3160030302} {\bibfield  {journal} {\bibinfo
  {journal} {Commun. Pure Appl. Math.}\ }\textbf {\bibinfo {volume} {3}},\
  \bibinfo {pages} {201--230} (\bibinfo {year} {1950})}\BibitemShut {NoStop}%
\bibitem [{\citenamefont {Kuramoto}(1978)}]{kuturb78}%
  \BibitemOpen
  \bibfield  {author} {\bibinfo {author} {\bibfnamefont {Y.}~\bibnamefont
  {Kuramoto}},\ }\bibfield  {title} {\enquote {\bibinfo {title}
  {Diffusion-induced chaos in reaction systems},}\ }\href
  {https://doi.org/10.1143/ptps.64.346} {\bibfield  {journal} {\bibinfo
  {journal} {Suppl. Progr. Theor. Phys.}\ }\textbf {\bibinfo {volume} {64}},\
  \bibinfo {pages} {346--367} (\bibinfo {year} {1978})}\BibitemShut {NoStop}%
\bibitem [{\citenamefont {Sivashinsky}(1977)}]{siv}%
  \BibitemOpen
  \bibfield  {author} {\bibinfo {author} {\bibfnamefont {G.~I.}\ \bibnamefont
  {Sivashinsky}},\ }\bibfield  {title} {\enquote {\bibinfo {title} {Nonlinear
  analysis of hydrodynamical instability in laminar flames - {I}. {D}erivation
  of basic equations},}\ }\href {https://doi.org/10.1016/0094-5765(77)90096-0}
  {\bibfield  {journal} {\bibinfo  {journal} {Acta Astronaut.}\ }\textbf
  {\bibinfo {volume} {4}},\ \bibinfo {pages} {1177--1206} (\bibinfo {year}
  {1977})}\BibitemShut {NoStop}%
\bibitem [{\citenamefont {Christiansen}, \citenamefont {Cvitanovi{\'c}},\ and\
  \citenamefont {Putkaradze}(1997)}]{Christiansen96}%
  \BibitemOpen
  \bibfield  {author} {\bibinfo {author} {\bibfnamefont {F.}~\bibnamefont
  {Christiansen}}, \bibinfo {author} {\bibfnamefont {P.}~\bibnamefont
  {Cvitanovi{\'c}}},\ and\ \bibinfo {author} {\bibfnamefont {V.}~\bibnamefont
  {Putkaradze}},\ }\bibfield  {title} {\enquote {\bibinfo {title} {Hopf's last
  hope: {Spatiotemporal} chaos in terms of unstable recurrent patterns},}\
  }\href {https://doi.org/10.1088/0951-7715/10/1/004} {\bibfield  {journal}
  {\bibinfo  {journal} {Nonlinearity}\ }\textbf {\bibinfo {volume} {10}},\
  \bibinfo {pages} {55--70} (\bibinfo {year} {1997})}\BibitemShut {NoStop}%
\bibitem [{\citenamefont {Cvitanovi{\'c}}, \citenamefont {Davidchack},\ and\
  \citenamefont {Siminos}(2010)}]{SCD07}%
  \BibitemOpen
  \bibfield  {author} {\bibinfo {author} {\bibfnamefont {P.}~\bibnamefont
  {Cvitanovi{\'c}}}, \bibinfo {author} {\bibfnamefont {R.~L.}\ \bibnamefont
  {Davidchack}},\ and\ \bibinfo {author} {\bibfnamefont {E.}~\bibnamefont
  {Siminos}},\ }\bibfield  {title} {\enquote {\bibinfo {title} {On the state
  space geometry of the {Kuramoto-Sivashinsky} flow in a periodic domain},}\
  }\href {https://doi.org/10.1137/070705623} {\bibfield  {journal} {\bibinfo
  {journal} {SIAM J. Appl. Dyn. Syst.}\ }\textbf {\bibinfo {volume} {9}},\
  \bibinfo {pages} {1--33} (\bibinfo {year} {2010})}\BibitemShut {NoStop}%
\bibitem [{\citenamefont {Ding}\ \emph {et~al.}(2016)\citenamefont {Ding},
  \citenamefont {Chat{\'e}}, \citenamefont {Cvitanovi\'c}, \citenamefont
  {Siminos},\ and\ \citenamefont {Takeuchi}}]{DCTSCD14}%
  \BibitemOpen
  \bibfield  {author} {\bibinfo {author} {\bibfnamefont {X.}~\bibnamefont
  {Ding}}, \bibinfo {author} {\bibfnamefont {H.}~\bibnamefont {Chat{\'e}}},
  \bibinfo {author} {\bibfnamefont {P.}~\bibnamefont {Cvitanovi\'c}}, \bibinfo
  {author} {\bibfnamefont {E.}~\bibnamefont {Siminos}},\ and\ \bibinfo {author}
  {\bibfnamefont {K.~A.}\ \bibnamefont {Takeuchi}},\ }\bibfield  {title}
  {\enquote {\bibinfo {title} {Estimating the dimension of the inertial
  manifold from unstable periodic orbits},}\ }\href
  {https://doi.org/10.1103/PhysRevLett.117.024101} {\bibfield  {journal}
  {\bibinfo  {journal} {Phys. Rev. Lett.}\ }\textbf {\bibinfo {volume} {117}},\
  \bibinfo {pages} {024101} (\bibinfo {year} {2016})}\BibitemShut {NoStop}%
\bibitem [{\citenamefont {Gudorf}(2020)}]{GudorfThesis}%
  \BibitemOpen
  \bibfield  {author} {\bibinfo {author} {\bibfnamefont {M.~N.}\ \bibnamefont
  {Gudorf}},\ }\emph {\bibinfo {title} {{Spatiotemporal Tiling of the
  Kuramoto-Sivashinsky Equation}}},\ \href
  {https://ChaosBook.org/projects/theses.html} {Ph.D. thesis},\ \bibinfo
  {school} {School of Physics, Georgia Inst. of Technology}, \bibinfo {address}
  {Atlanta} (\bibinfo {year} {2020})\BibitemShut {NoStop}%
\bibitem [{\citenamefont {Gudorf}(2021)}]{orbithunter}%
  \BibitemOpen
  \bibfield  {author} {\bibinfo {author} {\bibfnamefont {M.~N.}\ \bibnamefont
  {Gudorf}},\ }\href {https://orbithunter.readthedocs.io} {\enquote {\bibinfo
  {title} {{Orbithunter: Framework for Nonlinear Dynamics and Chaos}},}\
  }\bibinfo {type} {Tech. Rep.}\ (\bibinfo  {institution} {School of Physics,
  Georgia Inst. of Technology},\ \bibinfo {year} {2021})\BibitemShut {NoStop}%
\bibitem [{\citenamefont {Williams}, \citenamefont {Gudorf},\ and\
  \citenamefont {Orlov}(2025)}]{WiGuOr25}%
  \BibitemOpen
  \bibfield  {author} {\bibinfo {author} {\bibfnamefont {S.~D.~V.}\
  \bibnamefont {Williams}}, \bibinfo {author} {\bibfnamefont {M.~N.}\
  \bibnamefont {Gudorf}},\ and\ \bibinfo {author} {\bibfnamefont {D.~M.}\
  \bibnamefont {Orlov}},\ }\bibfield  {title} {\enquote {\bibinfo {title}
  {Understanding plasma turbulence through exact coherent structures},}\ }\href
  {https://doi.org/10.1063/5.0282368} {\bibfield  {journal} {\bibinfo
  {journal} {Physics of Plasmas}\ }\textbf {\bibinfo {volume} {32}},\ \bibinfo
  {pages} {092302} (\bibinfo {year} {2025})}\BibitemShut {NoStop}%
\bibitem [{\citenamefont {Gibson}, \citenamefont {Halcrow},\ and\ \citenamefont
  {Cvitanovi{\'c}}(2008)}]{GHCW07}%
  \BibitemOpen
  \bibfield  {author} {\bibinfo {author} {\bibfnamefont {J.~F.}\ \bibnamefont
  {Gibson}}, \bibinfo {author} {\bibfnamefont {J.}~\bibnamefont {Halcrow}},\
  and\ \bibinfo {author} {\bibfnamefont {P.}~\bibnamefont {Cvitanovi{\'c}}},\
  }\bibfield  {title} {\enquote {\bibinfo {title} {Visualizing the geometry of
  state-space in plane {Couette} flow},}\ }\href
  {https://doi.org/10.1017/S002211200800267X} {\bibfield  {journal} {\bibinfo
  {journal} {J. Fluid Mech.}\ }\textbf {\bibinfo {volume} {611}},\ \bibinfo
  {pages} {107--130} (\bibinfo {year} {2008})}\BibitemShut {NoStop}%
\bibitem [{\citenamefont {Viswanath}(2007)}]{Visw07b}%
  \BibitemOpen
  \bibfield  {author} {\bibinfo {author} {\bibfnamefont {D.}~\bibnamefont
  {Viswanath}},\ }\bibfield  {title} {\enquote {\bibinfo {title} {Recurrent
  motions within plane {Couette} turbulence},}\ }\href
  {https://doi.org/10.1017/S0022112007005459} {\bibfield  {journal} {\bibinfo
  {journal} {J. Fluid Mech.}\ }\textbf {\bibinfo {volume} {580}},\ \bibinfo
  {pages} {339--358} (\bibinfo {year} {2007})}\BibitemShut {NoStop}%
\bibitem [{\citenamefont {Cvitanovi{\'c}}(2013)}]{focusPOT}%
  \BibitemOpen
  \bibfield  {author} {\bibinfo {author} {\bibfnamefont {P.}~\bibnamefont
  {Cvitanovi{\'c}}},\ }\bibfield  {title} {\enquote {\bibinfo {title}
  {Recurrent flows: {The} clockwork behind turbulence},}\ }\href
  {https://doi.org/10.1017/jfm.2013.198} {\bibfield  {journal} {\bibinfo
  {journal} {J. Fluid Mech. Focus Fluids}\ }\textbf {\bibinfo {volume} {726}},\
  \bibinfo {pages} {1--4} (\bibinfo {year} {2013})}\BibitemShut {NoStop}%
\bibitem [{\citenamefont {Lippolis}(2026)}]{Lippolis25}%
  \BibitemOpen
  \bibfield  {author} {\bibinfo {author} {\bibfnamefont {D.}~\bibnamefont
  {Lippolis}},\ }\bibfield  {title} {\enquote {\bibinfo {title} {Spatiotemporal
  stability of synchronized coupled map lattice states},}\ }\href
  {https://doi.org/10.1016/j.physd.2026.135148} {\bibfield  {journal} {\bibinfo
   {journal} {Physica D}\ }\textbf {\bibinfo {volume} {489}},\ \bibinfo {pages}
  {135148} (\bibinfo {year} {2026})}\BibitemShut {NoStop}%
\bibitem [{\citenamefont {Kaneko}(1983)}]{Kaneko83}%
  \BibitemOpen
  \bibfield  {author} {\bibinfo {author} {\bibfnamefont {K.}~\bibnamefont
  {Kaneko}},\ }\bibfield  {title} {\enquote {\bibinfo {title} {Transition from
  torus to chaos accompanied by frequency lockings with symmetry breaking: {In}
  connection with the coupled-logistic map},}\ }\href
  {https://doi.org/10.1143/PTP.69.1427} {\bibfield  {journal} {\bibinfo
  {journal} {Prog. Theor. Phys.}\ }\textbf {\bibinfo {volume} {69}},\ \bibinfo
  {pages} {1427--1442} (\bibinfo {year} {1983})}\BibitemShut {NoStop}%
\bibitem [{\citenamefont {Kaneko}(1984)}]{Kaneko84}%
  \BibitemOpen
  \bibfield  {author} {\bibinfo {author} {\bibfnamefont {K.}~\bibnamefont
  {Kaneko}},\ }\bibfield  {title} {\enquote {\bibinfo {title} {Period-doubling
  of kink-antikink patterns, quasiperiodicity in antiferro-like structures and
  spatial intermittency in coupled logistic lattice: {Towards} a prelude of a
  ``field theory of chaos''},}\ }\href {https://doi.org/10.1143/PTP.72.480}
  {\bibfield  {journal} {\bibinfo  {journal} {Prog. Theor. Phys.}\ }\textbf
  {\bibinfo {volume} {72}},\ \bibinfo {pages} {480--486} (\bibinfo {year}
  {1984})}\BibitemShut {NoStop}%
\bibitem [{\citenamefont {Groote}\ and\ \citenamefont {Beck}(2006)}]{GroBec06}%
  \BibitemOpen
  \bibfield  {author} {\bibinfo {author} {\bibfnamefont {S.}~\bibnamefont
  {Groote}}\ and\ \bibinfo {author} {\bibfnamefont {C.}~\bibnamefont {Beck}},\
  }\bibfield  {title} {\enquote {\bibinfo {title} {Scaling behavior of
  nonhyperbolic coupled map lattices},}\ }\href
  {https://doi.org/10.1103/physreve.74.046216} {\bibfield  {journal} {\bibinfo
  {journal} {Phys. Rev. E}\ }\textbf {\bibinfo {volume} {74}},\ \bibinfo
  {pages} {046216} (\bibinfo {year} {2006})}\BibitemShut {NoStop}%
\bibitem [{\citenamefont {Cvitanovi{\'c}}(1983)}]{FieldThe}%
  \BibitemOpen
  \bibfield  {author} {\bibinfo {author} {\bibfnamefont {P.}~\bibnamefont
  {Cvitanovi{\'c}}},\ }\href {https://ChaosBook.org/FieldTheory} {\emph
  {\bibinfo {title} {{Field Theory}}}}\ (\bibinfo  {publisher} {Nordita},\
  \bibinfo {address} {Copenhagen},\ \bibinfo {year} {1983})\ \bibinfo {note}
  {notes prepared by E. Gyldenkerne}\BibitemShut {NoStop}%
\bibitem [{\citenamefont {Aubry}\ and\ \citenamefont
  {Abramovici}(1990)}]{AuAb90}%
  \BibitemOpen
  \bibfield  {author} {\bibinfo {author} {\bibfnamefont {S.}~\bibnamefont
  {Aubry}}\ and\ \bibinfo {author} {\bibfnamefont {G.}~\bibnamefont
  {Abramovici}},\ }\bibfield  {title} {\enquote {\bibinfo {title} {Chaotic
  trajectories in the standard map. {The} concept of anti-integrability},}\
  }\href {https://doi.org/10.1016/0167-2789(90)90133-A} {\bibfield  {journal}
  {\bibinfo  {journal} {Physica D}\ }\textbf {\bibinfo {volume} {43}},\
  \bibinfo {pages} {199--219} (\bibinfo {year} {1990})}\BibitemShut {NoStop}%
\bibitem [{\citenamefont {Aubry}(1995)}]{aub95ant}%
  \BibitemOpen
  \bibfield  {author} {\bibinfo {author} {\bibfnamefont {S.}~\bibnamefont
  {Aubry}},\ }\bibfield  {title} {\enquote {\bibinfo {title}
  {Anti-integrability in dynamical and variational problems},}\ }\href
  {https://doi.org/10.1016/0167-2789(95)00109-h} {\bibfield  {journal}
  {\bibinfo  {journal} {Physica D}\ }\textbf {\bibinfo {volume} {86}},\
  \bibinfo {pages} {284--296} (\bibinfo {year} {1995})}\BibitemShut {NoStop}%
\bibitem [{\citenamefont {Sterling}\ and\ \citenamefont
  {Meiss}(1998)}]{StMeiss98}%
  \BibitemOpen
  \bibfield  {author} {\bibinfo {author} {\bibfnamefont {D.}~\bibnamefont
  {Sterling}}\ and\ \bibinfo {author} {\bibfnamefont {J.~D.}\ \bibnamefont
  {Meiss}},\ }\bibfield  {title} {\enquote {\bibinfo {title} {Computing
  periodic orbits using the anti-integrable limit},}\ }\href
  {https://doi.org/10.1016/s0375-9601(98)00094-2} {\bibfield  {journal}
  {\bibinfo  {journal} {Phys. Lett. A}\ }\textbf {\bibinfo {volume} {241}},\
  \bibinfo {pages} {46--52} (\bibinfo {year} {1998})}\BibitemShut {NoStop}%
\bibitem [{\citenamefont {Pikovsky}(1989)}]{Pikovsky89}%
  \BibitemOpen
  \bibfield  {author} {\bibinfo {author} {\bibfnamefont {A.~S.}\ \bibnamefont
  {Pikovsky}},\ }\bibfield  {title} {\enquote {\bibinfo {title} {Spatial
  development of chaos in nonlinear media},}\ }\href
  {https://doi.org/10.1016/0375-9601(89)90096-0} {\bibfield  {journal}
  {\bibinfo  {journal} {Phys. Lett. A}\ }\textbf {\bibinfo {volume} {137}},\
  \bibinfo {pages} {121--127} (\bibinfo {year} {1989})}\BibitemShut {NoStop}%
\bibitem [{\citenamefont {Cvitanovi{\'c}}\ and\ \citenamefont
  {Lan}(2003)}]{CvitLanCrete02}%
  \BibitemOpen
  \bibfield  {author} {\bibinfo {author} {\bibfnamefont {P.}~\bibnamefont
  {Cvitanovi{\'c}}}\ and\ \bibinfo {author} {\bibfnamefont {Y.}~\bibnamefont
  {Lan}},\ }\bibfield  {title} {\enquote {\bibinfo {title} {Turbulent fields
  and their recurrences},}\ }in\ \href
  {https://doi.org/10.1142/9789812704641_0032} {\emph {\bibinfo {booktitle}
  {{Correlations and Fluctuations in QCD : Proceedings of 10. International
  Workshop on Multiparticle Production}}}},\ \bibinfo {editor} {edited by\
  \bibinfo {editor} {\bibfnamefont {N.}~\bibnamefont {Antoniou}}}\ (\bibinfo
  {publisher} {World Scientific},\ \bibinfo {address} {Singapore},\ \bibinfo
  {year} {2003})\ pp.\ \bibinfo {pages} {313--325}\BibitemShut {NoStop}%
\bibitem [{\citenamefont {Lan}\ and\ \citenamefont
  {Cvitanovi{\'c}}(2004)}]{lanVar1}%
  \BibitemOpen
  \bibfield  {author} {\bibinfo {author} {\bibfnamefont {Y.}~\bibnamefont
  {Lan}}\ and\ \bibinfo {author} {\bibfnamefont {P.}~\bibnamefont
  {Cvitanovi{\'c}}},\ }\bibfield  {title} {\enquote {\bibinfo {title}
  {Variational method for finding periodic orbits in a general flow},}\ }\href
  {https://doi.org/10.1103/PhysRevE.69.016217} {\bibfield  {journal} {\bibinfo
  {journal} {Phys. Rev. E}\ }\textbf {\bibinfo {volume} {69}},\ \bibinfo
  {pages} {016217} (\bibinfo {year} {2004})}\BibitemShut {NoStop}%
\bibitem [{\citenamefont {Ashtari}\ and\ \citenamefont
  {Schneider}(2023)}]{AshSch23}%
  \BibitemOpen
  \bibfield  {author} {\bibinfo {author} {\bibfnamefont {O.}~\bibnamefont
  {Ashtari}}\ and\ \bibinfo {author} {\bibfnamefont {T.~M.}\ \bibnamefont
  {Schneider}},\ }\bibfield  {title} {\enquote {\bibinfo {title} {Identifying
  invariant solutions of wall-bounded three-dimensional shear flows using
  robust adjoint-based variational techniques},}\ }\href
  {https://doi.org/10.1017/jfm.2023.927} {\bibfield  {journal} {\bibinfo
  {journal} {J. Fluid Mech.}\ }\textbf {\bibinfo {volume} {977}},\ \bibinfo
  {pages} {A7} (\bibinfo {year} {2023})}\BibitemShut {NoStop}%
\bibitem [{\citenamefont {Lasagna}\ and\ \citenamefont
  {Burton}(2026)}]{LasBur26}%
  \BibitemOpen
  \bibfield  {author} {\bibinfo {author} {\bibfnamefont {D.}~\bibnamefont
  {Lasagna}}\ and\ \bibinfo {author} {\bibfnamefont {T.}~\bibnamefont
  {Burton}},\ }\href {https://doi.org/10.48550/ARXIV.2611.16512} {\enquote
  {\bibinfo {title} {Variational {Newton-Krylov} descent for periodic orbits of
  two-dimensional {Kolmogorov} flow},}\ } (\bibinfo {year} {2026})\BibitemShut
  {NoStop}%
\bibitem [{\citenamefont {Hampton}\ and\ \citenamefont
  {Meiss}(2022{\natexlab{a}})}]{HamMei21}%
  \BibitemOpen
  \bibfield  {author} {\bibinfo {author} {\bibfnamefont {A.~E.}\ \bibnamefont
  {Hampton}}\ and\ \bibinfo {author} {\bibfnamefont {J.~D.}\ \bibnamefont
  {Meiss}},\ }\bibfield  {title} {\enquote {\bibinfo {title}
  {Anti-integrability for three-dimensional quadratic maps},}\ }\href
  {https://doi.org/10.1137/21m1433289} {\bibfield  {journal} {\bibinfo
  {journal} {SIAM J. Appl. Dyn. Syst.}\ }\textbf {\bibinfo {volume} {21}},\
  \bibinfo {pages} {650--675} (\bibinfo {year}
  {2022}{\natexlab{a}})}\BibitemShut {NoStop}%
\bibitem [{\citenamefont {Hampton}\ and\ \citenamefont
  {Meiss}(2022{\natexlab{b}})}]{HamMei22}%
  \BibitemOpen
  \bibfield  {author} {\bibinfo {author} {\bibfnamefont {A.~E.}\ \bibnamefont
  {Hampton}}\ and\ \bibinfo {author} {\bibfnamefont {J.~D.}\ \bibnamefont
  {Meiss}},\ }\bibfield  {title} {\enquote {\bibinfo {title} {The
  three-dimensional generalized {H{\'e}non} map: {Bifurcations} and
  attractors},}\ }\href {https://doi.org/10.1063/5.0103436} {\bibfield
  {journal} {\bibinfo  {journal} {Chaos}\ }\textbf {\bibinfo {volume} {32}},\
  \bibinfo {pages} {113127} (\bibinfo {year} {2022}{\natexlab{b}})}\BibitemShut
  {NoStop}%
\bibitem [{\citenamefont {Hampton}\ and\ \citenamefont
  {Meiss}(2024)}]{HamMei23}%
  \BibitemOpen
  \bibfield  {author} {\bibinfo {author} {\bibfnamefont {A.~E.}\ \bibnamefont
  {Hampton}}\ and\ \bibinfo {author} {\bibfnamefont {J.~D.}\ \bibnamefont
  {Meiss}},\ }\bibfield  {title} {\enquote {\bibinfo {title} {Connecting
  anti-integrability to attractors for three-dimensional quadratic
  diffeomorphisms},}\ }\href {https://doi.org/10.1137/23M1571897} {\bibfield
  {journal} {\bibinfo  {journal} {SIAM J. Appl. Dyn. Syst.}\ }\textbf {\bibinfo
  {volume} {23}},\ \bibinfo {pages} {616--640} (\bibinfo {year}
  {2024})}\BibitemShut {NoStop}%
\bibitem [{\citenamefont {Cvitanovi{\'c}}(2025)}]{symb_dyn}%
  \BibitemOpen
  \bibfield  {author} {\bibinfo {author} {\bibfnamefont {P.}~\bibnamefont
  {Cvitanovi{\'c}}},\ }\bibfield  {title} {\enquote {\bibinfo {title} {Charting
  the state space},}\ }in\ \href {https://ChaosBook.org/paper.shtml#knead}
  {\emph {\bibinfo {booktitle} {{Chaos: Classical and Quantum}}}},\ \bibinfo
  {editor} {edited by\ \bibinfo {editor} {\bibfnamefont {P.}~\bibnamefont
  {Cvitanovi{\'c}}}, \bibinfo {editor} {\bibfnamefont {R.}~\bibnamefont
  {Artuso}}, \bibinfo {editor} {\bibfnamefont {R.}~\bibnamefont {Mainieri}},
  \bibinfo {editor} {\bibfnamefont {G.}~\bibnamefont {Tanner}},\ and\ \bibinfo
  {editor} {\bibfnamefont {G.}~\bibnamefont {Vattay}}}\ (\bibinfo  {publisher}
  {Niels Bohr Inst.},\ \bibinfo {address} {Copenhagen},\ \bibinfo {year}
  {2025})\BibitemShut {NoStop}%
\bibitem [{\citenamefont {Gallas}(1999)}]{Gallas99}%
  \BibitemOpen
  \bibfield  {author} {\bibinfo {author} {\bibfnamefont {J.~A.~C.}\
  \bibnamefont {Gallas}},\ }\bibfield  {title} {\enquote {\bibinfo {title}
  {Nonlinear dependencies between sets of periodic orbits},}\ }\href
  {https://doi.org/10.1209/epl/i1999-00438-4} {\bibfield  {journal} {\bibinfo
  {journal} {Europhysics Lett.}\ }\textbf {\bibinfo {volume} {47}},\ \bibinfo
  {pages} {649--655} (\bibinfo {year} {1999})}\BibitemShut {NoStop}%
\bibitem [{\citenamefont {Endler}\ and\ \citenamefont
  {Gallas}(2006{\natexlab{a}})}]{EG05}%
  \BibitemOpen
  \bibfield  {author} {\bibinfo {author} {\bibfnamefont {A.}~\bibnamefont
  {Endler}}\ and\ \bibinfo {author} {\bibfnamefont {J.~A.~C.}\ \bibnamefont
  {Gallas}},\ }\bibfield  {title} {\enquote {\bibinfo {title} {Reductions and
  simplifications of orbital sums in a {Hamiltonian} repeller},}\ }\href
  {https://doi.org/10.1016/j.physleta.2006.01.031} {\bibfield  {journal}
  {\bibinfo  {journal} {Phys. Lett. A}\ }\textbf {\bibinfo {volume} {352}},\
  \bibinfo {pages} {124--128} (\bibinfo {year}
  {2006}{\natexlab{a}})}\BibitemShut {NoStop}%
\bibitem [{\citenamefont {Endler}\ and\ \citenamefont
  {Gallas}(2006{\natexlab{b}})}]{EG05a}%
  \BibitemOpen
  \bibfield  {author} {\bibinfo {author} {\bibfnamefont {A.}~\bibnamefont
  {Endler}}\ and\ \bibinfo {author} {\bibfnamefont {J.~A.~C.}\ \bibnamefont
  {Gallas}},\ }\bibfield  {title} {\enquote {\bibinfo {title} {Conjugacy
  classes and chiral doublets in the {H{\'e}non Hamiltonian} repeller},}\
  }\href {https://doi.org/10.1016/j.physleta.2006.04.042} {\bibfield  {journal}
  {\bibinfo  {journal} {Phys. Lett. A}\ }\textbf {\bibinfo {volume} {356}},\
  \bibinfo {pages} {1--7} (\bibinfo {year} {2006}{\natexlab{b}})}\BibitemShut
  {NoStop}%
\bibitem [{\citenamefont {Endler}\ and\ \citenamefont
  {Gallas}(2006{\natexlab{c}})}]{EndGal06}%
  \BibitemOpen
  \bibfield  {author} {\bibinfo {author} {\bibfnamefont {A.}~\bibnamefont
  {Endler}}\ and\ \bibinfo {author} {\bibfnamefont {J.~A.~C.}\ \bibnamefont
  {Gallas}},\ }\bibfield  {title} {\enquote {\bibinfo {title} {Reductions and
  simplifications of orbital sums in a {Hamiltonian} repeller},}\ }\href
  {https://doi.org/10.1016/j.physleta.2006.01.031} {\bibfield  {journal}
  {\bibinfo  {journal} {Phys. Lett. A}\ }\textbf {\bibinfo {volume} {352}},\
  \bibinfo {pages} {124--128} (\bibinfo {year}
  {2006}{\natexlab{c}})}\BibitemShut {NoStop}%
\bibitem [{\citenamefont {Gallas}(2018)}]{Gallas18}%
  \BibitemOpen
  \bibfield  {author} {\bibinfo {author} {\bibfnamefont {J.~A.~C.}\
  \bibnamefont {Gallas}},\ }\bibfield  {title} {\enquote {\bibinfo {title}
  {Equivalence among orbital equations of polynomial maps},}\ }\href
  {https://doi.org/10.1142/s0129183118500821} {\bibfield  {journal} {\bibinfo
  {journal} {Int. J. Modern Phys. C}\ }\textbf {\bibinfo {volume} {29}},\
  \bibinfo {pages} {1850082} (\bibinfo {year} {2018})}\BibitemShut {NoStop}%
\bibitem [{\citenamefont {Gallas}(2020)}]{Gallas20}%
  \BibitemOpen
  \bibfield  {author} {\bibinfo {author} {\bibfnamefont {J.~A.~C.}\
  \bibnamefont {Gallas}},\ }\bibfield  {title} {\enquote {\bibinfo {title}
  {Orbital carriers and inheritance in discrete-time quadratic dynamics},}\
  }\href {https://doi.org/10.1142/s0129183120501004} {\bibfield  {journal}
  {\bibinfo  {journal} {Int. J. Modern Phys. C}\ }\textbf {\bibinfo {volume}
  {31}},\ \bibinfo {pages} {2050100} (\bibinfo {year} {2020})}\BibitemShut
  {NoStop}%
\bibitem [{\citenamefont {Brown}(1981)}]{Brown81}%
  \BibitemOpen
  \bibfield  {author} {\bibinfo {author} {\bibfnamefont {A.}~\bibnamefont
  {Brown}},\ }\bibfield  {title} {\enquote {\bibinfo {title} {Equations for
  periodic solutions of a logistic difference equation},}\ }\href
  {https://doi.org/10.1017/S0334270000000072} {\bibfield  {journal} {\bibinfo
  {journal} {J. Austral. Math. Soc. Ser. B}\ }\textbf {\bibinfo {volume}
  {23}},\ \bibinfo {pages} {78--94} (\bibinfo {year} {1981})}\BibitemShut
  {NoStop}%
\bibitem [{\citenamefont {Hitzl}\ and\ \citenamefont {Zele}(1985)}]{HitZe85}%
  \BibitemOpen
  \bibfield  {author} {\bibinfo {author} {\bibfnamefont {D.~L.}\ \bibnamefont
  {Hitzl}}\ and\ \bibinfo {author} {\bibfnamefont {F.}~\bibnamefont {Zele}},\
  }\bibfield  {title} {\enquote {\bibinfo {title} {An exploration of the
  {H}{\'e}non quadratic map},}\ }\href
  {https://doi.org/10.1016/0167-2789(85)90092-2} {\bibfield  {journal}
  {\bibinfo  {journal} {Physica D}\ }\textbf {\bibinfo {volume} {14}},\
  \bibinfo {pages} {305--326} (\bibinfo {year} {1985})}\BibitemShut {NoStop}%
\bibitem [{\citenamefont {Stephenson}\ and\ \citenamefont
  {Ridgway}(1992)}]{Stephen1992A}%
  \BibitemOpen
  \bibfield  {author} {\bibinfo {author} {\bibfnamefont {J.}~\bibnamefont
  {Stephenson}}\ and\ \bibinfo {author} {\bibfnamefont {D.~T.}\ \bibnamefont
  {Ridgway}},\ }\bibfield  {title} {\enquote {\bibinfo {title} {Formulae for
  cycles in the {Mandelbrot} set {II}},}\ }\href
  {https://doi.org/10.1016/0378-4371(92)90080-A} {\bibfield  {journal}
  {\bibinfo  {journal} {Physica A}\ }\textbf {\bibinfo {volume} {190}},\
  \bibinfo {pages} {104--116} (\bibinfo {year} {1992})}\BibitemShut {NoStop}%
\bibitem [{\citenamefont {MacKay}(1993)}]{Bmack93}%
  \BibitemOpen
  \bibfield  {author} {\bibinfo {author} {\bibfnamefont {R.~S.}\ \bibnamefont
  {MacKay}},\ }\href {https://doi.org/10.1142/9789814354462} {\emph {\bibinfo
  {title} {{Renormalisation in Area-preserving Maps}}}}\ (\bibinfo  {publisher}
  {World Scientific},\ \bibinfo {address} {Singapore},\ \bibinfo {year}
  {1993})\BibitemShut {NoStop}%
\bibitem [{\citenamefont {Amritkar}\ \emph {et~al.}(1991)\citenamefont
  {Amritkar}, \citenamefont {Gade}, \citenamefont {Gangal},\ and\ \citenamefont
  {Nandkumaran}}]{AGGN91}%
  \BibitemOpen
  \bibfield  {author} {\bibinfo {author} {\bibfnamefont {R.~E.}\ \bibnamefont
  {Amritkar}}, \bibinfo {author} {\bibfnamefont {P.~M.}\ \bibnamefont {Gade}},
  \bibinfo {author} {\bibfnamefont {A.~D.}\ \bibnamefont {Gangal}},\ and\
  \bibinfo {author} {\bibfnamefont {V.~M.}\ \bibnamefont {Nandkumaran}},\
  }\bibfield  {title} {\enquote {\bibinfo {title} {Stability of periodic orbits
  of coupled-map lattices},}\ }\href
  {https://doi.org/10.1103/PhysRevA.44.R3407} {\bibfield  {journal} {\bibinfo
  {journal} {Phys. Rev. A}\ }\textbf {\bibinfo {volume} {44}},\ \bibinfo
  {pages} {R3407--R3410} (\bibinfo {year} {1991})}\BibitemShut {NoStop}%
\bibitem [{\citenamefont {Gade}\ and\ \citenamefont
  {Amritkar}(1993)}]{GadAmr93}%
  \BibitemOpen
  \bibfield  {author} {\bibinfo {author} {\bibfnamefont {P.~M.}\ \bibnamefont
  {Gade}}\ and\ \bibinfo {author} {\bibfnamefont {R.~E.}\ \bibnamefont
  {Amritkar}},\ }\bibfield  {title} {\enquote {\bibinfo {title} {Spatially
  periodic orbits in coupled-map lattices},}\ }\href
  {https://doi.org/10.1103/PhysRevE.47.143} {\bibfield  {journal} {\bibinfo
  {journal} {Phys. Rev. E}\ }\textbf {\bibinfo {volume} {47}},\ \bibinfo
  {pages} {143--154} (\bibinfo {year} {1993})}\BibitemShut {NoStop}%
\bibitem [{\citenamefont {Liang}\ and\ \citenamefont
  {Cvitanovi{\'c}}(2025)}]{LC22}%
  \BibitemOpen
  \bibfield  {author} {\bibinfo {author} {\bibfnamefont {H.}~\bibnamefont
  {Liang}}\ and\ \bibinfo {author} {\bibfnamefont {P.}~\bibnamefont
  {Cvitanovi{\'c}}},\ }\href {https://ChaosBook.org/overheads/spatiotemporal/}
  {\enquote {\bibinfo {title} {A derivation of {Hill}'s formulas},}\ }
  (\bibinfo {year} {2025}),\ \bibinfo {note} {in preparation}\BibitemShut
  {NoStop}%
\bibitem [{\citenamefont {Abramowitz}\ and\ \citenamefont
  {Stegun}(1965)}]{AbrSte64}%
  \BibitemOpen
  \bibfield  {author} {\bibinfo {author} {\bibfnamefont {M.}~\bibnamefont
  {Abramowitz}}\ and\ \bibinfo {author} {\bibfnamefont {I.~A.}\ \bibnamefont
  {Stegun}},\ }\href {https://doi.org/10.2307/3614753} {\emph {\bibinfo {title}
  {{Handbook of Mathematical Functions}}}},\ \bibinfo {edition} {3rd}\ ed.\
  (\bibinfo  {publisher} {Dover},\ \bibinfo {address} {New York},\ \bibinfo
  {year} {1965})\BibitemShut {NoStop}%
\bibitem [{\citenamefont {Smale}(1967)}]{smale}%
  \BibitemOpen
  \bibfield  {author} {\bibinfo {author} {\bibfnamefont {S.}~\bibnamefont
  {Smale}},\ }\bibfield  {title} {\enquote {\bibinfo {title} {Differentiable
  dynamical systems},}\ }\href
  {https://doi.org/10.1090/S0002-9904-1967-11798-1} {\bibfield  {journal}
  {\bibinfo  {journal} {Bull. Amer. Math. Soc.}\ }\textbf {\bibinfo {volume}
  {73}},\ \bibinfo {pages} {747--817} (\bibinfo {year} {1967})}\BibitemShut
  {NoStop}%
\bibitem [{\citenamefont {Guckenheimer}\ and\ \citenamefont
  {Meloon}(2000)}]{GM00aut}%
  \BibitemOpen
  \bibfield  {author} {\bibinfo {author} {\bibfnamefont {J.}~\bibnamefont
  {Guckenheimer}}\ and\ \bibinfo {author} {\bibfnamefont {B.}~\bibnamefont
  {Meloon}},\ }\bibfield  {title} {\enquote {\bibinfo {title} {Computing
  periodic orbits and their bifurcations with automatic differentiation},}\
  }\href {https://doi.org/10.1137/s1064827599359278} {\bibfield  {journal}
  {\bibinfo  {journal} {SIAM J. Sci. Comput.}\ }\textbf {\bibinfo {volume}
  {22}},\ \bibinfo {pages} {951--985} (\bibinfo {year} {2000})}\BibitemShut
  {NoStop}%
\bibitem [{\citenamefont {Lan}\ and\ \citenamefont
  {Cvitanovi{\'c}}(2008)}]{lanCvit07}%
  \BibitemOpen
  \bibfield  {author} {\bibinfo {author} {\bibfnamefont {Y.}~\bibnamefont
  {Lan}}\ and\ \bibinfo {author} {\bibfnamefont {P.}~\bibnamefont
  {Cvitanovi{\'c}}},\ }\bibfield  {title} {\enquote {\bibinfo {title} {Unstable
  recurrent patterns in {Kuramoto-Sivashinsky} dynamics},}\ }\href
  {https://doi.org/10.1103/PhysRevE.78.026208} {\bibfield  {journal} {\bibinfo
  {journal} {Phys. Rev. E}\ }\textbf {\bibinfo {volume} {78}},\ \bibinfo
  {pages} {026208} (\bibinfo {year} {2008})}\BibitemShut {NoStop}%
\bibitem [{\citenamefont {Anderson}(1982)}]{Anderson82}%
  \BibitemOpen
  \bibfield  {author} {\bibinfo {author} {\bibfnamefont {B.~D.~O.}\
  \bibnamefont {Anderson}},\ }\bibfield  {title} {\enquote {\bibinfo {title}
  {Reverse-time diffusion equation models},}\ }\href
  {https://doi.org/10.1016/0304-4149(82)90051-5} {\bibfield  {journal}
  {\bibinfo  {journal} {Stochastic Process. Appl.}\ }\textbf {\bibinfo {volume}
  {12}},\ \bibinfo {pages} {313--326} (\bibinfo {year} {1982})}\BibitemShut
  {NoStop}%
\bibitem [{\citenamefont {Tabak}\ and\ \citenamefont
  {Vanden-Eijnden}(2010)}]{TabVan10}%
  \BibitemOpen
  \bibfield  {author} {\bibinfo {author} {\bibfnamefont {E.~G.}\ \bibnamefont
  {Tabak}}\ and\ \bibinfo {author} {\bibfnamefont {E.}~\bibnamefont
  {Vanden-Eijnden}},\ }\bibfield  {title} {\enquote {\bibinfo {title} {Density
  estimation by dual ascent of the log-likelihood},}\ }\href
  {https://doi.org/10.4310/cms.2010.v8.n1.a11} {\bibfield  {journal} {\bibinfo
  {journal} {Commun. Math. Sci.}\ }\textbf {\bibinfo {volume} {8}},\ \bibinfo
  {pages} {217--233} (\bibinfo {year} {2010})}\BibitemShut {NoStop}%
\bibitem [{\citenamefont {Parisi}\ and\ \citenamefont {Wu}(1981)}]{ParWu81}%
  \BibitemOpen
  \bibfield  {author} {\bibinfo {author} {\bibfnamefont {G.}~\bibnamefont
  {Parisi}}\ and\ \bibinfo {author} {\bibfnamefont {Y.~S.}\ \bibnamefont
  {Wu}},\ }\bibfield  {title} {\enquote {\bibinfo {title} {Perturbation-theory
  without gauge fixing},}\ }\href
  {https://doi.org/10.15161/oar.it/1447948233.36} {\bibfield  {journal}
  {\bibinfo  {journal} {Scientia Sinica}\ }\textbf {\bibinfo {volume} {24}},\
  \bibinfo {pages} {483--496} (\bibinfo {year} {1981})}\BibitemShut {NoStop}%
\bibitem [{\citenamefont {Kitano}, \citenamefont {Takaura},\ and\ \citenamefont
  {Hashimoto}(2021)}]{KiTaHa21}%
  \BibitemOpen
  \bibfield  {author} {\bibinfo {author} {\bibfnamefont {R.}~\bibnamefont
  {Kitano}}, \bibinfo {author} {\bibfnamefont {H.}~\bibnamefont {Takaura}},\
  and\ \bibinfo {author} {\bibfnamefont {S.}~\bibnamefont {Hashimoto}},\
  }\bibfield  {title} {\enquote {\bibinfo {title} {Stochastic computation of
  g-2 in {QED}},}\ }\href {https://doi.org/10.1007/jhep05(2021)119} {\bibfield
  {journal} {\bibinfo  {journal} {J. High Energy Phys.}\ }\textbf {\bibinfo
  {volume} {2021}},\ \bibinfo {pages} {199} (\bibinfo {year}
  {2021})}\BibitemShut {NoStop}%
\bibitem [{\citenamefont {Kitano}(2024)}]{Kitano24}%
  \BibitemOpen
  \bibfield  {author} {\bibinfo {author} {\bibfnamefont {R.}~\bibnamefont
  {Kitano}},\ }\bibfield  {title} {\enquote {\bibinfo {title} {{QED} five-loop
  on the lattice},}\ }\href {https://doi.org/10.1093/ptep/ptae194} {\bibfield
  {journal} {\bibinfo  {journal} {Prog. Theor. Exp. Phys.}\ }\textbf {\bibinfo
  {volume} {2025}},\ \bibinfo {pages} {013B02} (\bibinfo {year}
  {2024})}\BibitemShut {NoStop}%
\bibitem [{\citenamefont {Cvitanovi{\'c}}\ \emph {et~al.}(1999)\citenamefont
  {Cvitanovi{\'c}}, \citenamefont {Dettmann}, \citenamefont {Mainieri},\ and\
  \citenamefont {Vattay}}]{conjug_Fred}%
  \BibitemOpen
  \bibfield  {author} {\bibinfo {author} {\bibfnamefont {P.}~\bibnamefont
  {Cvitanovi{\'c}}}, \bibinfo {author} {\bibfnamefont {C.~P.}\ \bibnamefont
  {Dettmann}}, \bibinfo {author} {\bibfnamefont {R.}~\bibnamefont {Mainieri}},\
  and\ \bibinfo {author} {\bibfnamefont {G.}~\bibnamefont {Vattay}},\
  }\bibfield  {title} {\enquote {\bibinfo {title} {Trace formulae for
  stochastic evolution operators: {Smooth} conjugation method},}\ }\href
  {https://doi.org/10.1088/0951-7715/12/4/312} {\bibfield  {journal} {\bibinfo
  {journal} {Nonlinearity}\ }\textbf {\bibinfo {volume} {12}},\ \bibinfo
  {pages} {939} (\bibinfo {year} {1999})}\BibitemShut {NoStop}%
\bibitem [{\citenamefont {Cvitanovi\'c}\ and\ \citenamefont
  {Lippolis}(2012)}]{CviLip12}%
  \BibitemOpen
  \bibfield  {author} {\bibinfo {author} {\bibfnamefont {P.}~\bibnamefont
  {Cvitanovi\'c}}\ and\ \bibinfo {author} {\bibfnamefont {D.}~\bibnamefont
  {Lippolis}},\ }\bibfield  {title} {\enquote {\bibinfo {title} {Knowing when
  to stop: {How} noise frees us from determinism},}\ }in\ \href
  {https://doi.org/10.1063/1.4745574} {\emph {\bibinfo {booktitle} {{Let's Face
  Chaos through Nonlinear Dynamics}}}},\ \bibinfo {editor} {edited by\ \bibinfo
  {editor} {\bibfnamefont {M.}~\bibnamefont {Robnik}}\ and\ \bibinfo {editor}
  {\bibfnamefont {V.~G.}\ \bibnamefont {Romanovski}}}\ (\bibinfo  {publisher}
  {American Institute of Physics},\ \bibinfo {address} {Melville, NY},\
  \bibinfo {year} {2012})\ pp.\ \bibinfo {pages} {82--126}\BibitemShut
  {NoStop}%
\bibitem [{\citenamefont {Heninger}, \citenamefont {Lippolis},\ and\
  \citenamefont {Cvitanovi\'c}(2015)}]{HenCviLip14}%
  \BibitemOpen
  \bibfield  {author} {\bibinfo {author} {\bibfnamefont {J.~M.}\ \bibnamefont
  {Heninger}}, \bibinfo {author} {\bibfnamefont {D.}~\bibnamefont {Lippolis}},\
  and\ \bibinfo {author} {\bibfnamefont {P.}~\bibnamefont {Cvitanovi\'c}},\
  }\bibfield  {title} {\enquote {\bibinfo {title} {Neighborhoods of periodic
  orbits and the stationary distribution of a noisy chaotic system},}\ }\href
  {https://doi.org/10.1103/PhysRevE.92.062922} {\bibfield  {journal} {\bibinfo
  {journal} {Phys. Rev. E}\ }\textbf {\bibinfo {volume} {92}},\ \bibinfo
  {pages} {062922} (\bibinfo {year} {2015})}\BibitemShut {NoStop}%
\bibitem [{\citenamefont {Hilgers}\ and\ \citenamefont
  {Beck}(2001)}]{HilBec01}%
  \BibitemOpen
  \bibfield  {author} {\bibinfo {author} {\bibfnamefont {A.}~\bibnamefont
  {Hilgers}}\ and\ \bibinfo {author} {\bibfnamefont {C.}~\bibnamefont {Beck}},\
  }\bibfield  {title} {\enquote {\bibinfo {title} {Higher-order correlations of
  {Tchebyscheff} maps},}\ }\href
  {https://doi.org/10.1016/s0167-2789(01)00265-2} {\bibfield  {journal}
  {\bibinfo  {journal} {Physica D}\ }\textbf {\bibinfo {volume} {156}},\
  \bibinfo {pages} {1--18} (\bibinfo {year} {2001})}\BibitemShut {NoStop}%
\bibitem [{\citenamefont {Beck}(2002{\natexlab{b}})}]{Beck02a}%
  \BibitemOpen
  \bibfield  {author} {\bibinfo {author} {\bibfnamefont {C.}~\bibnamefont
  {Beck}},\ }\bibfield  {title} {\enquote {\bibinfo {title} {Chaotic strings
  and standard model parameters},}\ }\href
  {https://doi.org/10.1016/s0167-2789(02)00540-7} {\bibfield  {journal}
  {\bibinfo  {journal} {Physica D}\ }\textbf {\bibinfo {volume} {171}},\
  \bibinfo {pages} {72--106} (\bibinfo {year}
  {2002}{\natexlab{b}})}\BibitemShut {NoStop}%
\end{thebibliography}%
%%%%%%%%%%%%%%%%%%%%%%%%%%%%%%%%%%%%%%%%%%%

\end{document}